\documentclass[reprint,prb,amsmath,amssymb,aps,superscriptaddress]{revtex4-2}
\usepackage{algorithm}
\makeatletter
\def\ftype@algorithm{4}
\makeatother
\usepackage{algpseudocode}
\usepackage{amsmath,appendix}
\usepackage[usenames,dvipsnames]{color}
\usepackage{graphicx,textcase} 
\usepackage{cancel}
\usepackage{txfonts}
\usepackage{hyperref}
\usepackage{mathrsfs}
\usepackage{bbm}
\usepackage{booktabs}

\def\equationautorefname~#1\null{Eq.~(#1)\null}

\begin{document}

\title{Stochastic atomistic spin dynamics with nonlocal Gilbert damping: application to skyrmion and skyrmionium dynamics}


\newcommand{\UFRJ}{Instituto de Física, Universidade Federal do Rio de Janeiro, 21941-585 Rio de Janeiro, RJ, Brazil}

\newcommand{\LNU}{Department of Mathematics and Physics, Linnaeus University, Kalmar, Sweden}

\newcommand{\UU}{Department of Physics and Astronomy, Uppsala University,  Sweden}

\newcommand{\UFPA}{Faculdade de Física, Universidade Federal do Pará, CEP 66075-110, Belém, PA, Brazil}

\newcommand{\WISE}{Wallenberg Initiative Materials Science for Sustainability, Uppsala University, Sweden}

\newcommand{\ORU}{School of Science and Technology,  \"Orebro University, Sweden}

\newcommand{\SKVDE}{Department of Engineering Sciences, University of Skövde, SE-541 28 Skövde, Sweden}

\author{I. P. Miranda}
\thanks{These two authors contributed equally.}
\email[Corresponding author:\ ]{ivan.miranda@if.ufrj.br}
\affiliation{\UFRJ}
\affiliation{\LNU}

\author{J. E. B. Barbosa}
\thanks{These two authors contributed equally.}
\affiliation{\UFPA}

\author{Anders Bergman}
\affiliation{\UU}
\affiliation{\WISE}

\author{M. Pankratova}
\affiliation{\UU}
\affiliation{\SKVDE}
\affiliation{\WISE}

\author{D. Thonig}
\affiliation{\ORU}
\affiliation{\UU}

\author{A. B. Klautau}
\affiliation{\UFPA}

\date{\today}

\begin{abstract}

\noindent
Is the Gilbert damping of the uniform mode, $\alpha(\vec{q}=0)$, as measured by ferromagnetic resonance, sufficient to describe the dynamics of a magnetic texture? To answer this question, we introduce a theoretical and computational framework for extending stochastic atomistic spin dynamics to systems with nonlocal Gilbert damping. In this formulation, the fluctuation-dissipation relation becomes tensorial in real space, and the effective thermal noise is spatially correlated and depends on the instantaneous magnetic configuration. Two additional drift terms are generally required to preserve the Gibbs measure. One acts through the dissipative channel to compensate for the compressibility of the reversible probability flow, while the other cancels a contribution to the probability current arising from thermal torques in the Stratonovich formulation. We illustrate how to compute both corrections numerically. We solve the resulting stochastic Landau-Lifshitz-type equation using the new Generalized Semi-Implicit B scheme (GSIB), which preserves spin lengths and treats the nonlocal drift and noise at the operator level. Under spin-transfer torque at zero temperature, we find that, even at a given $\alpha(\vec{q}=0)$, nonlocal damping changes the skyrmion Hall angle and an anisotropic damping kernel can induce a skyrmionium Hall effect. Both results agree with a Thiele-like description that includes nonlocal damping. At finite temperatures and within the rigid-texture approximation, nonlocal damping can increase or decrease skyrmion diffusivity, depending on $\alpha(\vec{q})$ at finite wavevectors relevant to the translational modes. At $T=40$~K, we refine this prediction using the thermally averaged skyrmion profile and magnon-skyrmion scattering. Our results thus show that both current-driven motion and thermal diffusion of magnetic textures probe Gilbert damping beyond the uniform mode.
\end{abstract}

\maketitle

\section{Introduction}
\label{sec:intro}

The field of spintronics \cite{Zutic2004,Fert2008} and its subfields, such as the emerging areas of magnonics \cite{Flebus2024} and skyrmionics \cite{Back2020,Koraltan2026}, which aim at using spin waves or topological solitons -- among them, skyrmions \cite{Gobel2021} -- as information carriers, typically controlled by spin currents, have one of their theoretical foundations in the Landau-Lifshitz(-Gilbert), LL(G), equation. This equation approximates the quantum-mechanical problem of spin time evolution by a fixed-length magnetization phenomenology, which can be microscopically justified from open quantum many-body systems where the magnetization $\vec{m}(\vec{r})\in\mathbb{R}^3$, where $\vec{r}$ denotes the spatial coordinates, tracks the trajectory of the expectation values of localized spin operators -- provided that the spin value is sufficiently large \cite{Garcia-Gaitan2024} -- or from recent proposals of quantum analogs, involving either a double-bracket structure \cite{Wieser2013} or adjoint maps of the quantum state with its own time derivative \cite{Liu2024}. Whatever the microscopic justification for the LL(G) equation, its relation to the underlying quantum-mechanical problem, and the approximations leading to it, the fact remains that it has been remarkably successful in describing the dynamical magnetic behavior of many materials.

One of the most fundamental characteristics of the LL(G) equation is that it describes the dynamics of a spin system in a dissipative environment \footnote{Here, we specifically discuss dissipation into the electronic bath, but the spin system can obviously dissipate energy into other environments, such as the lattice via magnon-phonon coupling \cite{Streib2018,Hong2024}.}. The damping mechanisms were first incorporated phenomenologically in the earliest formulation \cite{landau1935theory}, and later in the equivalent formulation proposed by Gilbert \cite{gilbert2004}. Until very recently, the vast majority of investigations treated this dissipative channel in essentially the same way as in the early proposals: the dissipative part of the LL(G) equation was described by a single scalar parameter $\alpha$ \cite{Evans2014,Skubic2008}. Physically, this amounts to assuming that the dissipative metric is local and isotropic, i.e., that all local tangent directions are assigned the same dimensionless damping strength, with no intrinsic mode selectivity. However, this was probably always a convenient approximation rather than a fundamental principle. Gilbert himself already argued, in the derivation of the LLG equation of motion via an extended minimal-action principle including a Rayleigh dissipation function, that ``\textit{(...) the local rate of energy loss may vary by large amounts from point to point (...)}'' \cite{gilbert2004}, and that a more general dissipation function ``\textit{(...) would take nonuniform damping into account; however, it is of little use because it is not possible to calculate or measure the damping matrix (...)}'' \cite{gilbert2004}.

Gilbert was partly prescient. On the one hand, the intuition that the dissipative metric should be nonlocal, introducing mode selectivity and therefore texture- and position-dependent dissipation, has been extensively supported by both theoretical \cite{Lenzing2025,Bhattacharjee2012,Fanhle2011,Lu2023,ivan_2021_aniso,Zhang2009,vanLoon2023,Yuan2014,Reyes-Osorio2024} and experimental \cite{Weindler2014,Li2016} works. This is not particularly surprising, since nonlocal Gilbert damping is not an exotic correction to the usual scalar-damping picture, but rather the magnetic counterpart of a broader principle already familiar in solid-state physics: dissipation is generally a collective, mode-selective process, and scalar relaxation constants are typically effective low-resolution approximations. This is evident in the coupling between other subsystems, such as electron-phonon coupling, for which dissipative effects have long been formulated in terms of microscopic scattering processes, naturally leading to mode-dependent lifetimes, linewidths, and self-energies~\cite{Giustino2017}. On the other hand, it is now clearly possible to compute Gilbert damping as a nonlocal quantity from first principles \cite{ivan_2021_aniso,Lu2023,Lu2024,Nagyfalusi2025a,Nagyfalusi2024,Thonig2018}. This opens an interesting route toward predicting realistic effects of the long-neglected nonlocality of Gilbert damping on magnetic observables and dynamical behavior \cite{Lu2023}. This perspective resonates with the early recommendation of Zhang and Zhang \cite{Zhang2009} that ``\textit{(...) micromagnetic simulations based on the standard LLG equation should be reexamined (...)}'', but now in a broader atomistic and first-principles-based context.

Towards this aim, some of us have already reported predictions of both a significant renormalization of magnon lifetimes at distinct $\vec{q}$ wave vectors -- which can reach one order of magnitude or more even in simple ferromagnets, such as fcc Ni -- and changes in remagnetization times \cite{Lu2023}. We have also shown that short-range chemical disorder in metallic alloys, such as FeCo, can generate local-environment-dependent Gilbert damping, hidden by configurational averaging but still affecting explicit atomistic relaxation dynamics \cite{Lu2024}.

However, a relevant piece of the puzzle is still missing. So far, atomistic spin dynamics simulations including explicit nonlocal damping have been limited to zero or extremely low temperatures \cite{Lu2023,Lu2024}. Although a tensorial fluctuation-dissipation relation has been reported for continuum magnetization dynamics \cite{Brataas2011}, its implementation as a nonlinear atomistic stochastic dynamics remains unresolved. This is important because, in the finite-temperature regime, thermal fluctuations populate nonuniform spin modes, precisely those for which the difference between local and nonlocal dissipation is expected to become more visible. This can, of course, coexist with driven nonequilibrium dynamics, where current pulses or texture motion can excite spin waves and internal modes. Examples where damping nonlocality should be reexamined include ultrafast demagnetization \cite{Beaurepaire1996,Pankratova2022}, all-optical switching \cite{dikshit2025optically}, finite-temperature skyrmion dynamics \cite{Weissenhoefer2021} and lifetimes \cite{Bessarab2018}, spin caloritronics \cite{bauer2012spin}, and magnon transport \cite{chumak2015magnon}. Motivated by these aspects, we introduce here the theoretical and computational framework necessary to extend stochastic spin dynamics to systems with nonlocal Gilbert damping, and apply it to skyrmion transport at finite temperature.

The paper is organized as follows. In Sec.~\ref{sec:theory}, we describe the theoretical framework, derive the fluctuation-dissipation relation in the presence of nonlocal Gilbert damping, and discuss the structure of the spatially correlated thermal noise and the need for additional drift terms. In the same section, we introduce the Generalized Semi-Implicit B (GSIB) method and describe how the corrective drifts are evaluated numerically. In Sec.~\ref{sec:resultados}, we study the deterministic motion of a skyrmion and a skyrmionium driven by spin-transfer torque. In Sec.~\ref{sec:resultados2}, we turn to the thermal diffusion of a skyrmion and derive the translational diffusion tensor in the rigid-texture approximation. Finally, in Sec.~\ref{sec:conclusions}, we present our conclusions and outlook.

\section{Theory} \label{sec:theory}

\subsection{Spin dynamics and the generalized LLG equation}

The dynamical properties of magnetic materials at finite temperatures are often investigated by means of atomistic spin dynamics simulations \cite{eriksson2017}. In these studies, the stochastic LLG equation is adopted to describe the time evolution of the magnetic moments, incorporating a scalar term that represents local energy dissipation. The dynamics of the magnetic moment $\vec{m}_i = m_i \, \vec{e}_i$, associated with atomic site $i$ relative to site $j$ ($\vec{m}_j = m_j \, \vec{e}_j$), is heuristically defined within this formalism \cite{gilbert2004,ivan_2021_aniso,Lu2023} as

\begin{equation}
\label{eq.LLG}
\frac{d \vec{m}_i}{dt} = \vec{m}_i \times \left( -\gamma\vec{B}_i + \sum_{j} \frac{\alpha_{ij}}{m_j} \frac{d\vec{m}_j}{dt} \right),
\end{equation}

\noindent in which $\gamma>0$ is the gyromagnetic ratio, while the effective field $\vec{B}_i$, responsible for the interaction with each magnetic moment, is obtained directly from the energetic contributions of the system, $\vec{B}_i = - \partial H/\partial \vec{m}_i$, with $H$ the spin Hamiltonian. In \autoref{eq.LLG}, 
$\alpha_{ij}$ are the nonlocal Gilbert damping parameters.

Equation~\eqref{eq.LLG} is implicit in the time derivatives, since the nonlocal Gilbert term couples $d\vec{m}_i/dt$ to $d\vec{m}_j/dt$ at neighboring sites. For both conceptual clarity and numerical implementation, it is therefore convenient to rewrite it in an explicit matrix form, in which all time derivatives appear only on the left-hand side.

To this end, we introduce the cross-product matrix $\mathcal{C}[\vec{a}]$, for a vector $\vec{a}=(a_1,a_2,a_3)\in\mathbb{R}^3$, defined as
\begin{equation}
\label{eq:c-matrix}
\mathcal{C}[\vec{a}]=
\begin{pmatrix}
0 & -a_3 & a_2 \\
a_3 & 0 & -a_1 \\
-a_2 & a_1 & 0
\end{pmatrix},
\end{equation}
so that $\mathcal{C}[\vec{a}]\,\vec{b}=\vec{a}\times\vec{b}$ for a given vector $\vec{b}\in\mathbb{R}^3$. For a system of $N$ spins, we define the column vectors $\mathcal{M},\mathcal{R}\in\mathbb{R}^{3N}$ and the block matrix $\mathcal{D}\in\mathbb{R}^{3N\times 3N}$ as
\begin{equation}
\label{eq:r-m-d-matrices}
\begin{gathered}
\mathcal{M}=
\begin{pmatrix}
\vec{m}_1 \\
\vec{m}_2 \\
\vdots \\
\vec{m}_N
\end{pmatrix},
\qquad
\mathcal{R}=
\begin{pmatrix}
-\gamma \mathcal{C}[\vec{m}_1]\vec{B}_1\\
-\gamma \mathcal{C}[\vec{m}_2]\vec{B}_2\\
\vdots\\
-\gamma \mathcal{C}[\vec{m}_N]\vec{B}_N
\end{pmatrix},
\\
\mathcal{D}=
\begin{pmatrix}
\frac{\alpha_{11}}{m_1}\mathcal{C}[\vec{m}_1]  & \cdots & \frac{\alpha_{1N}}{m_N}\mathcal{C}[\vec{m}_1] \\
\vdots & \ddots & \vdots \\
\frac{\alpha_{N1}}{m_1}\mathcal{C}[\vec{m}_N] & \cdots & \frac{\alpha_{NN}}{m_N}\mathcal{C}[\vec{m}_N]
\end{pmatrix},
\end{gathered}
\end{equation}

With these definitions, Eq.~\eqref{eq.LLG} can be written compactly as

\begin{equation}
\label{eq:ll-type-equation}
(\mathbbm{1}-\mathcal D)\frac{d\mathcal M}{dt}=\mathcal R,
\end{equation}

\noindent where $\mathbbm{1}$ is the identity matrix. Therefore, provided that $(\mathbbm{1}-\mathcal D)$ is nonsingular, the equation of motion assumes the explicit form

\begin{equation}
\label{eq:ll-type-equation-2}
\frac{d\mathcal M}{dt}=(\mathbbm{1}-\mathcal D)^{-1}\mathcal R.
\end{equation}

This representation is particularly useful in the presence of nonlocal damping, since it makes explicit the coupling between spin velocities at different atomic sites. In practice, $\alpha_{ij}$ is truncated beyond a cutoff radius $r_c$, so that $\mathcal D$ is sparse and Eq.~\eqref{eq:ll-type-equation} can be solved efficiently as a sparse linear system at each time step. Additional local torque terms can be included straightforwardly by replacing the $i$-th block of $\mathcal R$ according to the transformation

\begin{equation}
\label{eq:transformation-R}
-\gamma \mathcal{C}[\vec{m}_i]\vec{B}_i
\;\rightarrow\;
-\gamma \mathcal{C}[\vec{m}_i]\vec{B}_i+\vec{\tau}_i[\{\vec{m}\},t],
\end{equation}

\noindent where $\vec{\tau}_i[\{\vec{m}\},t]$ denotes the additional torque acting on site $i$, which may in general depend on the full spin configuration $\{\vec{m}\}$ and on external driving fields.

\subsubsection{Fluctuation-dissipation relation in the presence of nonlocal Gilbert damping}
\label{sec:fdt-nonlocal}

An important aspect of the equation of motion (\ref{eq:ll-type-equation}) is the analysis of how the consideration of a nonlocal Gilbert damping affects the well-known fluctuation-dissipation theorem (FDT) \cite{Kubo1966}, i.e., how this formulation shapes the linear response of a spin system in thermodynamic equilibrium to a small perturbation -- which is currently an open problem \cite{Lu2023}. To this end, we can start by defining the Riemannian manifold $\mathcal{N}$ which is the direct product, again for a system containing $N$ spins, of $N$ 2-dimensional spheres,

\begin{equation}
\mathcal{N}=\prod_{i=1}^{N}S^{2}_{m_i},
\end{equation}

\noindent where $S^{2}_{m_i}$ is a 2-dimensional sphere with radius $m_i$ associated with the $i$-th magnetic moment vector. Therefore, instead of a Euclidean $\mathbb{R}^{3N}$ space, here the configuration space is curved. The equilibrium distribution at a given temperature $T$ is the Gibbs density with respect to the surface measure on the manifold $\mathcal{N}$:

\begin{equation}
\label{eq:gibbs-density}
\rho_{\text{eq}}(\mathcal{M})=\frac{1}{\mathcal{Z}}e^{-\beta_T H(\mathcal{M})},
\end{equation}

\noindent where, throughout this work,  $\langle O \rangle_{\text{eq}}$ denotes the Gibbs average,
\begin{equation}
\label{eq:gibbs-averg-def}
\langle O\rangle_{\text{eq}}=\int_{\mathcal{N}}O(\mathcal{M})\rho_{\text{eq}}(\mathcal{M})dV_{\mathcal{N}},
\end{equation}
$\mathcal{Z}=\int_{\mathcal{N}}e^{-\beta_T H(\mathcal{M})}dV_{\mathcal{N}}$, $\beta_T=(k_B T)^{-1}$, and $k_B$ is the Boltzmann constant. We can thus rewrite Eqs. (\ref{eq:ll-type-equation})-(\ref{eq:ll-type-equation-2}) by defining the dynamic operator

\begin{equation}
\mathcal{K}(\mathcal{M}):=\gamma(\mathbbm{1}-\mathcal{D})^{-1}\mathcal{C}[\mathcal{M}],
\end{equation}

\noindent where $\mathcal{C}[\mathcal{M}]=\text{diag}(\mathcal{C}[\vec{m}_1],\ldots,\mathcal{C}[\vec{m}_N])$. Within this definition, $\mathcal{K}$ naturally acts on the tangent space $\mathcal{T}_{\mathcal{M}}\mathcal{N}=\prod_{i=1}^{N}\mathcal{T}_{\vec{m}_i}S^2_{m_i}$, constructed by the direct product of the tangent spaces to the spheres $S^2_{m_i}$ with radius $m_i$, associated with each moment vector $\vec{m}_i$. As stated previously, the effective field is defined from the derivative of the spin Hamiltonian,
$\vec{B}_i=-\partial H/\partial\vec{m}_i$. Since only the tangential component of this derivative contributes to the spin dynamics (with fixed length), we can equivalently write the equation of motion as
\begin{equation}
\label{eq:new-eq-of-motion}
\frac{d\mathcal{M}}{dt}=\mathcal{K}(\mathcal{M})\nabla H(\mathcal{M}).
\end{equation}
Here and throughout the text, unless explicitly stated otherwise, $\nabla$ denotes the Riemannian gradient on the spin manifold $\mathcal{N}$, i.e., the tangential projection of the Euclidean gradient onto $\mathcal{T}_{\mathcal{M}}\mathcal{N}$. Similarly, ${\rm div}$ denotes the Riemannian divergence on $\mathcal{N}$; Cartesian derivatives are written as $\partial/\partial\vec{m}_i$. 

A useful decomposition in the tangent space is to further define the operators $\mathcal{Q}(\mathcal{M})=(\mathcal{K}-\mathcal{K}^T)/2$ and $\Gamma(\mathcal{M})=-(\mathcal{K}+\mathcal{K}^T)/2$. As a consequence, Eq. (\ref{eq:new-eq-of-motion}) becomes

\begin{equation}
\label{eq:new-eq-of-motion-2}
\frac{d\mathcal{M}}{dt}=\mathcal{Q}(\mathcal{M})\nabla H(\mathcal{M})-\Gamma(\mathcal{M})\nabla H(\mathcal{M}),
\end{equation}

\noindent for which the first term on the right-hand side can be physically interpreted as the reversible/gyroscopic/conservative part, and the second term as the dissipative part. This can be easily understood by analyzing the rate at which energy changes with time,

\begin{equation}
\frac{dH}{dt} =  \nabla H\cdot\frac{d\mathcal{M}}{dt}= -(\nabla H\cdot\Gamma\nabla H) <0,
\end{equation}

\noindent where, here, $\cdot$ denotes the Riemannian inner product on $\mathcal{T}_{\mathcal{M}}\mathcal{N}$, and $\Gamma(\mathcal{M})\succ0$ in $\mathcal{T}_{\mathcal{M}}\mathcal{N}$ \footnote{Since $\mathcal{D}=\mathcal{C}[\mathcal{M}]\mathcal{A}$, where $\mathcal{A}\in\mathbb{R}^{3N\times 3N}$ is a matrix with block elements $\mathcal{A}_{ij}=(\alpha_{ij}/m_j)\mathbbm{1}_3$, the operator $\mathcal{K}$ can be written as $\mathcal{K}=\gamma(\mathbbm{1}-\mathcal{C}\mathcal{A})^{-1}\mathcal{C}$, where we use $\mathcal{C}[\mathcal{M}]\equiv\mathcal{C}$ for short. By definition, $\mathcal{C}^T=-\mathcal{C}$, and, given that $\alpha_{ij}/m_j=\alpha_{ji}/m_i$ \cite{Lu2024}, $\mathcal{A}^T=\mathcal{A}$. Thus, $\Gamma=-\gamma(\mathbbm{1}-\mathcal{CA})^{-1}\mathcal{CAC}(\mathbbm{1}+\mathcal{AC})^{-1}$, and, by defining $\mathcal{B}=\mathcal{C}(\mathbbm{1}+\mathcal{AC})^{-1}$, $\Gamma=\gamma\mathcal{B}^{T}\mathcal{AB}$. Therefore, for any vector $\mathcal{X}\in\mathbbm{R}^{3N}$, $\langle \mathcal{X},\Gamma \mathcal{X}\rangle=\gamma\langle\mathcal{B}\mathcal{X},\mathcal{AB}\mathcal{X}\rangle\Rightarrow\Gamma\succ 0$ iff $\mathcal{A}\succ0$. By physical arguments, $\mathcal{A}$ should be a positive definite matrix \cite{Lu2023}, given that its eigenvalues are the damping strengths of collective dissipative modes. The fact that $\mathcal{A}\succ 0$ will be assumed in the text, and used as a criterion to be checked in the \textit{ab initio} calculations.}; the term $\left\langle \nabla H, \mathcal{Q}\nabla H \right\rangle$ vanishes as $\mathcal{Q}$ is antisymmetric ($\mathcal{Q}^T=-\mathcal{Q}$). 

The corresponding Fokker-Planck equation for the probability density function $\rho$ is

\begin{equation}
\label{eq:fokker-planck-equation}
\frac{\partial\rho}{\partial t}=-\text{div}\mathcal{J}[\rho],
\end{equation}

\noindent where the probability current $\mathcal{J}$ is given by:

\begin{equation}
\label{eq:probability-current}
\mathcal{J}[\rho]=\rho(\mathcal{Q}\nabla H-\Gamma\nabla H)-\mathscr{D}\nabla\rho,
\end{equation}

\noindent in which the first term on the right-hand side is generally known as the drift, and $\mathscr{D}$ is a positive definite tensor known as the diffusion matrix. In equilibrium, $\rho=\rho_{\text{eq}}$, and by substituting Eq. (\ref{eq:gibbs-density}) into Eq. (\ref{eq:probability-current}), we get:

\begin{equation}
\label{eq:prob-fun}
\mathcal{J}[\rho]=\rho_{\text{eq}}(\mathcal{Q}\nabla H-\Gamma\nabla H)+\beta_T\mathscr{D}\rho_{\text{eq}}\nabla H.
\end{equation}

If $\text{div}(\rho_{\text{eq}}\mathcal{Q}\nabla H)=0$, the stationary point $\partial\rho/\partial t=0$ is obtained when

\begin{equation}
\label{eq:diffusion-matrix}
\mathscr{D}(\mathcal{M})=k_BT\Gamma(\mathcal{M})\succ 0,
\end{equation}

\noindent which has the structure of the classical Einstein relation, generalized to a tensorial framework where $\Gamma$ plays the role of mobility. Note that, here, each $\alpha_{ij}$ is taken to be a scalar in spin space. In a more general scenario, each pair of sites $ij$ can carry a $3\times 3$ damping tensor with elements $(\alpha_{ij})_{\mu\nu}$, where $\mu,\nu\in\{x,y,z\}$ are Cartesian components \cite{Thonig2018,ivan_2021_aniso,Steiauf2008,Fanhle2011}. In such a case, the operator formulation of Eq. (\ref{eq:diffusion-matrix}) and subsequent equations extends directly \footnote{Here, we suppose that the $(\alpha_{ij})_{\mu\nu}$ tensor components are independent of the magnetic configuration $\mathcal{M}$, in a Cartesian frame fixed to the crystal. A microscopic damping tensor $\alpha_{ij}$ may itself depend on the magnetic configuration \cite{Gilmore2010anis,ivan_2021_aniso}. In this case, the Einstein relation still works pointwise, but the derivatives of $\mathcal{A}$ and of its chosen noise factor $\mathcal{S}_{\mathcal{A}}$, with $\mathcal{S}_{\mathcal{A}}\mathcal{S}_{\mathcal{A}}^T=\mathcal{A}$, must also be included when evaluating the noise-induced drift discussed in Sec. \ref{sec:stratonovich-current}.}.

In case $\text{div}(\rho_{\text{eq}}\mathcal{Q}\nabla H)\neq0$, this may suggest that there is a drift term missing in Eq. (\ref{eq:probability-current}). Therefore, in this case we can impose the \textit{ansatz} that this missing term, $u$, is added as a minimal choice \footnote{Here, the meaning of \textit{minimal} can be made more precise. 
From Eq. (\ref{eq:diffusion-matrix}), we see that $\Gamma\succ0$ plays the role of the mobility in the Einstein relation, and thus $\Gamma^{-1}$ plays the role of a friction matrix/operator. In the context of Onsager's principle of least dissipation \cite{Onsager1931}, a natural definition for the quadratic dissipation function is $\Theta(v_D)=(1/2)( v_D\cdot\Gamma^{-1}v_D)$, where $v_D$ is a dissipative velocity, and the functional to be minimized reads:
\begin{equation}
\label{eq:onsagerian-functional}
\mathscr{O}=\nabla H\cdot v_D+\frac{1}{2}( v_D\cdot\Gamma^{-1}v_D).
\end{equation}

Without any constraint, the minimization of $\mathscr{O}$ with respect to $v_D$ leads to the variation
\begin{equation}
\delta\mathscr{O}=[(\nabla H+\Gamma^{-1}v_D)\cdot\delta v_D]=0,
\end{equation}

which results in $v_D=-\Gamma\nabla H$, as expected from Eq. (\ref{eq:new-eq-of-motion-2}). However, at finite-temperature equilibrium, one expects the minimization of Eq. (\ref{eq:onsagerian-functional}) to be subject to the constraint ${\rm div}[\rho_{\rm eq}(\mathcal{Q}\nabla H+v_D+\Gamma\nabla H)]=0$. Since the constraint involves the whole field over $\mathcal{N}$, the constrained functional can be written over the Gibbs ensemble as
\begin{equation}
\begin{gathered}
\mathfrak{O}=\int_{\mathcal N}\rho_{\rm eq}\left[\nabla H\cdot v_D +\frac{1}{2}( v_D\cdot\Gamma^{-1}v_D)\right]dV_{\mathcal{N}}+\\
\int_{\mathcal{N}}\psi{\rm div}[\rho_{\rm eq}(\mathcal{Q}\nabla H+v_D+\Gamma\nabla H)]dV_{\mathcal{N}},
\end{gathered}
\end{equation}
where the scalar field $\psi$ enters as a Lagrange multiplier. Minimization of $\mathfrak{O}$ leads to
\begin{equation}
v_D=-\Gamma(\nabla H -\nabla\psi),
\end{equation}
which is equivalent to the \textit{ansatz} of Eq. (\ref{eq:missing-term}) upon identifying $u=\Gamma\nabla\psi$.} in the dissipative channel, i.e.,

\begin{equation}
\label{eq:missing-term}
u=\Gamma\nabla\psi,
\end{equation}

\noindent for some scalar field $\psi$ on the spin configuration manifold, so that $u(\mathcal{M})\in\mathcal{T}_{\mathcal{M}}\mathcal{N}$. With this correction, the probability current defined in Eq. (\ref{eq:probability-current}) is modified to
\begin{equation}
\label{eq:probability-current-with-u}
\mathcal{J}[\rho]=\rho\left[\mathcal{Q}\nabla H-\Gamma(\nabla H - \nabla\psi)\right]-k_BT\Gamma\nabla\rho.
\end{equation}

Appendix~\ref{sec:solvable-benchmark-equilibrium-corrections} illustrates how the drift term introduced in Eq.~(\ref{eq:missing-term}) can affect simulation results. Note that this is a rather conservative choice, since: (\textit{i}) adding a term that corrects the reversible flow itself (i.e., $v=\mathcal{Q}\nabla\psi^{\prime}$ for some scalar field $\psi^{\prime}$) would result in an extra contribution to $dH/dt$ in the form $\langle\nabla H, \mathcal{Q}\nabla\psi^{\prime}\rangle$ which is not generally zero -- thus changing the reversible energy transport structure; and (\textit{ii}) it can be shown that $\psi$ is unique up to an additive constant \footnote{Set $\psi_1$ and $\psi_2$ as possible solutions of Eq. (\ref{eq:defining-psi}), and their difference $\phi=\psi_1-\psi_2$. Since the right-hand side of Eq. (\ref{eq:defining-psi}) does not depend on $\psi$, then $\text{div}(e^{-\beta_T H}\Gamma\nabla\phi)=0$. Thus, the integral
\begin{equation}
\label{eq:proof-1}
\int_{\mathcal{N}}\phi\text{div}(e^{-\beta_T H}\Gamma\nabla\phi)dV_{\mathcal{N}}=0,
\end{equation}
where $dV_{\mathcal{N}}$ is the Riemannian volume element on the manifold $\mathcal{N}$, i.e., $dV_{\mathcal{N}}=\prod_{i=1}^N m_i^2d\Omega_i=\prod_{i=1}^N m_i^2\sin\theta_id\theta_id\varphi_i$ (as used here and in the text). Integrating by parts and noting that for a given scalar function $f$ and vector field $\mathcal{V}$ we have $\text{div}(f\mathcal{V})=\nabla f\cdot\mathcal{V}+f\text{div} \mathcal{V}$, we obtain
\begin{equation}
\label{eq:proof-2}
\int_{\mathcal{N}}\text{div}(\phi e^{-\beta_T H}\Gamma\nabla\phi)dV_{\mathcal{N}}=\int_{\mathcal{N}}e^{-\beta _TH}(\nabla\phi\cdot\Gamma\nabla\phi) dV_{\mathcal{N}}.
\end{equation}
The left-hand side of Eq. (\ref{eq:proof-2}) vanishes via the divergence (Stokes') theorem if $\mathcal{N}$ is compact and without boundary. Since $\Gamma\succ0$ pointwise, which immediately implies $(\nabla\phi\cdot\Gamma\nabla\phi)\geq0$, and since $e^{-\beta_T H}>0$, the right-hand side of Eq. (\ref{eq:proof-2}) can only result in zero if, pointwise,
\begin{equation}
\label{eq:proof-3}
\nabla\phi=0\Rightarrow\nabla\psi_1=\nabla\psi_2,
\end{equation}
thus implying uniqueness of $\psi$ up to an additive constant and uniqueness of $u$ (Eq. (\ref{eq:missing-term}) in the main text).}, and thus $u$ in Eq. (\ref{eq:missing-term}) is also unique. Given this choice, $\psi$ can be determined by the following relation:

\begin{equation}
\label{eq:defining-psi}
\text{div}\left(e^{-\beta_T H}\Gamma\nabla\psi\right)=-e^{-\beta_T H}\text{div}\left(\mathcal{Q}\nabla H\right).
\end{equation}

Eq. (\ref{eq:defining-psi}) completes the construction at the level of the probability current. To obtain a stochastic differential equation, however, a specific noise factor must be derived from the implicit Gilbert dynamics. Here, we work in the Stratonovich interpretation, following Ref. \cite{Mentink2010}. Among the reasons also listed in Ref. \cite{Mentink2010} for choosing this interpretation are the preservation of the individual spin lengths and the possibility of modeling a perturbation of the deterministic dynamics by Gaussian noise with a very short correlation time. In addition, the Stratonovich interpretation preserves the ordinary chain rule for differentiable functions of configuration-dependent objects -- i.e., objects that depend on the collective variable $\mathcal{M}$ -- which will be relevant for the theory in the next subsection.

Since the noise now depends on the instantaneous configuration $\mathcal{M}$, some care must be taken in deriving the stochastic equation. This essentially originates from the fact that, unlike in the scalar-$\alpha$ case, simply factorizing $2k_BT\Gamma(\mathcal{M})$ in an arbitrary way is not sufficient to uniquely specify the stochastic dynamics, given that configuration-dependent factorizations with the same covariance can generate different noise drifts \footnote{If $L(\mathcal{M})L(\mathcal{M})^T=2k_BT\Gamma(\mathcal{M})$, then $\tilde{L}(\mathcal{M})=L(\mathcal{M})\mathscr{U}(\mathcal{M})$, with $\mathscr{U}(\mathcal{M})\mathscr{U}(\mathcal{M})^T=\mathbbm{1}$, has the same covariance: $\tilde{L}\tilde{L}^T=L\mathscr{U}\mathscr{U}^TL^T=LL^T=2k_BT\Gamma$. However, when $\mathscr{U}$ depends on $\mathcal{M}$, the individual noise vector fields are also changed in a configuration-dependent way and can thus modify the first-order term in the Stratonovich generator. Constant orthogonal transformations correspond only to a rotation of the Wiener increments and leave the stochastic dynamics unchanged.}. We next derive the corresponding noise factor from the original atomistic equation [Eq. (\ref{eq:ll-type-equation})].

\subsubsection{Stochastic realization from the implicit Gilbert equation}
\label{sec:stochastic-realization}

For each site, we define the tangent projector $\mathcal{P}_i:\mathbb{R}^3\rightarrow\mathcal{T}_{\vec{m}_i}S_{m_i}^2$

\begin{equation}
\label{eq:projector-definition}
\mathcal{P}_i=\mathbbm{1}_3-\frac{\vec{m}_i\vec{m}_i^T}{m_i^2},
\end{equation}

\noindent and let $\mathcal{P}=\text{diag}(\mathcal{P}_1,\ldots,\mathcal{P}_N)$. We also define the pseudoinverse of $\mathcal{C}$ by $\mathcal{C}^{+}=\text{diag}(-\mathcal{C}[\vec{m}_1]/{m_1^2},\ldots,-\mathcal{C}[\vec{m}_N]/{m_N^2})$. Since $\mathcal{C}[\vec{m}_i]^2=-m_i^2\mathcal{P}_i$, these operators satisfy the following relations:

\begin{equation}
\label{eq:pseudoinverse-projector}
\mathcal{C}^{+}\mathcal{C}=\mathcal{C}\mathcal{C}^{+}=\mathcal{P},\quad\mathcal{CP}=\mathcal{PC}=\mathcal{C}.
\end{equation}

On $\mathcal{T}_{\mathcal{M}}\mathcal{N}$, the projector $\mathcal{P}$ acts as the identity. Applying $\mathcal{C}^{+}$ to Eq. (\ref{eq:ll-type-equation}), using $d\mathcal{M}/dt=\mathcal{P}d\mathcal{M}/dt$ and the fact that $\nabla H$ is the Riemannian gradient, gives

\begin{equation}
\label{eq:tangent-force-balance}
\underbrace{-\frac{1}{\gamma}\mathcal{C}^{+}}_{\mathcal{G}_1(\mathcal{M})}\frac{d\mathcal{M}}{dt}+\underbrace{\frac{1}{\gamma}\mathcal{P}\mathcal{A}\mathcal{P}}_{\mathcal{G}_2(\mathcal{M})}\frac{d\mathcal{M}}{dt}=-\nabla H,
\end{equation}
where $\mathcal{A}$ is a damping matrix with block elements $\mathcal{A}_{ij}=(\alpha_{ij}/m_j)\mathbbm{1}_3$.

The first and second operators, $\mathcal{G}_1$ and $\mathcal{G}_2$, on the left-hand side of Eq. (\ref{eq:tangent-force-balance}) are antisymmetric and symmetric on the tangent space, respectively, with $\mathcal{G}_2$ positive definite. Indeed, Eq. (\ref{eq:tangent-force-balance}) gives

\begin{equation}
\frac{dH}{dt}=-\left(\frac{d\mathcal{M}}{dt}\cdot\mathcal{G}_2\frac{d\mathcal{M}}{dt}\right)=-\frac{1}{\gamma}\left(\frac{d\mathcal{M}}{dt}\cdot\mathcal{A}\frac{d\mathcal{M}}{dt}\right)<0.
\end{equation}

Thus, $\mathcal{G}_2$ is a friction operator to which the FDT applies. The stochastic counterpart of Eq. (\ref{eq:tangent-force-balance}) is thus

\begin{equation}
\label{eq:stochastic-force-balance}
\mathcal{G}_1\circ d\mathcal{M}+\mathcal{G}_2\circ d\mathcal{M}=-\nabla Hdt+d\mathscr{F}_{\rm th},
\end{equation}
where $d\mathscr{F}_{\rm th}$ is the thermal random force increment, and $'\circ'$ denotes the Stratonovich product. In the Markovian limit, $\mathscr{F}_{\rm th}$ has covariance $2k_BT\mathcal{G}_2=(2k_BT/\gamma)\mathcal{PAP}$ \cite{Dadhichi2023}. 

Since $\mathcal{A}\succ0$, let $\mathcal{S}_{\mathcal{A}}$ be a matrix satisfying

\begin{equation}
\label{eq:a-square-root}
\mathcal{S}_{\mathcal{A}}\mathcal{S}_{\mathcal{A}}^T=\mathcal{A}.
\end{equation}

Thus, a convenient form of $d\mathscr{F}_{\rm th}$ is $\sqrt{2k_BT/\gamma}\,\mathcal{P}\mathcal{S}_{\mathcal{A}}\circ dW_t$, where $dW_t$ is the Wiener increment. 

Multiplying Eq. (\ref{eq:stochastic-force-balance}) by $-\gamma\mathcal{C}$, we obtain the implicit stochastic Gilbert equation

\begin{equation}
\label{eq:implicit-stochastic-gilbert}
\begin{gathered}
(\mathbbm{1}-\mathcal{C}\mathcal{A})\circ d\mathcal{M}=\gamma\mathcal{C}\left(\nabla Hdt - d\mathcal{H}_{\rm th}\right)\Rightarrow\\
(\mathbbm{1}-\mathcal{C}\mathcal{A})\circ d\mathcal{M}=\gamma\mathcal{C}\nabla Hdt-\sqrt{2\gamma k_BT}\mathcal{C}\mathcal{S}_{\mathcal{A}}\circ dW_t,
\end{gathered}
\end{equation}
where $d\mathcal{H}_{\rm th}$ can be interpreted as a thermal stochastic field increment, with associated torque $-\gamma\mathcal{C}d\mathcal{H}_{\rm th}$. We note that, in Eq. (\ref{eq:implicit-stochastic-gilbert}), although such a torque can be written in a site-resolved fashion, the resulting site-resolved torques are not statistically independent between sites: the off-diagonal blocks of $\mathcal{A}$ generate correlations between the thermal fields acting on distinct sites.


Solving Eq. (\ref{eq:implicit-stochastic-gilbert}) for $d\mathcal{M}$ gives

\begin{equation}
\label{eq:explicit-stochastic-pushforward}
d\mathcal{M}=\mathcal{K}(\mathcal{M})\nabla Hdt+L(\mathcal{M})\circ dW_t,
\end{equation}

\noindent where

\begin{equation}
\label{eq:l-matrix}
L(\mathcal{M})=-\sqrt{2\gamma k_BT}(\mathbbm{1}-\mathcal{C}\mathcal{A})^{-1}\mathcal{C}\mathcal{S}_{\mathcal{A}},
\end{equation}
which determines the tangent noise increment $L(\mathcal{M})\circ dW_t$ from the original atomistic equation and thus defines the stochastic counterpart of Eq. (\ref{eq:ll-type-equation}). Finally, using Eqs. (\ref{eq:a-square-root}) and (\ref{eq:l-matrix}), we obtain


\begin{equation}
\label{eq:llt-rel}
\begin{split}
L(\mathcal{M})L(\mathcal{M})^T
&=-2\gamma k_BT(\mathbbm{1}-\mathcal{C}\mathcal{A})^{-1}\mathcal{C}\mathcal{A}\mathcal{C}(\mathbbm{1}+\mathcal{A}\mathcal{C})^{-1}\\
&=2k_BT\Gamma(\mathcal{M}).
\end{split}
\end{equation}

\subsubsection{Spatially correlated noise}
\label{sec:spatially-correlated-noise}

Let $\zeta(t)=(\zeta_1(t),\zeta_2(t),\ldots,\zeta_{3N}(t))^T$ be a standard Gaussian white noise satisfying

\begin{equation}
\label{eq:relations-for-xi}
\langle \zeta_a(t)\rangle=0\text{, and }\langle\zeta_a(t)\zeta_b(t')\rangle=\delta_{ab}\delta(t-t'),
\end{equation}

\noindent where, here, $\delta$ denotes the Dirac delta, and $a,b$ are the component indices. We define the effective noise as

\begin{equation}
\label{eq:eta-definition}
\eta(\mathcal{M},t)=L(\mathcal{M})\zeta(t).
\end{equation}

\noindent At each site $i$ and Cartesian component $\mu$, the noise is therefore

\begin{equation}
\eta_i^{\mu}(t)=\sum_{a=1}^{3N}L_{i\mu,a}(\mathcal{M})\zeta_a(t),
\end{equation}

\noindent and naturally $\eta$ has zero mean and satisfies the covariance relation

\begin{equation}
\label{eq:relations-eta}
\begin{gathered}
\langle\eta_i^{\mu}(t)\rangle=0\text{, and}\\
\langle\eta_i^{\mu}(t)\eta_j^{\nu}(t')\rangle=2k_BT\Gamma_{i\mu,j\nu}(\mathcal{M})\delta(t-t').
\end{gathered}
\end{equation}

\noindent This result is consistent with the formulation of Brataas \textit{et al.}~\cite{Brataas2011}, but here formulated for the site-resolved tangent noise of the atomistic dynamics.

Note that $\eta$ is a different object from the site-local and mutually uncorrelated stochastic field employed in typical spin dynamics simulations with a scalar Gilbert damping $\alpha$ (e.g., Ref. \cite{Pankratova2022}): $\eta$ is inherently correlated in space and depends on the instantaneous magnetization configuration through the collective variable $\mathcal{M}$. Its conditional covariance is therefore modulated by the instantaneous magnetic texture. These correlations encode the mode selectivity of the dissipative coupling, since thermal fluctuations are injected along the same collective directions that are damped by $\Gamma(\mathcal{M})$.

\subsubsection{Stratonovich equation associated with the probability current}
\label{sec:stratonovich-current}

The relation $LL^T=2k_BT\Gamma$ obtained in Eq. (\ref{eq:llt-rel}) fixes the second-order part of the diffusion, but does not fix the Stratonovich drift by itself when $L$ depends on $\mathcal{M}$. Let $\ell_a(\mathcal{M})$ denote the $a$-th column of $L(\mathcal{M})$. For a Stratonovich equation

\begin{equation}
\label{eq:generic-stratonovich}
d\mathcal{M}=b_{\rm S}(\mathcal{M})dt+\sum_{a=1}^{3N}\ell_a(\mathcal{M})\circ dW_t^a,
\end{equation}

\noindent the corresponding probability current can be written as

\begin{equation}
\label{eq:stratonovich-current}
\mathcal{J}[\rho]=\rho\left(b_{\rm S}+r_L\right)-k_BT\Gamma\nabla\rho,
\end{equation}

\noindent where

\begin{equation}
\label{eq:r-l-definition}
r_L(\mathcal{M})=-\frac{1}{2}\sum_{a=1}^{3N}\left(\text{div}\ell_a\right)\ell_a,
\end{equation}
for which practical aspects of the calculation are discussed in Sec.~\ref{sec:numerical-estimation-of-corrective-drifts} and Appendix~\ref{sec:hutchinson-estimator}.

Therefore, the probability current in Eq. (\ref{eq:probability-current}), supplemented by the correction $u=\Gamma\nabla\psi$, is realized by choosing

\begin{equation}
\label{eq:stratonovich-drift-final}
b_{\rm S}=\mathcal{Q}\nabla H-\Gamma\left(\nabla H-\nabla\psi\right)-r_L.
\end{equation}

The resulting Stratonovich differential equation is

\begin{equation}
\label{eq:new-eq-of-motion-3}
d\mathcal{M}=\left[\mathcal{Q}\nabla H-\Gamma\left(\nabla H-\nabla\psi\right)-r_L\right]dt+L(\mathcal{M})\circ dW_t.
\end{equation}





Eq. (\ref{eq:new-eq-of-motion-3}) is, thus, taken as the physically correct stochastic differential equation, instead of the one based on Eqs. (\ref{eq.LLG}) or (\ref{eq:new-eq-of-motion-2}), in case $e^{-\beta_T H}\mathcal{Q}\nabla H$ is not a divergence-free field on the manifold $\mathcal{N}$ \footnote{Note that Eq. (\ref{eq:new-eq-of-motion-3}) is general, and thus also valid in the case of $\text{div}(\rho_{\text{eq}}\mathcal{Q}\nabla H)=0$ by taking $\nabla\psi=0$.}.


%
%
%

\subsection{Stochastic atomistic spin dynamics: the Generalized SIB method}

The stochastic nonlocal LL-type equation [Eq. (\ref{eq:new-eq-of-motion-3})] can be solved numerically by extending the semi-implicit scheme B (SIB), introduced by Mentink \textit{et al.} \cite{Mentink2010} for the scalar-damping situation. Hereafter, this method will be referred to as Generalized SIB (GSIB). 

In the case of a scalar $\alpha$, the stochastic equation of motion can be written in the following differential form, interpreted in the Stratonovich sense:
\begin{equation}
\label{eq:stratonovich-scalar-alpha}
d\vec{e}_i=\vec{e}_i\times\vec{a}_i(\mathcal{E})dt+\vec{e}_i\times\sigma_i(\vec{e}_i)\circ d\vec{W}_i(t),
\end{equation}
where $\mathcal{E}=\left(\vec{e}_1,\ldots,\vec{e}_N\right)^{\rm T}\in\mathbb{R}^{3N}$ is a $3N$-dimensional column vector containing all unit magnetization vectors $\vec{e}_i=\vec{m}_i/m_i$ ($i=1,\ldots,N$), and $\vec{a}_i(\mathcal{E})$ are three-dimensional column vectors defined by
\begin{equation}
\label{eq:ai-definition}
\vec{a}_i(\mathcal{E})=-\gamma'\vec{B}_i(\mathcal{E})-\alpha\gamma'\vec{e}_i\times\vec{B}_i(\mathcal{E}),
\end{equation}
containing the deterministic precessional and damping contributions, where $\gamma'=\gamma/(1+\alpha^2)$ is the renormalized gyromagnetic ratio, and $\sigma_i(\vec{e}_i)$ defines the local stochastic field acting at site $i$. 
The SIB scheme of Ref. \cite{Mentink2010} is then obtained by replacing the fully implicit midpoint by two semi-implicit midpoint stages that conserve the moment length, where in each time step the same random vector is used in the predictor and the corrector.

The development of a numerical scheme for the nonlocal damping problem follows the same logic, but differs from it in the operator level at which the midpoint is evaluated. Unlike the scalar-$\alpha$ case, in which the simplification introduced by the semi-implicit design reduces the computational complexity of implicitness to solving a \textit{local} linear $3\times 3$ system problem (per spin), here both the drift and the noise are configuration-dependent operators: the nonlocal damping construction inevitably introduces collective solves in the site space. This means that, compared to the scalar-$\alpha$ SIB scheme, the present method is unavoidably more expensive. However, an important point is that it remains considerably simpler when compared to a fully implicit nonlocal midpoint method: it replaces a nonlinear $3N$-dimensional stochastic midpoint problem by repeated evaluations of linear nonlocal operators at prescribed configurations $\mathcal{M}$, followed by norm-preserving local rotations. The main routine is summarized by Algorithm \ref{alg:generalized-sib}.

In Algorithm~\ref{alg:generalized-sib}, two additional definitions are required. The local rotations are constructed from the discrete tangent increment $\delta\mathcal{M}(\mathcal{M}_\star,\zeta^{(n)})\in\mathcal{T}_{\mathcal{M}_\star}\mathcal{N}$, evaluated at a given configuration $\mathcal{M}_\star\in\mathcal{N}$ with the Gaussian vector $\zeta^{(n)}\sim\mathscr{N}(0,\mathbbm{1}_{3N})$. The corresponding effective tangent noise is obtained from Eq.~(\ref{eq:eta-definition}) as
\begin{equation}
\label{eq:eta-definition-code}
\eta(\mathcal{M}_\star,\zeta^{(n)})=L(\mathcal{M}_\star)\zeta^{(n)},
\end{equation}

\noindent with $L(\mathcal{M}_\star)L(\mathcal{M}_\star)^T=2k_BT\Gamma(\mathcal{M}_\star)$. Therefore, for each time step $h$, Eq.~(\ref{eq:new-eq-of-motion-3}) motivates the following discrete increment

\begin{widetext}
\begin{equation}
\label{eq:discrete-tangent-increment}
\delta\mathcal{M}(\mathcal{M}_\star,\zeta^{(n)})
=
h\left[
\mathcal{Q}(\mathcal{M}_\star)\nabla H(\mathcal{M}_\star)
-
\Gamma(\mathcal{M}_\star)
\left(
\nabla H(\mathcal{M}_\star)-\nabla\psi(\mathcal{M}_\star)
\right)
-r_L(\mathcal{M}_\star)
\right]
+
\sqrt{h}\eta(\mathcal{M}_\star,\zeta^{(n)}).
\end{equation}
\end{widetext}

\noindent The second definition is the site-wise projection $\mathcal{P}_{\mathcal{N}}:(\mathbb{R}^3\setminus\{0\})^N\rightarrow\mathcal{N}$, used to keep midpoint configurations on the fixed-length spin manifold. For any vector $\mathcal{Y}=(\vec{y}_1,\ldots,\vec{y}_N)\in\mathbb{R}^{3N}$ with $\vec{y}_i\ne 0$ for all $i$, we define
\begin{equation}
\label{eq:definition-projector}
\mathcal{P}_{\mathcal{N}}[\mathcal{Y}]
=
\left(
m_1\frac{\vec{y}_1}{|\vec{y}_1|},
\ldots,
m_N\frac{\vec{y}_N}{|\vec{y}_N|}
\right).
\end{equation}

\begin{figure}[htb] 
\centering 
\includegraphics[width=1.00\linewidth]{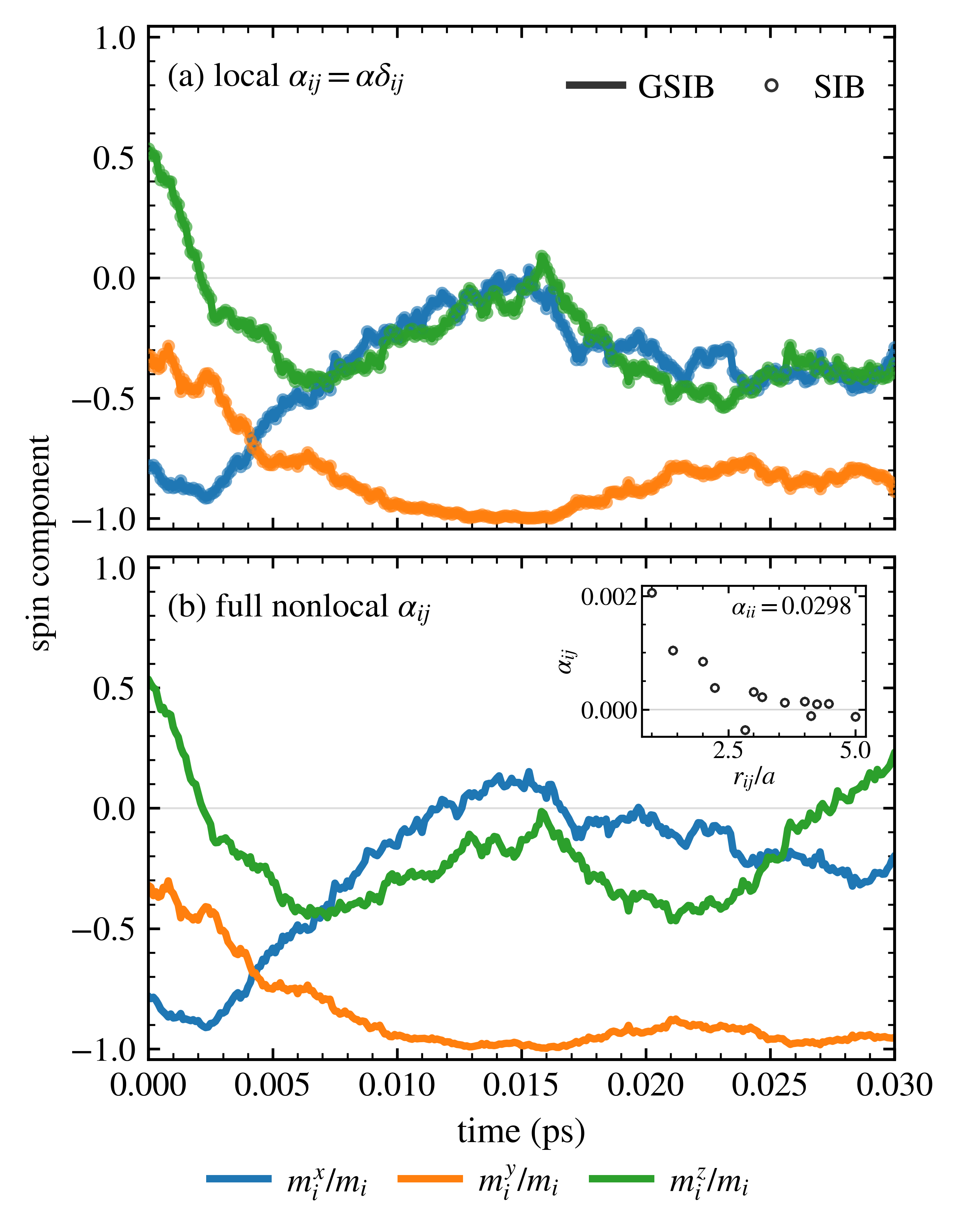}
\caption{\textbf{Comparison of stochastic trajectories for a randomly selected spin obtained with the GSIB and SIB methods, for scalar and nonlocal damping.} (a) Scalar-$\alpha$ case, in which the GSIB method reduces to the SIB method of Mentink \textit{et al.}~\cite{Mentink2010} when the same Gaussian field, initial state, damping parameter $\alpha$, temperature $T$, and time step $h$ are used in both solvers. (b) Full nonlocal damping case, where a fictitious but realistic set of $\alpha_{ij}$ values is used, with $\sum_j\alpha_{ij}=\alpha$ fixed by the scalar calculation, and the dynamics is propagated with the GSIB method. In all cases, we use $\alpha=0.05$, $T=300$ K, and $h=10^{-16}$ s. The system consists of a two-dimensional square lattice with 4000 spins, initialized as a random spin configuration. The nonlocal damping profile, shown in the inset of (b), was constructed to satisfy $\alpha_{ij}/m_j=\alpha_{ji}/m_i$~\cite{Lu2024}, $\mathcal{A}\succ0$, $\alpha_{ij}\sim r_{ij}^{-2}$ for $i\neq j$~\cite{Lu2023,Thonig2018}, and the heuristic scale observed in metallic magnetic systems, $\alpha_{ii}\sim10$-$10^{2}\max_{i\neq j}|\alpha_{ij}|$~\cite{Lu2023}. Here we set $\nabla\psi=0$, as the calculation is used only as a short-time (300 time steps) benchmark of the GSIB dynamics.} 
\label{fig:gsib-sib} 
\end{figure}

When the nonlocal damping matrix has a diagonal form, with $\alpha_{ij}=\alpha\delta_{ij}$, the GSIB solver must collapse to the standard SIB method. This consistency check is shown in Fig. \ref{fig:gsib-sib}(a), in which the same Gaussian field is used in both solvers, as well as the initial magnetic state and other simulation parameters, such as $\alpha$, temperature, and time step. This is not generally true, even when $\sum_{j}\alpha_{ij}=\alpha$ as in the scalar case, which is represented in Fig. \ref{fig:gsib-sib}(b). Another meaningful consistency check can be formulated for sufficiently low $T$, since under this regime the stochastic spin trajectory should be close to the deterministic one [i.e., to the direct numerical solution of Eq. (\ref{eq:ll-type-equation-2})]. This is shown in Appendix \ref{sec:consistency-small-T}.

\begin{algorithm}[htb] 
\caption{Generalized SIB (GSIB) scheme for stochastic nonlocal spin dynamics} 
\label{alg:generalized-sib} 
\begin{algorithmic}[1] 
\Require Initial configuration $\mathcal{M}^{(0)}\in\mathcal{N}$, time step $h$, number of steps $N_t$, temperature $T$, nonlocal damping values $\alpha_{ij}$, tolerance $\varepsilon$, maximum number of midpoint iterations $N_{\rm it}$, correction fields $\nabla\psi(\mathcal{M})$ and $r_L(\mathcal{M})$ according to Sec.~\ref{sec:numerical-estimation-of-corrective-drifts} (set to zero if absent) 
\Ensure Discrete trajectory $\{\mathcal{M}^{(n)}\}_{n=0}^{N_t}$ 

\State Construct the block matrix $\mathcal{A}$ with blocks $\mathcal{A}_{ij}=(\alpha_{ij}/m_j)\mathbbm{1}_3$ 
\State Construct the symmetrized damping matrix $\mathcal{A}_{\rm sym}\gets(\mathcal{A}+\mathcal{A}^{T})/2$ 
\State Compute a square-root factor $\mathcal{S}_{\mathcal{A}}$ such that $\mathcal{S}_{\mathcal{A}}\mathcal{S}_{\mathcal{A}}^T=\mathcal{A}_{\rm sym}$ 

\For{$n=0,\ldots,N_t-1$} 
\State Draw one Gaussian vector $\zeta^{(n)}\sim\mathscr{N}(0,\mathbbm{1}_{3N})$ 
\State Solve $(\mathbbm{1}-\mathcal{C}[\mathcal{M}^{(n)}]\mathcal{A}_{\rm sym})y=-\mathcal{C}[\mathcal{M}^{(n)}]\mathcal{S}_{\mathcal{A}}\zeta^{(n)}$
\State Set $\eta(\mathcal{M}^{(n)},\zeta^{(n)})=\sqrt{2\gamma k_BT}y$
\State Evaluate $\delta\mathcal{M}(\mathcal{M}^{(n)},\zeta^{(n)})$ from Eq.~\eqref{eq:discrete-tangent-increment}, including $\Gamma(\mathcal{M}^{(n)})\nabla\psi(\mathcal{M}^{(n)})$ and $-r_L(\mathcal{M}^{(n)})$ 

\For{$i=1,\ldots,N$} 
\State $\vec{\omega}_i^{\,{\rm pred}}\gets-\vec{m}_i^{(n)}\times\delta\vec{m}_i(\mathcal{M}^{(n)},\zeta^{(n)})/m_i^2$ 
\State $\vec{e}_i^{\,{\rm pred}}\gets\left(\mathbbm{1}_3-\frac{1}{2}\mathcal{C}[\vec{\omega}_i^{\,{\rm pred}}]\right)^{-1}\left(\mathbbm{1}_3+\frac{1}{2}\mathcal{C}[\vec{\omega}_i^{\,{\rm pred}}]\right)\vec{e}_i^{(n)}$ 
\State $\vec{m}_i^{\,{\rm pred}}\gets m_i\vec{e}_i^{\,{\rm pred}}$ 
\EndFor 

\State $\widetilde{\mathcal{M}}^{(0)}\gets\mathcal{M}^{\rm pred}$ 

\For{$r=0,\ldots,N_{\rm it}-1$} 
\State $\mathcal{M}^{1/2}\gets\mathcal{P}_{\mathcal{N}}\left[(\mathcal{M}^{(n)}+\widetilde{\mathcal{M}}^{(r)})/2\right]$ 
\State Recompute $\mathcal{C}[\mathcal{M}^{1/2}]$, $\mathcal{D}(\mathcal{M}^{1/2})$, $\mathcal{K}(\mathcal{M}^{1/2})$, $\mathcal{Q}(\mathcal{M}^{1/2})$, $\Gamma(\mathcal{M}^{1/2})$, $\nabla H(\mathcal{M}^{1/2})$, $\nabla\psi(\mathcal{M}^{1/2})$, and $r_L(\mathcal{M}^{1/2})$
\State Evaluate $\eta(\mathcal{M}^{1/2},\zeta^{(n)})$ by solving the corresponding nonlocal linear system 
\State Evaluate $\delta\mathcal{M}(\mathcal{M}^{1/2},\zeta^{(n)})$ using Eq.~\eqref{eq:discrete-tangent-increment} 

\For{$i=1,\ldots,N$} 
\State $\vec{\omega}_i^{\,(r)}\gets-\vec{m}_i^{1/2}\times\delta\vec{m}_i(\mathcal{M}^{1/2},\zeta^{(n)})/m_i^2$ 
\State $\widetilde{\vec{e}}_i^{\,(r+1)}\gets\left(\mathbbm{1}_3-\frac{1}{2}\mathcal{C}[\vec{\omega}_i^{\,(r)}]\right)^{-1}\left(\mathbbm{1}_3+\frac{1}{2}\mathcal{C}[\vec{\omega}_i^{\,(r)}]\right)\vec{e}_i^{(n)}$ 
\State $\widetilde{\vec{m}}_i^{\,(r+1)}\gets m_i\widetilde{\vec{e}}_i^{\,(r+1)}$ 
\EndFor 

\If{$\max_i |\widetilde{\vec{m}}_i^{\,(r+1)}-\widetilde{\vec{m}}_i^{\,(r)}|/m_i<\varepsilon$} 
\State \textbf{break} 
\EndIf 
\EndFor 

\State $\mathcal{M}^{(n+1)}\gets\widetilde{\mathcal{M}}^{(r+1)}$ 
\EndFor 
\end{algorithmic} 
\end{algorithm}

\subsection{Numerical estimation of the corrective drifts}
\label{sec:numerical-estimation-of-corrective-drifts}

As discussed in Sec.~\ref{sec:fdt-nonlocal}, whenever ${\rm div}(\mathcal{Q}\nabla H)\neq 0$, which is itself a function of the instantaneous magnetic configuration $\mathcal{M}$, this indicates that a drift term is missing in Eq.~(\ref{eq:probability-current}). In more general terms, this means that the reversible part of Eq.~(\ref{eq:probability-current}) is energy conserving \textit{but not volume preserving} on the manifold $\mathcal{N}$: in this case, the reversible probability flow is compressible within $\mathcal{N}$ and generates an equilibrium probability current whose divergence prevents the Gibbs density from being stationary when the Einstein-like relation for $\mathscr{D}$ [Eq.~(\ref{eq:diffusion-matrix})] is used. In such a case, the main role of $u$, as defined in Eq.~(\ref{eq:missing-term}), is to restore stationarity by compensating this compressibility through the dissipative channel. This is, by construction and as expected, never a problem in the scalar-$\alpha$ case, i.e., when $\alpha_{ij}=\alpha\delta_{ij}$: the $i$-th element of $\mathcal{Q}\nabla H$ is $(\mathcal{Q}\nabla H)_i=\gamma(1+\alpha^2)^{-1}\vec{m}_i\times\nabla_{\vec{m}_i}H$, so that ${\rm div}(\mathcal{Q}\nabla H)=0$, $\forall\mathcal{M}$, exactly \footnote{This is not strictly true when $\alpha_{ij}$ is a $3\times 3$ tensor in spin space \cite{Steiauf2008,Fanhle2011,Thonig2018}. Consider, for instance, a single unit spin $\vec{n}$ with a constant local damping tensor $\alpha=\text{diag}(a,a,c)$, where $a,c>0$. In this case, $\mathcal{Q}\nabla H=\gamma f(n_z)\vec{n}\times\nabla H$, with $f(n_z)=[1+ac+a(a-c)n_z^2]^{-1}$. For an applied magnetic field $\vec{h}=(h_x,0,0)$ in the $x$ direction and a resulting Zeeman interaction $H=-h_xn_x$, we find $\text{div}(\mathcal{Q}\nabla H)=\gamma h_xn_yf'(n_z)$, which is nonzero for $a\neq c$, but vanishes for $a=c$.}. However, in the case of nonlocal damping, this is no longer guaranteed: in general, ${\rm div}(\mathcal{Q}\nabla H)=\sum_{ab}(\nabla_a\mathcal{Q}^{ab})\nabla_b H$, where here the indices $a,b$ refer to local coordinates on the spin manifold. This explicitly shows that the antisymmetry of $\mathcal{Q}$ is not sufficient to imply ${\rm div}(\mathcal{Q}\nabla H)=0$, $\forall\mathcal{M}$. In fact, analytically solvable toy models with ${\rm div}(\mathcal{Q}\nabla H)\neq0$ provide an initial guide: $\nabla\psi$ may be nonzero for particular chiral, noncollinear spin configurations and become especially relevant in heterogeneous systems, such as interfaces and disordered materials (see Appendix \ref{sec:solvable-benchmark-equilibrium-corrections} and \footnote{One simple analytically solvable case is a triangular spin cluster with
$\vec{e}_1=(0,0,1)$,
$\vec{e}_2=(\sin\theta_2,0,\cos\theta_2)$, and
$\vec{e}_3=(0,\sin\theta_3,\cos\theta_3)$.
All spin pairs interact through a ferromagnetic Heisenberg coupling of strength $-J$ ($J>0$), and the damping matrix is
\begin{equation}
\mathcal{A}=
\begin{pmatrix}
\alpha_{11} & \alpha_{12} & \alpha_{12} \\
\alpha_{12} & \alpha_{11} & \alpha_{12} \\
\alpha_{12} & \alpha_{12} & \alpha_{11}
\end{pmatrix}
\otimes\mathbbm{1}_3,
\end{equation}
which is positive definite for $\alpha_{11}>0$ and
$-\alpha_{11}/2<\alpha_{12}<\alpha_{11}$.
In this case, the numerator of the analytical expression factorizes as
\begin{widetext}
\begin{equation}
\label{eq:div-in-triangle}
{\rm div}(\mathcal{Q}\nabla H)\propto{}
2\gamma J\alpha_{11}\alpha_{12}^4
(\alpha_{11}-\alpha_{12})^3
\left[1+(\alpha_{11}-\alpha_{12})^2\right]\sin\theta_2\sin\theta_3
\cos\theta_2\cos\theta_3
(1-\cos\theta_2)(1-\cos\theta_3)
(\cos\theta_2-\cos\theta_3).
\end{equation}
\end{widetext}
This contribution is \textit{eighth} order in the damping parameters and is therefore strongly suppressed, but not identically zero. Equation~(\ref{eq:div-in-triangle}) recovers the scalar-$\alpha$ result ${\rm div}(\mathcal{Q}\nabla H)=0$ when $\alpha_{12}=0$. A generic noncoplanar configuration with nonzero chirality can produce a nonzero divergence, although special angles may still make it vanish. Less symmetric systems with inequivalent exchange couplings can generate contributions of lower order in the damping and thus substantially larger divergences. We may therefore expect $\nabla\psi$ to be nonzero for certain chiral, noncollinear spin configurations and to be particularly relevant in heterogeneous systems, including interfaces and chemically disordered materials. A small solvable example with significantly lower order -- \textit{second} order in the damping parameters -- is discussed in Appendix \ref{sec:solvable-benchmark-equilibrium-corrections}.}). Special cases corresponding to stationary configurations on the spin manifold, for which the manifold gradient vanishes, $\nabla H =0$, such as the fully ferromagnetic (monodomain) configuration,\footnote{This holds only if the spin Hamiltonian contains no terms that break the site-wise condition $\vec{B}_i\parallel\vec{m}_i$, such as DMI contributions whose effective field contribution to $\vec{B}_i$ does not cancel by symmetry. One example is DMI emerging at low-symmetry interfaces.} make the divergence of the field $\mathcal{Q}\nabla H$ vanish. Nevertheless, one should not expect a zero divergence in general.

Since $\psi\equiv\psi(\mathcal{M})$ explicitly depends on $\mathcal{M}$, the numerical estimation of $\nabla\psi$ is not, \textit{a priori}, a trivial task. One way to solve Eq.~(\ref{eq:defining-psi}) is to expand $\psi(\mathcal{M})$ in a set of $n_{\rm base}$ basis functions $\Phi_{\ell}(\mathcal{M})$, where $\ell=1,\ldots,n_{\rm base}$:
\begin{equation}
\label{eq:psi-expansion}
\psi(\mathcal{M})=\sum_{\ell=1}^{n_{\rm base}}c_{\ell}\Phi_{\ell}(\mathcal{M}),
\end{equation}
and therefore $\nabla\psi=\sum_{\ell=1}^{n_{\rm base}}c_{\ell}\nabla\Phi_{\ell}$. For any scalar test function $\varsigma$, Eq.~(\ref{eq:defining-psi}) can be written as \footnote{Let $\varsigma:\mathcal{N}\rightarrow\mathbb{R}$ be a smooth scalar test function. Multiplying Eq.~(\ref{eq:defining-psi}),
${\rm div}(\rho_{\rm eq}\Gamma\nabla\psi)=-\rho_{\rm eq}{\rm div(\mathcal{Q}\nabla H)}$, by $\varsigma$ and integrating over $\mathcal{N}$ gives
\begin{equation}
\int_{\mathcal{N}}\varsigma\,{\rm div}(\rho_{\rm eq}\Gamma\nabla\psi)dV_{\mathcal{N}}
=-\int_{\mathcal{N}}\varsigma\rho_{\rm eq}{\rm div}(\mathcal{Q}\nabla H)dV_{\mathcal{N}}.
\end{equation}
Since $\mathcal{N}$ has no boundary, integration by parts yields
\begin{equation}
\label{eq:new-form-of-elliptic-eq}
\int_{\mathcal{N}}\rho_{\rm eq}(\nabla\varsigma\cdot\Gamma\nabla\psi)dV_{\mathcal{N}}
=-\int_{\mathcal{N}}\rho_{\rm eq}(\nabla\varsigma\cdot\mathcal{Q}\nabla H) dV_{\mathcal{N}}.
\end{equation}
Using the equilibrium average defined in the main text [Eq. (\ref{eq:gibbs-averg-def})], Eq.~(\ref{eq:new-form-of-elliptic-eq}) becomes
\begin{equation}
\left\langle\nabla\varsigma\cdot\Gamma\nabla\psi\right\rangle_{\rm eq}=-\left\langle\nabla\varsigma\cdot\mathcal{Q}\nabla H\right\rangle_{\rm eq},
\end{equation}
also expressed in Eq. (\ref{eq:elliptical-eq-with-test-function}).}
\begin{equation}
\label{eq:elliptical-eq-with-test-function}
\left\langle\nabla\varsigma\cdot\Gamma\nabla\psi\right\rangle_{\rm eq}=-\left\langle\nabla\varsigma\cdot\mathcal{Q}\nabla H\right\rangle_{\rm eq}.
\end{equation}

If we choose $\varsigma=\Phi_k$, we obtain
\begin{equation}
\label{eq:galerkin-system-1}
\sum_{\ell=1}^{n_{\rm base}}c_{\ell}\left\langle\nabla\Phi_k\cdot\Gamma\nabla\Phi_{\ell}\right\rangle_{\rm eq}=-\left\langle\nabla\Phi_k\cdot\mathcal{Q}\nabla H\right\rangle_{\rm eq},
\end{equation}
and thus a linear system of the type
\begin{equation}
\label{eq:galerkin-system-2}
\sum_{\ell=1}^{n_{\rm base}}\mathfrak{A}_{k\ell}c_{\ell}=\mathfrak{b}_k\Rightarrow\mathfrak{A}c=\mathfrak{b},
\end{equation}
where the matrix $\mathfrak{A}\in\mathbb{R}^{n_{\rm base}\times n_{\rm base}}$ and the vector $\mathfrak{b}\in\mathbb{R}^{n_{\rm base}}$ have elements $\mathfrak{A}_{k\ell}\equiv\left\langle\nabla\Phi_k\cdot\Gamma\nabla\Phi_{\ell}\right\rangle_{\rm eq}$ and $\mathfrak{b}_k\equiv -\langle\nabla\Phi_k\cdot\mathcal{Q}\nabla H\rangle_{\rm eq}$. Importantly, the coefficients $c_{\ell}$ can be determined prior to the dynamics. The resulting correction field is then evaluated during the dynamics as $\nabla\psi(\mathcal{M})=\sum_{\ell}c_{\ell}\nabla\Phi_{\ell}(\mathcal{M})$. This method, which leads to a Galerkin system for the expansion coefficients $c_{\ell}$, has at least two advantages: (\textit{i}) although the pre-processing phase may be computationally expensive, it needs to be performed only once for a given Hamiltonian, temperature, damping tensor, and basis set, since the configurational dependence is carried by the basis functions and their gradients; and (\textit{ii}) it avoids the direct calculation of ${\rm div}(\Gamma\nabla\psi)$, or, equivalently, several expensive estimates of ${\rm div}(\Gamma\nabla\Phi_{\ell})$ for every basis function and for every sampled configuration $\mathcal{M}$.

However, a question remains: what are appropriate choices for the basis functions $\Phi_{\ell}$? The answer is directly linked to the formulation of Eq.~(\ref{eq:new-eq-of-motion-3}): the correction $\psi$ is a scalar function on the same manifold as the spin Hamiltonian, and its gradient enters the dissipative drift in the same manner as an effective field. Therefore, a natural choice is to employ a spin-cluster expansion in real spherical harmonics \cite{Drautz2004,Szunyogh2011,Drautz2005}, which provides a systematic extension of the field-, anisotropy-, exchange-, and DMI-like terms. For a cluster $\mathscr{C}$ of lattice sites and a given magnetization state $\mathcal{M}$, we define the following candidate functions:
\begin{equation}
\label{eq:basis-set-ham}
\Phi_{\mathscr{C}\mathbf{l}\boldsymbol{\mathfrak{m}}}(\mathcal{M})=\prod_{i\in\mathscr{C}}\mathcal{Y}_{l_i\mathfrak{m}_i}(\vec{e}_i),\quad \{\Phi_{\ell}\}_{\ell=1}^{n_{\mathrm{base}}}\equiv\{\Phi_{\mathscr{C}\mathbf{l}\boldsymbol{\mathfrak{m}}}\},
\end{equation}
where the number of spins in $\mathscr{C}$, $n(\mathscr{C})$, is constrained by the maximum cluster size $N_{\mathrm{cl}}$ such that $1\leq n(\mathscr{C})\leq N_{\mathrm{cl}}$, $\mathcal{Y}_{l\mathfrak{m}}$ is a real spherical harmonic, and $l_i$ is restricted by the maximum angular degree $l_{\mathrm{max}}$ as $1\leq l_i\leq l_{\mathrm{max}}$. \textit{A priori}, all indices $-l_i\leq \mathfrak{m}_i\leq l_i$ are included and the truncation is cumulative, meaning that all smaller subclusters and lower angular degrees are retained; the only term \textit{a priori} excluded is the constant, because only $\nabla\psi$ enters the stochastic dynamics. In extended systems, clusters $\mathscr{C}$ can be selected using the spin Hamiltonian interaction map or the nonlocal damping kernel, subject to a given spatial cutoff. The underlying philosophy follows that established for spin Hamiltonians: although increasing the cluster size, angular degree, or spatial range may improve the approximation of $\psi$, the most relevant contributions are system-dependent rather than universal. As a consequence, these parameters alone cannot serve as the primary criteria for selecting the basis functions.

Before applying any cluster and cutoff selections based on the interaction map or the damping kernel, one must address more general rules that specifically target the main practical limitation of this approach: the number of functions in Eq.~(\ref{eq:basis-set-ham}) grows rapidly with both the cluster order and the angular cutoff $l_{\mathrm{max}}$, scaling as $n_{\mathrm{base}}\sim l_{\mathrm{max}}^{2 N_{\mathrm{cl}}}$. Therefore, one should systematically exploit symmetry constraints to maximally reduce $n_{\mathrm{base}}$. In this context, two useful selection rules emerge. First, if the source term on the right-hand side of Eq.~(\ref{eq:defining-psi}), $s=-\mathrm{div}(\mathcal{Q}\nabla H)$, satisfies, for every configuration $\mathcal{M}$,
\begin{equation}
\label{eq:symmetry-s-fun}
s(-\mathcal{M})=\varpi s(\mathcal{M}),
\end{equation}
where $\varpi=\pm 1$, and if the operator $\mathcal{L}_{\rho}f\equiv \rho_{\mathrm{eq}}^{-1}\mathrm{div}(\rho_{\mathrm{eq}}\Gamma\nabla f)$ on the left-hand side of Eq.~(\ref{eq:defining-psi}) is invariant under this transformation, then each product in Eq.~(\ref{eq:basis-set-ham}) acquires a factor $(-1)^{\sum_{i\in\mathscr{C}}l_i}$. Consequently, only the products that satisfy
\begin{equation}
\label{eq:condition-1}
(-1)^{\sum_{i\in\mathscr{C}}l_i}=\varpi
\end{equation}
should be retained. Second, if both $\mathcal{L}_{\rho}$ and the source are invariant under continuous global spin rotations about the quantization axis [i.e., under $U(1)$ symmetry], only products satisfying
\begin{equation}
\label{eq:condition-2}
\sum_{i\in\mathscr{C}}\mathfrak{m}_i=0
\end{equation}
are required in the complex spherical harmonic representation before forming the real functions $\mathcal{Y}_{l\mathfrak{m}}$. These are just two examples of selection rules derived from the more general principle of projecting the candidate functions of Eq.~(\ref{eq:basis-set-ham}) onto the symmetries of the source $s$. A more concrete example of a trimer, for which analytical expressions can be obtained, is provided in Appendix~\ref{sec:solvable-benchmark-equilibrium-corrections}.

We now turn to the noise-induced Stratonovich correction, $r_L$. When both the damping matrix $\mathcal{A}$ and the noise factor $\mathcal{S}_{\mathcal{A}}$ of Eq. (\ref{eq:a-square-root}) are independent of the magnetic configuration, the divergences in Eq. (\ref{eq:r-l-definition}) can be evaluated analytically, giving an exact expression for this field. Defining
\begin{equation}
\label{eq:definition-of-matrix-R}
\mathsf{R}=(\mathbbm{1}-\mathcal{CA})^{-1}
\end{equation}
and the vector
\begin{equation}
\label{eq:definition-of-vector-kappa}
{\kappa}_i=\begin{pmatrix}
(\mathsf R_{ii})_{zy}-(\mathsf R_{ii})_{yz}\\
(\mathsf R_{ii})_{xz}-(\mathsf R_{ii})_{zx}\\
(\mathsf R_{ii})_{yx}-(\mathsf R_{ii})_{xy}
\end{pmatrix},
\end{equation}
where $\mathsf{R}_{ii}$ is the $3\times3$ diagonal block associated with site $i$, and $(\mathsf{R}_{ii})_{\mu\nu}$ denotes its $(\mu,\nu)$ element, one can write
\begin{equation}
\label{eq:full-def-of-rl}
r_L=-k_BT\mathcal{QA}{\kappa},
\end{equation}
where ${\kappa}\equiv\left({\kappa}_1,\ldots,{\kappa}_N\right)^T\in\mathbb{R}^{3N}$. Eq. (\ref{eq:full-def-of-rl}) is valid for any system size under these assumptions. For sufficiently small systems, a direct evaluation of $r_L$ can be computationally inexpensive since $\mathsf{R}$ is a $3N\times 3N$ matrix. In the general case, however, obtaining all diagonal blocks of $\mathsf{R}$ can be impeditive, since $\mathsf{R}$ is typically a dense inverse and realistic magnetic systems are composed of thousands or more spins. This makes stochastic estimation via the Hutchinson method, as discussed in Appendix \ref{sec:hutchinson-estimator}, a practical alternative. The use of Eq. (\ref{eq:full-def-of-rl}) has, whenever computable in reasonable time, a clear advantage, since it does not depend on any stochastic trace estimation, as illustrated by the trimer benchmark in Appendix \ref{sec:solvable-benchmark-equilibrium-corrections}.

\begin{figure}[htb] 
\centering 
\includegraphics[width=1.00\linewidth]{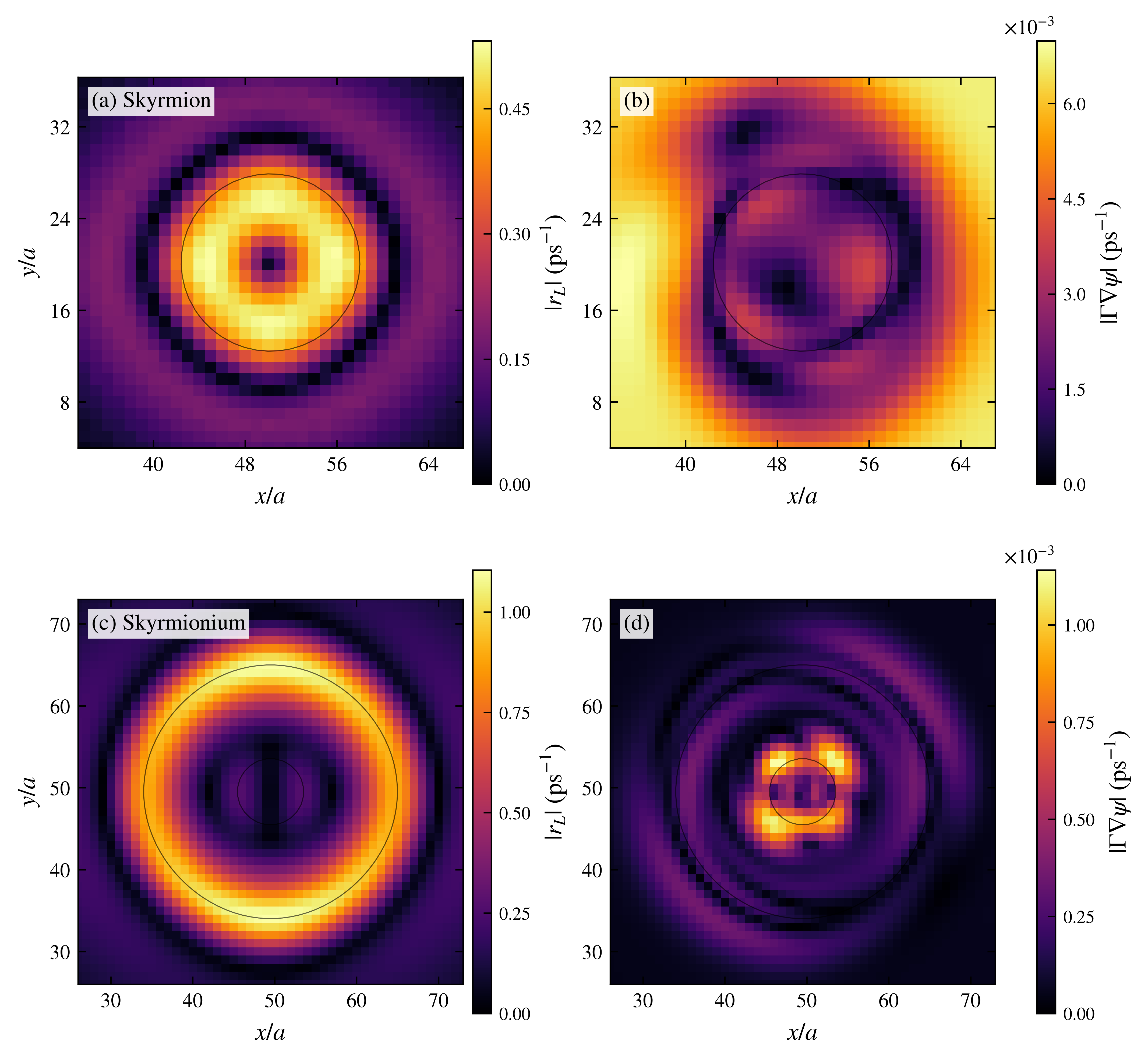}
\caption{\textbf{Example of the corrective drifts.} Site-resolved magnitudes of the corrective drifts $|r_L|$ (a,c) and $|\Gamma\nabla\psi|$ (b,d), in ps$^{-1}$, for a skyrmion (a,b) and a skyrmionium (c,d), using the nonlocal Gilbert damping kernels and model parameters specified in Sections \ref{sec:single-skyrmion-toy-model} and \ref{sec:single-skyrmionium-toy-model}. Black contours mark $e_z=0$, and $a$ denotes the lattice parameter.} 
\label{fig:example-corrective-drifts} 
\end{figure}

Figure \ref{fig:example-corrective-drifts} shows an example of the site-resolved magnitudes of the corrective drifts $|r_L|$ and $|\Gamma\nabla\psi|$, in ps$^{-1}$, for skyrmion [Fig. \ref{fig:example-corrective-drifts} (a,b)] and skyrmionium [Fig. \ref{fig:example-corrective-drifts} (c,d)] states, using the nonlocal Gilbert damping kernels and model parameters defined in Sections  \ref{sec:single-skyrmion-toy-model} and \ref{sec:single-skyrmionium-toy-model}, respectively. In this case, the scalar field $\psi$ is estimated via the Galerkin expansion described above, using clusters of up to three spins and $2^{14}$ equilibrium configurations, while the field $r_L$ is computed via the Hutchinson method, using $2^4$ independent repetitions of $2^{12}$ probes each, for a total of $2^{16}$ probes per magnetic texture -- more details are given in Appendix~\ref{sec:hutchinson-estimator}. As one can see, for the chosen nonlocal damping kernels, the peak magnitudes of the noise-induced Stratonovich correction, $|r_L|$, are approximately two to three orders of magnitude larger than those of $|\Gamma\nabla\psi|$, suggesting that the former provides the larger instantaneous correction in these examples. However, both fields are configuration-dependent, so this hierarchy does not need to persist throughout the whole dynamics. 

\section{Numerical results I. deterministic dynamics}\label{sec:resultados}
\subsection{Single skyrmion toy model}
\label{sec:single-skyrmion-toy-model}

\begin{figure}[htb]
\centering
\includegraphics[width=0.8\linewidth]{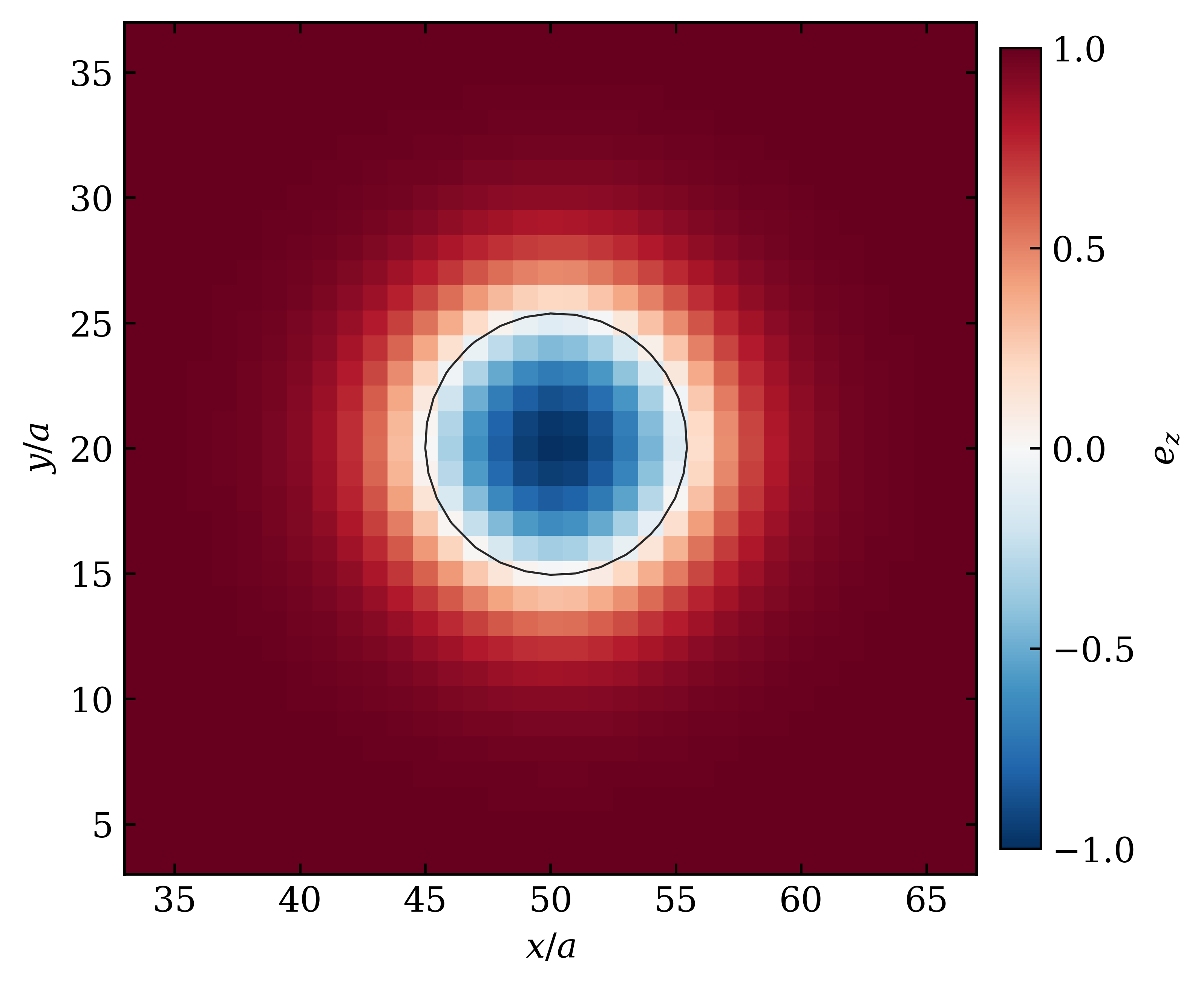}
\caption{\textbf{Skyrmion.} Initial magnetic configuration used in the dynamical simulations, represented by the out-of-plane spin component $e_z$. The texture corresponds to a metastable state of the spin Hamiltonian in Eq.~(\ref{eq:hamiltonian-example}). Spatial coordinates are given in units of the lattice parameter $a$, and the black contour marks $e_z=0$.}
\label{fig:skyrmion-configuration}
\end{figure}

To inspect the consequences of Gilbert damping nonlocality for the dynamical behavior of magnetic systems, we first consider a simple toy model: a single metastable ferromagnetic skyrmion in a 2-dimensional periodic film, as shown in Fig.~\ref{fig:skyrmion-configuration}. The system consists of a $100\times 40$ square lattice of spins with lattice parameter $a=1$\AA, periodic boundary conditions in both in-plane directions ($xy$), and perpendicular magnetic anisotropy, described by the following spin Hamiltonian $H$:
\begin{equation}
\label{eq:hamiltonian-example}
H=-J\sum_{\langle ij\rangle_1}\vec{e}_i\cdot\vec{e}_j-\sum_{\langle ij\rangle_1}\vec{D}_{ij}\cdot\left(\vec{e}_i\times\vec{e}_j\right)+K\sum_i(\vec{e}_i\cdot\vec{e}_z)^2,
\end{equation}
where $i,j$ label lattice sites, $\langle ij\rangle_1$ denotes nearest-neighbor pairs, $J=2$~mRy, $|\vec{D}_{ij}|=D=0.12J$, and $K=-0.06J/a^3$. The DM vector $\vec{D}_{ij}$ lies in the plane and is perpendicular to the bond direction $\vec{r}_{ij}=\vec{r}_i-\vec{r}_j$, and each site carries a magnetic moment with the same magnitude $|\vec{m}_i|=1\,\mu_B$. We apply a current density $\vec{j}=j\vec{e}_x$ along the longitudinal ($x$) direction. The current-induced spin dynamics is described by the Zhang-Li spin-transfer torque (ZL-STT) mechanism \cite{Zhang2004}, included in the dynamical equation [see Eqs.~(\ref{eq:ll-type-equation-2}) and (\ref{eq:transformation-R})]. The torque term, to be considered in the transformation of Eq. (\ref{eq:transformation-R}), reads
\begin{equation}
\label{eq:stt-torque-term}
\vec{\tau}_i^{\rm STT}
=-(\vec{v}_s\cdot\nabla)\vec{e}_i
+\beta\,\vec{e}_i\times\left[(\vec{v}_s\cdot\nabla)\vec{e}_i\right],
\end{equation}
with $\vec{v}_s=v_s\vec{e}_x=\chi j \vec{e}_x$ the spin drift velocity, where $\chi$ is a conversion factor for fixed magnetic and transport parameters \cite{Zhang2004}, and $\beta$ denotes the nonadiabaticity constant, set to $\beta=0.3$ ($\beta>\alpha$).

\begin{figure}[htb]
\centering
\includegraphics[width=1.00\linewidth]{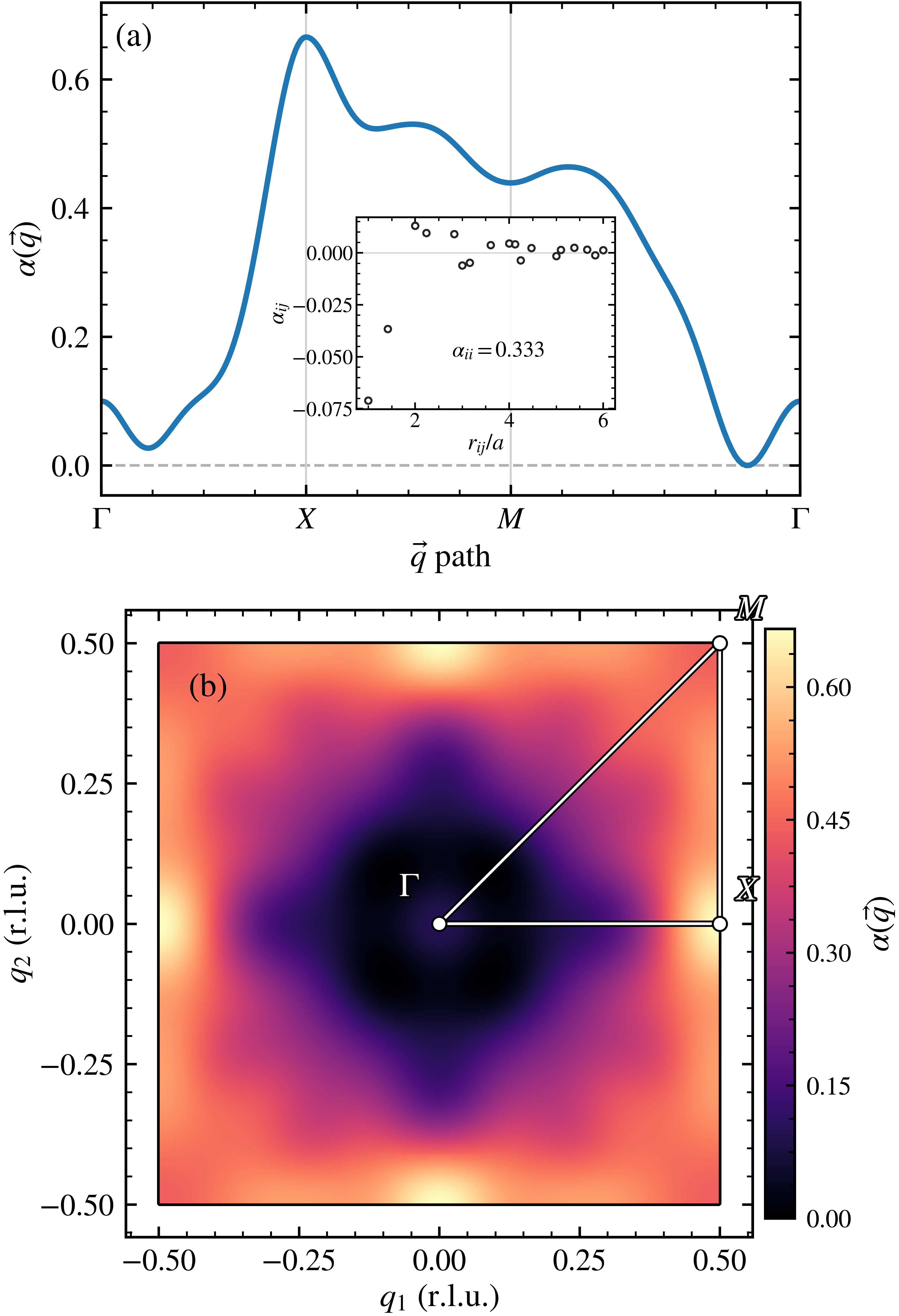}
\caption{\textbf{Representative nonlocal Gilbert damping profile used in the single skyrmion toy model.} (a) Fourier transformed damping $\alpha(\vec{q})$ along the high-symmetry path $\Gamma$-$X$-$M$-$\Gamma$, which, for a translationally invariant damping kernel, gives the damping strength associated with the spin wave mode of wavevector $\vec{q}$. The inset shows the corresponding real space damping parameters $\alpha_{ij}$ as a function of the normalized pair distance $r_{ij}/a$, with the on-site value $\alpha_{ii}$ indicated separately. (b) Map of $\alpha(\vec{q})$ over the first Brillouin zone, where $q_1$ and $q_2$ denote the Cartesian wavevector components in reciprocal lattice units (r.l.u.). The high-symmetry path used in (a) is superimposed in white.}
\label{fig:alpha_q_path1}
\end{figure}

The Gilbert damping is set up as follows. For the scalar-$\alpha$ case, we consider a purely local damping, $\alpha_{ij}=\alpha\delta_{ij}$, with $\alpha=0.1$ at every site. In the nonlocal case, the damping matrix is constructed to satisfy $\alpha_{ij}=\alpha_{ji}$, an off-site envelope $|\alpha_{ij}|\sim r_{ij}^{-2}$ for $i\neq j$ \cite{Lu2023,Thonig2018,Nagyfalusi2024}, and $\sum_j\alpha_{ij}=\alpha=0.1$ at every site $i$, while remaining positive definite. We further choose $\alpha_{ii}\simeq 5\max_{j\neq i}|\alpha_{ij}|$. This is a heuristic scale of the same order as that found for metallic magnetic systems, where the on-site contribution generally dominates but sizable off-site terms can occur (e.g. in fcc Ni \cite{Lu2023}). Figure~\ref{fig:alpha_q_path1} shows the Fourier transformed damping $\alpha(\vec{q})=\sum_j\alpha_{ij}e^{-i\vec{q}\cdot\vec{r}_{ij}}$, with $\vec{q}$ the magnon wavevector, along the high-symmetry path $\Gamma$-$X$-$M$-$\Gamma$ [Fig.~\ref{fig:alpha_q_path1}(a)] and over the full first Brillouin zone [Fig.~\ref{fig:alpha_q_path1}(b)], where both its magnitude and angular structure can be seen. 

For each longitudinal current amplitude $j=n j_0$, with $n=5,10,\ldots,70$ and $j_0=2.82\times10^{12}$~A/m$^2$, we simulate $N_t=1.2\times10^5$ time steps with $h=10^{-16}$~s, corresponding to a total simulation time of 12~ps, using the deterministic limit of the GSIB scheme (Algorithm~\ref{alg:generalized-sib}) \footnote{In the deterministic limit ($T=0$), both the stochastic term defined in Eq.~(\ref{eq:eta-definition-code}) and the Stratonovich noise-induced drift $r_L$ [Eq.~(\ref{eq:r-l-definition})] vanish exactly. At the same time, we set $\nabla\psi=0$, since this correction was introduced to restore the stationarity of the Gibbs distribution in the $T>0$ stochastic dynamics and is not part of the original deterministic Gilbert equation.}. The $x$ and $y$ components of the skyrmion drift velocity, $v_x$ and $v_y$, are extracted from linear fits to the corresponding skyrmion center coordinates, $X(t)$ and $Y(t)$. To exclude an eventual initial transient associated with the onset of the current and possible relaxation or deformation of the magnetic texture, the first 25\% of the trajectory is discarded, and the velocities are obtained from the stationary time window $3~\mathrm{ps}\leq t\leq12~\mathrm{ps}$. The skyrmion Hall angle is then defined as
\begin{equation}
\label{eq:skyrmion-hall-angle-def}
\vartheta_{\rm Sk}=\operatorname{atan2}(v_y,v_x).
\end{equation}

In the deterministic regime, $\vartheta_{\rm Sk}$ is found to be essentially independent of the current magnitude $j$ over the range considered. A clear effect of damping nonlocality is nevertheless observed: the nonlocal model systematically gives $\vartheta_{\rm Sk}^{\rm NL}>\vartheta_{\rm Sk}^{\rm L}$, as summarized in Table~\ref{tab:sk-hall-comparison} -- for the present model parameters, an increase of about $18\%$. At the same time, the skyrmion drift speed, $v=\sqrt{v_x^2+v_y^2}$,
is only weakly affected. For example, at the largest current considered, $j=70j_0$, we obtain $v^{\rm L}=1258$~m/s and $v^{\rm NL}=1263$~m/s, corresponding to a variation of only about $0.4\%$. In these simulations, the dynamics occurs so that the skyrmion deformation, as defined by the relative asymmetry of the dissipative tensor eigenvalues \cite{Masell2020}, is of the order of $10^{-3}$. 

\begin{table}[!tbp]
    \centering
    \caption{Skyrmion Hall angle $\vartheta_{\rm Sk}$ in the deterministic regime for the single skyrmion toy model defined in Sec.~\ref{sec:single-skyrmion-toy-model}, using local/scalar-$\alpha$ (L) and nonlocal (NL) Gilbert damping.}
    \label{tab:sk-hall-comparison}
    \begin{tabular}{@{}cc@{}}
        \toprule
        \textbf{Damping model} & \textbf{$\vartheta_{\rm Sk}$} \\
        \midrule
        Local/scalar-$\alpha$ (L)    & $13.08^\circ$ \\
        Nonlocal (NL) & $15.45^\circ$ \\
        \bottomrule
    \end{tabular}
\end{table}

Because the skyrmion deformation is very small, the results can be interpreted within a rigid texture Thiele description \cite{Thiele1973,Kim2015,Yuan2016}. We consider the \textit{ansatz} $\vec{e}_i(t)=\vec{e}_0(\vec{r}_i-\vec{R}(t))$, where $\vec{e}_0$ is a reference texture with the skyrmion centered at the origin and $\vec{R}(t)=(X(t),Y(t))$ is the skyrmion center collective coordinate. The corresponding skyrmion velocity is $\vec{v}=d\vec{R}/dt$.

Projecting Eq.~(\ref{eq.LLG}), including $\vec{\tau}_i^{\,\rm STT}$ [Eq.~(\ref{eq:stt-torque-term})], onto the translational modes $\partial_x\vec{e}_i$ and $\partial_y\vec{e}_i$ gives the generalized Thiele equation
\begin{equation}
\label{eq:thiele-like-eq}
\vec{G}\times(\vec{v}_s-\vec{v})
+\beta\,\mathsf{D}^{(0)}\vec{v}_s
-\mathsf{D}^{(\alpha)}\vec{v}
=\vec{F}.
\end{equation}
This structure is consistent with earlier formulations incorporating nonlocal dissipation, such as Ref.~\cite{Yuan2016}. Here, however, the nonlocal damping enters directly through the site-resolved real space kernel $\alpha_{ij}$, rather than through a continuum gradient representation parameterized by a single nonlocal coefficient \cite{Yuan2016}. Consequently, $\mathsf{D}^{(\alpha)}$ retains the spatial structure encoded in the atomistic damping.

In Eq. (\ref{eq:thiele-like-eq}), $\vec{G}=G\vec{e}_z$ is the gyrovector with $G=\sum_i\vec{e}_i\cdot
(\partial_x\vec{e}_i\times\partial_y\vec{e}_i)=4\pi Q$, where $Q$ is the spin texture topological charge, and
\begin{equation}
\label{eq:thiele-dissipative-tensors}
\mathsf{D}_{\mu\nu}^{(0)}
=
\sum_i
\partial_\mu\vec{e}_i\cdot\partial_\nu\vec{e}_i,
\quad
\mathsf{D}_{\mu\nu}^{(\alpha)}
=
\sum_{ij}
\alpha_{ij}\,
\partial_\mu\vec{e}_i\cdot\partial_\nu\vec{e}_j,
\end{equation}
where $\mu,\nu\in\{x,y\}$ and $\partial_\mu\vec{e}_i$ denotes the spatial derivative of the reference texture evaluated at site $i$. For a translationally invariant damping kernel, $\mathsf{D}^{(\alpha)}$ in Eq. (\ref{eq:thiele-dissipative-tensors}) can also be written in reciprocal space as:
\begin{equation}
\label{eq:reciprocal-space-d-alpha}
\mathsf{D}_{\mu\nu}^{(\alpha)}=\sum_{\vec{q}}\alpha(\vec{q})[\vec{u}_{\mu}^{\star}(\vec{q})\cdot\vec{u}_{\nu}(\vec{q})],
\end{equation}
where $\vec{u}_{\mu}(\vec{q})=(\sqrt{N})^{-1}\sum_i e^{-i\vec{q}\cdot\vec{r}_i}\partial_{\mu}\vec{e}_i$, and $\alpha(\vec{q})=\sum_j \alpha_{ij} e^{-i\vec{q}\cdot(\vec{r}_i-\vec{r}_j)}$, and the sum runs over the full Brillouin zone.

We refer to $\mathsf{D}^{(0)}$ as the dissipative tensor and to $\mathsf{D}^{(\alpha)}$ as the nonlocal damping-weighted dissipative tensor. For the present model, the scalar-$\alpha$ limit $\alpha_{ij}=\alpha\delta_{ij}$ gives $\mathsf{D}^{(\alpha)}=\alpha\mathsf{D}^{(0)}$, recovering the usual Thiele form. The generalized force $\vec{F}$ is nonzero for a position-dependent potential or pinning landscape, but vanishes exactly for the homogeneous periodic system considered here.

By defining the $90^\circ$ rotation matrix $\mathsf{J}$ by
\begin{equation}
\label{eq:definition-of-matrix-J}
\mathsf{J}=
\begin{pmatrix}
0 & -1 \\
1 & 0
\end{pmatrix},
\end{equation}
Eq.~(\ref{eq:thiele-like-eq}) can then be rewritten as
\begin{equation}
\left(4\pi Q\mathsf{J}+\mathsf{D}^{(\alpha)}\right)\vec{v}
=
\left(4\pi Q\mathsf{J}+\beta\mathsf{D}^{(0)}\right)\vec{v}_s.
\end{equation}

In the rigid-texture approximation, the gyrovector and dissipative tensors are independent of the current amplitude, and therefore
\begin{equation}
\label{eq:thiele-relation-between-u-v}
\vec{v}=\mathsf{M}\vec{v}_s,
\end{equation}
where $\mathsf{M}=(4\pi Q\mathsf{J}+\mathsf{D}^{(\alpha)})^{-1}(4\pi Q\mathsf{J}+\beta\mathsf{D}^{(0)})$ is the current-induced mobility matrix. Since $\vec{v}_s=\chi j\vec{e}_x$, it follows that $v_x=\chi j\,\mathsf{M}_{xx}$ and  $v_y=\chi j\,\mathsf{M}_{yx}$, and hence
\begin{equation}
\label{eq:thiele-hall-ratio}
\frac{v_y}{v_x}
=\frac{\mathsf{M}_{yx}}{\mathsf{M}_{xx}}.
\end{equation}

Thus, within this rigid translation regime, $\vartheta_{\rm Sk}$ [Eq.~(\ref{eq:skyrmion-hall-angle-def})] is indeed expected to be independent of the current amplitude. Importantly, this example shows that fixing the uniform mode damping, $\alpha(\vec{q}=0)$, does not fix $\mathsf{D}^{(\alpha)}$: the latter is a projection of the real space damping onto spatial gradients of the magnetization texture, and probes the finite-$\vec{q}$ structure of the dissipation. This is a direct mechanism by which local and nonlocal damping can yield different  $\vartheta_{\rm Sk}$'s even when their uniform mode damping is identical.

The same Thiele description also explains why, in the present case, $\vartheta_{\rm Sk}$ is much more sensitive to damping nonlocality than the skyrmion drift speed. Let us define $\Delta\mathsf{D}=\mathsf{D}^{(\alpha)}-\alpha\mathsf{D}^{(0)}$, which measures the change in the dissipative tensor with respect to the scalar-$\alpha$ model. Whenever $\alpha\|\mathsf{D}^{(0)}\|_2\ll |G|=4\pi|Q|$, where $\|\cdot\|_2$ denotes the spectral norm, the dynamics is dominated by the gyroscopic coupling. To leading order in $\Delta\mathsf{D}$, the difference between the nonlocal and local skyrmion velocities, $\Delta\vec{v}=\vec{v}^{\rm NL}-\vec{v}^{\rm L}$, is then (see Eq.~(\ref{eq:thiele-relation-between-u-v}))
\begin{equation}
\label{eq:delta-v-gyro-limit}
\Delta\vec{v}\simeq\frac{1}{4\pi Q}\mathsf{J}\Delta\mathsf{D}\,\vec{v}^{\rm L}.
\end{equation}

For a skyrmion texture and a damping kernel with exact or approximate $C_4$ symmetry compatible with the underlying lattice, the corresponding dissipative tensors are isotropic, or nearly isotropic, in the film plane. In this case, $\Delta\mathsf{D}\simeq\delta d\,\mathbbm{1}$, and Eq.~(\ref{eq:delta-v-gyro-limit}) gives
\begin{equation}
\Delta\vec{v}
\simeq
\frac{\delta d}{4\pi Q}\,
\mathsf{J}\vec{v}^{\rm L},
\end{equation}
where $\vec{v}^{\rm L}\cdot\Delta\vec{v}\simeq0$. Thus, to leading gyroscopic order, the change in the dissipative metric is manifested primarily as a rotation of the skyrmion velocity rather than as a change in its magnitude. Accordingly,
\begin{equation}
\label{eq:leading-order-estimation-hall}
\Delta\vartheta_{\rm Sk}
\sim
\mathscr{O}\!\left(\frac{\delta d}{4\pi Q}\right),
\end{equation}
whereas the drift speed is unchanged at this order. A numerical evaluation of the parameters and tensors entering Eq.~(\ref{eq:thiele-like-eq}) gives, through Eq.~(\ref{eq:leading-order-estimation-hall}), $\Delta\vartheta_{\rm Sk}=2.31^\circ$, in agreement with the simulations to within $3\%$.

This scenario is not necessarily true for any case that breaches the assumptions of the previous analysis, namely: dynamics dominated by the gyroscopic coupling, the symmetry of both spin texture and the damping kernel, or even the rigid-texture behavior. For example, a bubble-like skyrmion with a very thin domain wall, with the same radius, symmetry and damping kernel, is expected to produce a longitudinal velocity change as well, in addition to the transversal response, in the rigid motion limit. 

A particularly interesting case, however, is that of a single skyrmionium with an anisotropic damping kernel. This simultaneously breaks two assumptions of the preceding analysis: (\textit{i}) an ideal skyrmionium has a compensated charge, $Q=0$, and hence a vanishing gyrovector $G=0$; and (\textit{ii}) the spin texture is also circular, but the symmetry of the nonlocal damping kernel is now reduced to $C_2$, so that $\alpha(\vec{q})\neq\alpha(\mathsf{J}\vec{q})$. As we shall see, this generates a Hall-like response originating from dissipation itself rather than from residual gyrotropic coupling \cite{Nakamura2026}, spin-orbit torque term \cite{Msiska2022}, boundary-induced forces \cite{Martinez2018}, or deformations of the skyrmionium core-shell structure induced by the current \cite{Kolesnikov2018}.

\subsection{Single skyrmionium toy model}
\label{sec:single-skyrmionium-toy-model}

\begin{figure}[htb]
\centering
\includegraphics[width=0.8\linewidth]{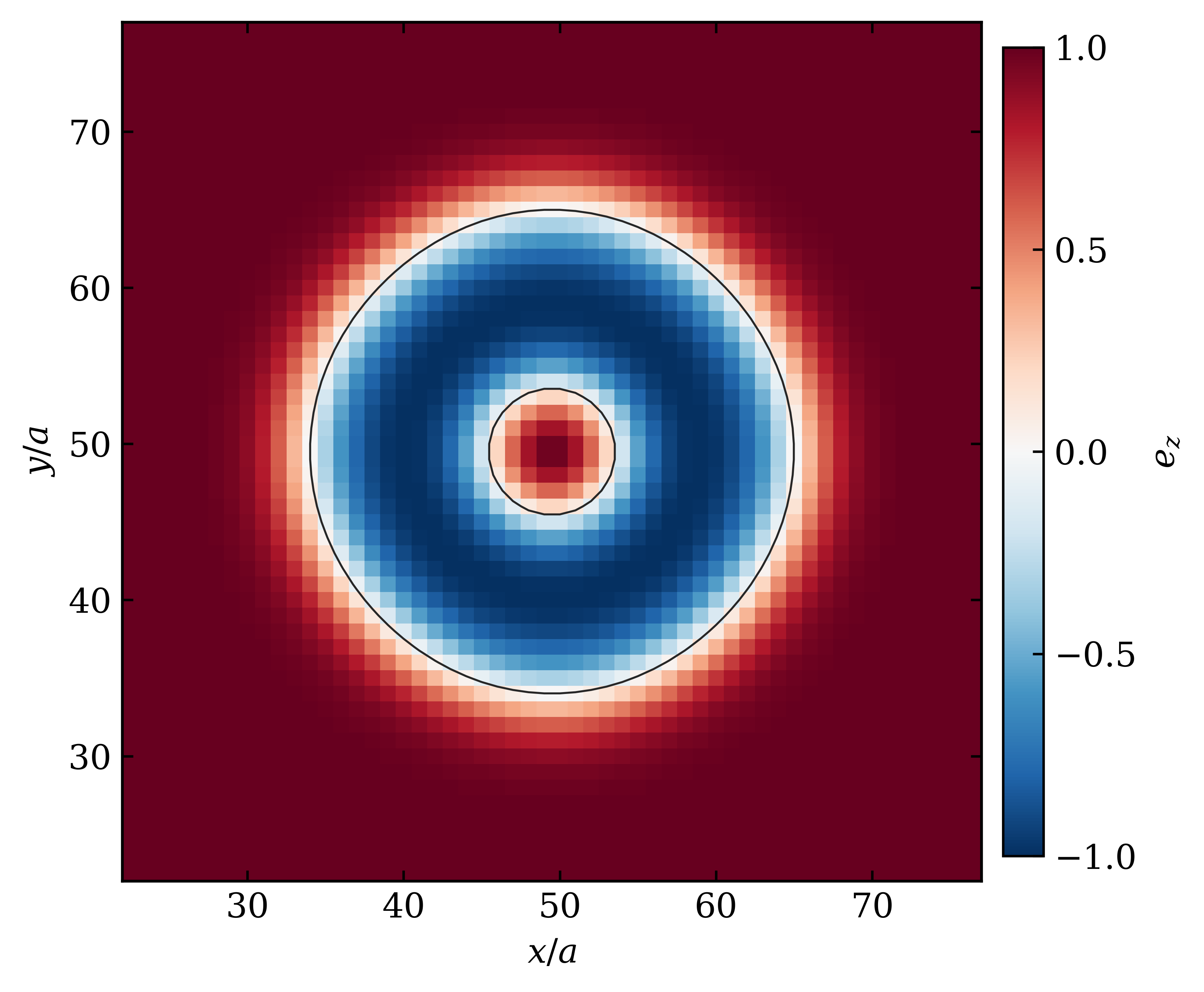}
\caption{\textbf{Skyrmionium.} Initial magnetic configuration used in the dynamical simulations, represented by the out-of-plane spin component $e_z$. The texture corresponds to a metastable state of the spin Hamiltonian in Eq.~(\ref{eq:spin-hamiltonian-skyrmionium}). Spatial coordinates are given in units of the lattice parameter $a$, and the black contours mark $e_z=0$.}
\label{fig:skyrmionium-configuration}
\end{figure}

For the skyrmionium model, we consider a $100\times100$ square lattice, with the same lattice parameter as in Sec. \ref{sec:single-skyrmion-toy-model}, and periodic boundary conditions in both in-plane directions. The used spin Hamiltonian is based on the $J_1$-$J_2$-$J_3$ classical Heisenberg model \cite{Lin2016}, in which competing ferromagnetic and antiferromagnetic interactions lead to exchange frustration \cite{Diep2019}, and, in the present case, the existence of a metastable skyrmionium state, as shown in Fig. \ref{fig:skyrmionium-configuration}.  Here, the spin Hamiltonian $H$ reads
\begin{equation}
\label{eq:spin-hamiltonian-skyrmionium}
H=-\sum_{r=1}^{3}\sum_{\langle ij\rangle_r}J_r\vec{e}_i\cdot\vec{e}_j-\sum_{\langle ij\rangle_1}\vec{D}_{ij}\cdot\left(\vec{e}_i\times\vec{e}_j\right)+K\sum_i(\vec{e}_i\cdot\vec{e}_z)^2,
\end{equation}
where $J_1=2$ mRy, $J_2=-0.2J_1$, $J_3=-0.13J_1$, $|\vec{D}_{ij}|=D=0.02 \,J_1$, and $K=-0.015J_1/a^3$. The DM vectors follow the same symmetry as the previous case ($\vec{D}_{ij}\perp\vec{e}_z$ and $\vec{D}_{ij}\perp\vec{r}_{ij}$), and $|\vec{m}_i|=1$ $\mu_B$. In this case, also using ZL-STT, we apply an in-plane current density at 45$^{\circ}$ to the $x$-axis, $\vec{j}=nj_0/\sqrt{2}(\vec{e}_x+\vec{e}_y)$, in which $\beta=\alpha=0.1$, and $n=0.05,0.10,\ldots,1.20$.

Unlike the skyrmion model, in this case the nonlocal damping is constructed directly in reciprocal space. In a real material, when nonlocal dissipation is mediated by itinerant electrons, its directional dependence is constrained by the point-group symmetry of the electronic environment \cite{Hals2014}. Even in a simple square lattice where all sites are equivalent, a twofold symmetry of the damping -- and the electronic structure -- can occur, for instance, due to the influence of a $C_{2v}$ substrate; experimental examples of that are ultrathin films of Fe(001) deposited on GaAs(001) \cite{Chen2018,Chen2023}. In the long wavelength limit, the Gilbert damping $\alpha(\vec{q})$ can be expanded w.r.t. $\vec{q}=0$ as \cite{Mankovsky2018}
\begin{equation}
\label{eq:long-wavelength-expansion-damping}
\alpha(\vec{q})=\alpha(\vec{q}=0)+\sum_{\mu\nu}\mathscr{A}_{\mu\nu}q_{\mu}q_{\nu}+\mathscr{O}(q^4),
\end{equation}
where $\mathscr{A}_{\mu\nu}=\mathscr{A}_{\nu\mu}$ is a second-rank tensor, whose relation with $\alpha_{ij}$ is $\mathscr{A}_{\mu\nu}=(-1/2)\sum_j\alpha_{ij}r_{ij}^{\mu}r_{ij}^{\nu}$, and $\alpha(\vec{q}=0)=0.1$. In systems with broken inversion symmetry, contributions odd in $\vec{q}$, including linear terms in $\vec{q}$, are allowed and describe chiral or nonreciprocal damping \cite{Freimuth2017}; such contributions are intentionally excluded from the present model. In the case of a $C_2$ symmetry of the damping kernel, then $\mathscr{A}_{xy}=\mathscr{A}_{yx}=0$, and $\mathscr{A}_{xx}\neq\mathscr{A}_{yy}$. 

For ferromagnets such as NiFe, Co, and CoFeB, it is known experimentally that the magnitude of the leading quadratic coefficient of the expansion in Eq. (\ref{eq:long-wavelength-expansion-damping}) is of the order of $0.08$-$0.10$ nm$^2$ \cite{Li2016}, although the authors do not determine its in-plane anisotropy. We thus parametrize this anisotropy by $\xi_{\mathscr{A}}$, so that $\mathscr{A}_{xx}=\mathscr{A}_0(1+\xi_{\mathscr{A}})$ and $\mathscr{A}_{yy}=\mathscr{A}_0(1-\xi_{\mathscr{A}})$, and $\mathscr{A}_0$ represents the mean nonlocal damping coefficient. A natural choice of $\mathscr{A}_0=0.09$ nm$^2$ and $\xi_{\mathscr{A}}=0.1$ yields $\mathscr{A}_{xx}=0.099$ nm$^2$ and $\mathscr{A}_{yy}=0.081$ nm$^2$, both within the limits of the experimental range reported in Ref. \cite{Li2016}.

\begin{figure}[htb]
\centering
\includegraphics[width=1.00\linewidth]{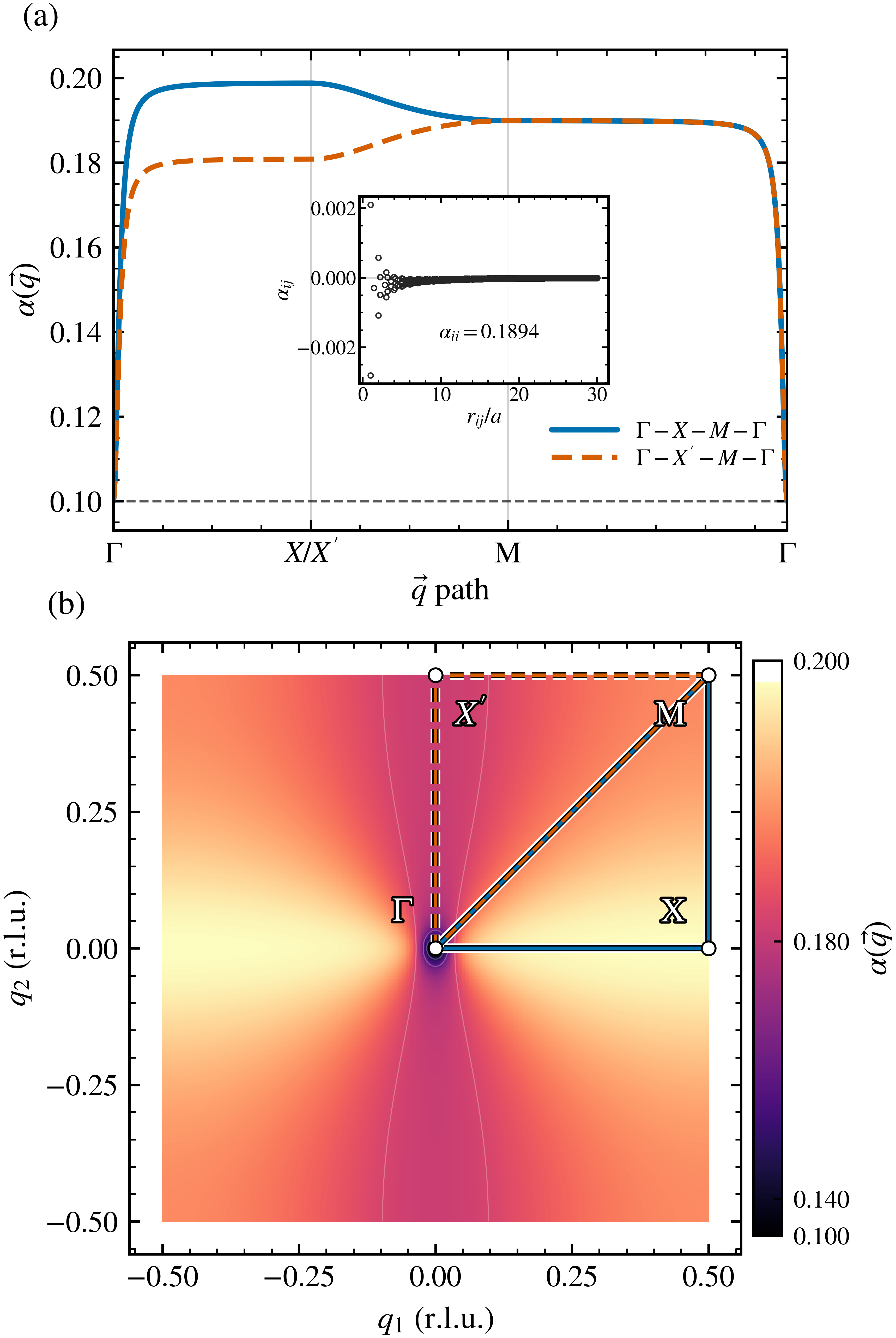}
\caption{\textbf{Representative anisotropic nonlocal Gilbert damping profile used in the single skyrmionium toy model.} (a) Fourier transformed damping $\alpha(\vec{q})$ along the high-symmetry paths $\Gamma$-$X$/$X^{\prime}$-$M$-$\Gamma$. The inset shows the corresponding real space damping parameters $\alpha_{ij}$ as a function of the normalized pair distance $r_{ij}/a$, with the on-site value $\alpha_{ii}$ indicated separately. (b) Map of $\alpha(\vec{q})$ over the first Brillouin zone, where $q_1$ and $q_2$ denote the Cartesian wavevector components in reciprocal lattice units (r.l.u.). The high-symmetry paths used in (a) are superimposed. Note that the colormap is in a nonlinear scale to better visualize the spatial variations.}
\label{fig:alpha_q_path2}
\end{figure}

However, Eq. (\ref{eq:long-wavelength-expansion-damping}) is still a long wavelength limit continuum expansion. To correctly apply it in a finite discrete lattice, we can modify it to the following expression:
\begin{equation}
\label{eq:regularized-alpha-q-expansion}
\alpha(\vec{q})=\alpha(\vec{q}=0)+\frac{\mathscr{A}_{xx}\kappa_x^2(\vec{q})+\mathscr{A}_{yy}\kappa_y^2(\vec{q})}{1+l^2[\kappa_x^2(\vec{q})+\kappa_y^2(\vec{q})]},
\end{equation}
where $\kappa_\mu=(2/a)\sin(q_\mu a/2)$. The denominator is a Padé-type regularization of the short wavelength behavior, and the introduction of $\kappa_\mu$, instead of $q_\mu$, makes the kernel periodic over the Brillouin zone and avoids imposing a continuum momentum on the atomistic lattice. For $q_\mu\to 0$, $\kappa_\mu\to q_\mu$, and the long wavelength expression [Eq. (\ref{eq:long-wavelength-expansion-damping})] is recovered. We choose $l=1$ nm, such that $0.1\leq\alpha(\vec{q})<0.199$ $\forall\vec{q}$, and the nonlocal damping is defined everywhere within a physically meaningful range. The real space kernel $\alpha_{ij}$ is then obtained without approximation via an inverse discrete Fourier transform of Eq. (\ref{eq:regularized-alpha-q-expansion}) on the simulation supercell. Figure \ref{fig:alpha_q_path2} shows the nonlocal anisotropic damping profile obtained.

We use the deterministic limit of GSIB to simulate the dynamics of the skyrmionium driven by the current $\vec{j}$. Here, we use $N_t=3.5\times10^{5}$ time steps with $h=10^{-16}$ s, corresponding to a total simulation time of $35$ ps. The stationary time window is $14~\mathrm{ps}\leq t\leq35~\mathrm{ps}$. As expected, in both local and nonlocal models, $\vartheta_{\rm Sk}$ is again found to be essentially independent of $j$. In addition to that, the simulations give two relevant results: (\textit{i}) the skyrmionium drift velocity w.r.t. the current magnitude, with $v^{\rm L}\simeq 16.9(j/j_0)$ m/s and $v^{\rm NL}\simeq 9.9(j/j_0)$ m/s, which represents a reduction of about $40\%$ in the mobility ($v^{\rm NL}/v^{\rm L}\simeq 0.58$); and (\textit{ii}) that the nonlocal model produces a Hall angle $\vartheta_{\rm Sk}\simeq 1.29^{\circ}$, with only very small variations over the current range considered. The maximum deformation, as defined by the relative asymmetry of the eigenvalues of the dissipative tensor \cite{Masell2020}, is of the order of $10^{-3}$. 

Using the generalized Thiele equation [Eq. (\ref{eq:thiele-like-eq})] within the rigid-texture approximation, one finds that, for $\alpha=\beta$, $\mathsf{M}=\mathbbm{1}$ in the local damping model. For a current forming an angle $\upsilon$ with the $x$ axis, the nonlocal-to-local skyrmionium drift velocity ratio is
\begin{equation}
\frac{v^{\rm NL}}{v^{\rm L}}
\simeq
\beta D_0
\sqrt{
\left(\frac{\cos\upsilon}{D_x^{(\alpha)}}\right)^2+
\left(\frac{\sin\upsilon}{D_y^{(\alpha)}}\right)^2
}
\simeq 0.57,
\end{equation}
where, for the approximately circular skyrmionium considered here, $\mathsf{D}^{(0)}\simeq D_0\mathbbm{1}$, and 
$\mathsf{D}^{(\alpha)}
\simeq
\begin{pmatrix}
D_x^{(\alpha)} & 0\\
0 & D_y^{(\alpha)}
\end{pmatrix}$. 

The same dissipative anisotropy generates a transverse response. The nonlocal model predicts
\begin{equation}
\vartheta_{\rm Sk}
\simeq
\arctan\left[
\frac{
\left(D_x^{(\alpha)}-D_y^{(\alpha)}\right)\sin(2\upsilon)
}{
2\left(
D_y^{(\alpha)}\cos^2\upsilon+
D_x^{(\alpha)}\sin^2\upsilon
\right)
}
\right]
\simeq 1.20^{\circ},
\end{equation}
which, for the relatively weak anisotropy considered here, gives a nearly maximal response along the simulated direction $\upsilon=45^{\circ}$. Thus, the $(v^{\rm NL}/v^{\rm L})$ and $\vartheta_{\rm Sk}$ values obtained from direct simulations differ from the rigid-texture predictions by about $3\%$ and $8\%$, respectively, indicating excellent quantitative agreement. This not only demonstrates that a topologically trivial texture such as a skyrmionium can exhibit a Hall-like response generated by dissipation itself, but, in the present construction, this response originates entirely from the anisotropic finite-$\vec{q}$ part of the nonlocal damping, since the two models have the same uniform damping, $\alpha=\alpha(\vec{q}=0)=0.1$.

\section{Numerical results II. stochastic dynamics}\label{sec:resultados2}

For the stochastic dynamics part, we choose the problem of the \textit{diffusive motion} of skyrmionic textures. This problem has attracted considerable attention because of its potential application in probabilistic computing \cite{Pinna2018,Zazvorka2019,von1956probabilistic}: skyrmions, as well as other kinds of skyrmionic textures, can be thermally reshuffled and generate an uncorrelated output signal from the input while keeping the probability that encodes numerical values intact, which is a central aspect for the so-called probabilistic bits (or p-bits \cite{Camsari2017}). Therefore, the stochastic motion of the various forms of topological magnetic solitons is an experimentally and technologically relevant question. This has been investigated for several textures \cite{Weissenhofer2020,Schutte2014}, considering the interactions with defects \cite{Rieger2023}, and motivated an extension of the rigid-body Thiele equation description at finite temperature \cite{Weissenhoefer2021}. In this Section, we focus on the effects of the nonlocal structure of the Gilbert damping on the diffusive motion of a skyrmion, taking advantage of the spin Hamiltonian model defined in Sec. \ref{sec:single-skyrmion-toy-model}, and the stochastic spin dynamics method described above.

To establish a reference for the atomistic simulations that follow, we again adopt the rigid-translation model of Sec. \ref{sec:single-skyrmion-toy-model}, now in the absence of any torque term generated by an applied current. The deterministic part of the dynamics is already given by the left-hand side of Eq. (\ref{eq:thiele-like-eq}). It remains to determine the thermal force $\mathscr{F}_{\rm th}$ acting on the texture center. To this aim, one can project the thermal force increment $d\mathscr{F}_{\rm th}$ of Eq. (\ref{eq:stochastic-force-balance}) onto the two translation modes $t_{\mu}=\partial\mathcal{M}/\partial R_{\mu}$, with $\vec{R}(t)=(X(t),Y(t))$ as the skyrmion center collective coordinate. If $R_{\mu}$ is in units of length and using lattice units for the spatial derivatives, we define
\begin{equation}
\label{eq:definition-of-xi}
d\Xi_{\mu}\equiv t_{\mu}\cdot d\mathscr{F}_{\rm th},
\end{equation}
where $t_{\mu}\equiv(\vec{t}_{1\mu},\ldots,\vec{t}_{N\mu})^T$, and $\vec{t}_{i\mu}=-(m_i/a)\partial_{\mu}\vec{e}_i$. Thus, for a given translated profile, using the relation of Eq. (\ref{eq:stochastic-force-balance}), one arrives at
\begin{equation}
\langle d\Xi_{\mu}d\Xi_{\nu}\rangle=\frac{2k_BTm}{\gamma a^2}\mathsf{D}^{(\alpha)}_{\mu\nu}dt,
\end{equation}
where the equal-moment assumption $m_i\equiv m$ for all sites $i$ was adopted. Thus, the same tensor that determines the energy dissipated by a translating magnetic texture also determines the strength and directional dependence of the thermal force on its center.

The stochastic Thiele equation for the rigid translation, free of force components generated by external stimuli -- such as applied currents -- then reads
\begin{equation}
\label{eq:stochastic-thiele-rigid-translation}
s\left[G\mathsf{J}+\mathsf{D}^{(\alpha)}\right]d\vec{R}=d\Xi,
\end{equation}
where we define for simplicity $s=m/(\gamma a^2)$ as the angular momentum per unit area, and $d\Xi\equiv(d\Xi_x\,\,d\Xi_y)^T$. In the case of a homogeneous medium, and still under the assumption of a rigid spin texture profile, the tensor $\left[G\mathsf{J}+\mathsf{D}^{(\alpha)}\right]$ on the left-hand side of Eq. (\ref{eq:stochastic-thiele-rigid-translation}) is independent of $\vec{R}$. This allows us to define the mobility matrix $\upsilon_F=\left\{s\left[G\mathsf{J}+\mathsf{D}^{(\alpha)}\right]\right\}^{-1}$ \footnote{Since $\mathsf{D}^{(\alpha)}$ is symmetric, $\det[s(G\mathsf{J}+\mathsf{D}^{(\alpha)})] = s^2[\det\mathsf{D}^{(\alpha)} + G^2]$. For the solitons considered here, our assumption that $\mathcal{A}\succ 0$ implies $\det\mathsf{D}^{(\alpha)} > 0$; consequently, the determinant is strictly positive even when $G = 4\pi Q = 0$ (as in the case of a skyrmionium).} so that it is possible to write $d\vec{R}=\upsilon_F d\Xi$. Thus, for a time lag $\tau$, one can define $\Delta\vec{R}=\vec{R}(t+\tau)-\vec{R}(t)$, and the two-point correlation matrix elements
\begin{equation}
\label{eq:correlation-function-def}
C_{\mu\nu}(\tau)=\langle\Delta R_{\mu}\Delta R_{\nu}\rangle-\langle \Delta R_{\mu}\rangle\langle\Delta R_{\nu}\rangle=2\tau k_BT s(\upsilon_F\mathsf{D}^{(\alpha)}\upsilon_F^T)_{\mu\nu},
\end{equation}
or, by defining the translational diffusion tensor $\mathfrak{D}_R\equiv k_B T s\upsilon_F\mathsf{D}^{(\alpha)}\upsilon_F^T$, it is possible to write:
\begin{equation}
\label{eq:correlation-function-def2}
C_{\mu\nu}(\tau)=2\tau(\mathfrak{D}_R)_{\mu\nu},
\end{equation}
where the diffusion tensor $\mathfrak{D}_R$ can also be written as
\begin{equation}
\label{eq:alternative-way-translational-diffusion-tensor}
\mathfrak{D}_R=\frac{k_B T}{2}\left(\upsilon_F + \upsilon_F^T\right).
\end{equation}

Thus, if $\mathsf{D}^{(\alpha)}$ has eigenvalues $d_1$ and $d_2$, the two diffusion coefficients along its principal axes are
\begin{equation}
\label{eq:diffusion-matrix-coefficients}
(\mathfrak{D}_{R})_{11}=\frac{k_B T}{s}\frac{d_2}{G^2+d_1d_2},
\text{ and }
(\mathfrak{D}_{R})_{22}=\frac{k_B T}{s}\frac{d_1}{G^2+d_1d_2}.
\end{equation}
This results in a relatively rich scenario. In the nearly isotropic case, in which $d_1\simeq d_2\simeq d$, the diffusion varies approximately as $d/(G^2+d^2)$: for $G\neq 0$, increasing the damping coefficient $d$ enhances the diffusion for $d<|G|$ and suppresses it for $d>|G|$. Still under the assumption of nearly isotropic damping coefficients, for $G=0$ -- the skyrmionium case -- one has $(\mathfrak{D}_{R})_{11}\simeq(\mathfrak{D}_{R})_{22}\simeq k_B T/(sd)$, and increasing $d$ always diminishes the diffusion. In turn, in the anisotropic case with $G\neq 0$, the maximum value for both components of the diffusion matrix occurs when $\sqrt{d_1d_2}=|G|$, for a given ratio $d_1/d_2$. This anisotropic case also hides an interesting situation: increasing $d_1$, for instance, while keeping $d_2$ fixed, diminishes the diffusion in this direction but \textit{enhances} it in the other, since the gyroscopic term couples the two translation modes. When $G=0$, there can still be anisotropic diffusion, with $(\mathfrak{D}_{R})_{11}=k_B T/(sd_1)$ and $(\mathfrak{D}_{R})_{22}=k_B T/(sd_2)$, but the translation modes are uncoupled and each coefficient depends only on the friction along its own direction.

\begin{figure*}[htb]
\centering
\includegraphics[width=0.8\linewidth]{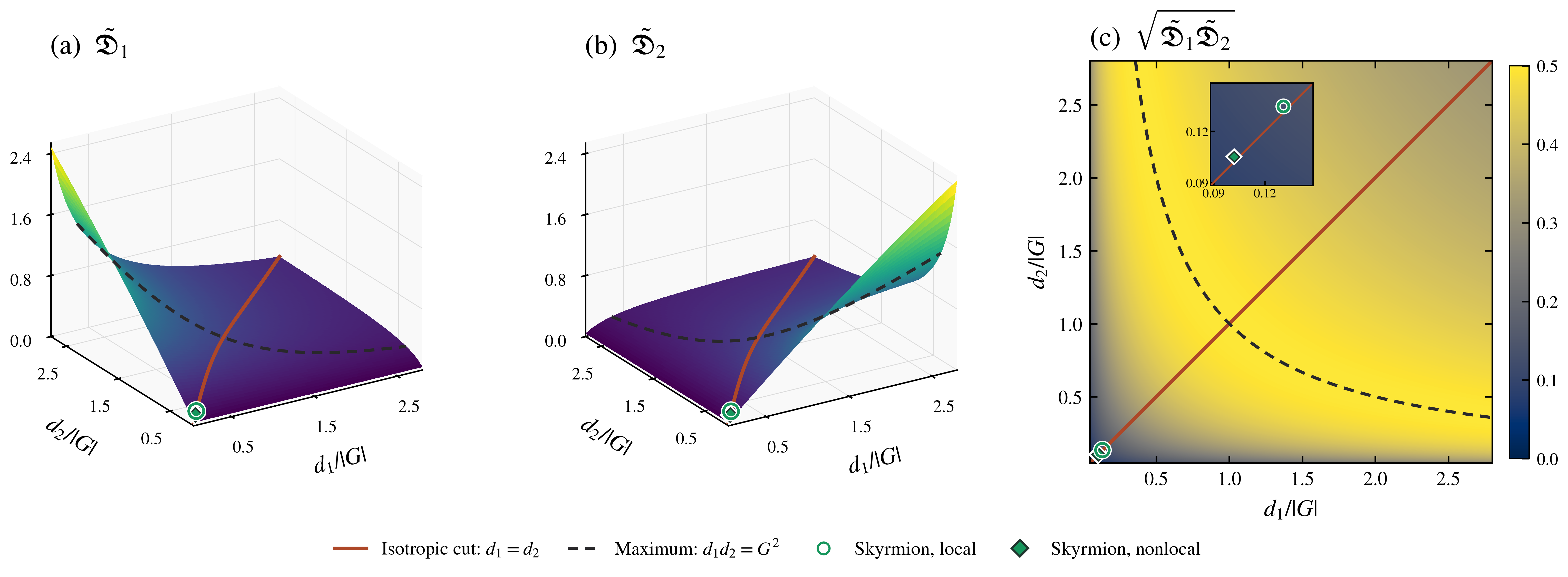}
\caption{\textbf{Diffusion coefficient landscape for $G\neq 0$.} (a,b) Diffusion coefficients $(\mathfrak{D}_R)_{11}$ and $(\mathfrak{D}_R)_{22}$ along the two principal axes of $\mathfrak{D}_R$ [Eq.~(\ref{eq:diffusion-matrix-coefficients})], respectively, as functions of $d_1$ and $d_2$. The diffusion coefficients are shown in reduced units, $\tilde{\mathfrak{D}}_i=s|G|(\mathfrak{D}_R)_{ii}/(k_BT)$ ($i=1,2$), with $d_1$ and $d_2$ expressed in units of $|G|$. (c) Map of the geometric mean of the reduced diffusion coefficients, $\sqrt{\tilde{\mathfrak{D}}_1\tilde{\mathfrak{D}}_2}$, as a function of $d_1/|G|$ and $d_2/|G|$. In all three panels, the solid red line marks the isotropic cut $d_1=d_2$, and the dashed black line marks the function $d_1d_2=G^2$, where both diffusion coefficients reach their maxima for a given ratio $d_1/d_2$. The points represent the values calculated for the skyrmion considered here (see Sections~\ref{sec:single-skyrmion-toy-model} and~\ref{sec:single-skyrmion-toy-model-stochastic}), with local (open circle) and nonlocal (filled diamond) Gilbert damping, both with $\alpha(\vec{q}=0)=0.1$.}
\label{fig:rigid-diffusion-skyrmion}
\end{figure*}

Figure~\ref{fig:rigid-diffusion-skyrmion} shows the landscape for both directions in the reduced units $\tilde{\mathfrak{D}}_i=s|G|(\mathfrak{D}_R)_{ii}/(k_B T)$, for $i=1,2$ and $G\neq 0$, together with the positions of the skyrmion analyzed here for the local and nonlocal damping profiles. As can be seen, in the skyrmion case analyzed here, the chosen nonlocal damping kernel \textit{reduces} the diffusivity of the skyrmion by about $21\%$, with both points remaining very close to the isotropic line $d_1=d_2$ \footnote{Although the nonlocal damping kernel used for the skyrmion has $C_4$ symmetry and an ideal axisymmetric skyrmion has $C_\infty$ symmetry, the rectangular periodic cell of $100\times 40$ spins distinguishes the $x$ and $y$ directions. The skyrmion interacts more strongly with its periodic images along the shorter $y$ direction, which introduces a slight anisotropy in the relaxed magnetization profile and hence a small difference between $d_1$ and $d_2$. As a result, the points in Fig.~\ref{fig:rigid-diffusion-skyrmion} lie close to, but not exactly on, the isotropic line $d_1=d_2$.}. Naturally, other choices of damping kernel could enhance -- at least in this rigid model -- the diffusivity of the skyrmion. In terms of Fig.~\ref{fig:rigid-diffusion-skyrmion}, this means bringing the nonlocal point closer to the line of maximum diffusion, $\sqrt{d_1d_2}=|G|$. Physically, this could be achieved, for an axisymmetric spin texture such as the skyrmion, by a nonlocal kernel that enhances the damping at the wavevectors $\vec{q}$ that contribute most to the translation modes. By defining the weights
\begin{equation}
\label{eq:q-weights}
\mathcal{W}(\vec{q})=\frac{1}{2}\sum_{\mu=x,y}|\vec{u}_\mu(\vec{q})|^2,
\end{equation}
where $\vec{u}_{\mu}(\vec{q})$ are the translation modes defined in Eq.~(\ref{eq:reciprocal-space-d-alpha}), the important quantity is then
\begin{equation}
\label{eq:translation-alpha}
\alpha_{\mathrm{tr}}=\frac{\sum_{\vec{q}}\mathcal{W}(\vec{q})\alpha(\vec{q})}{\sum_{\vec{q}}\mathcal{W}(\vec{q})},
\end{equation}
which is an \textit{effective} translational damping. In the isotropic limit, $d=\alpha_{\mathrm{tr}}\sum_{\vec{q}}\mathcal{W}(\vec{q})$. In this sense, when the local value $\alpha(0)\sum_{\vec{q}}\mathcal{W}(\vec{q})$ lies below $|G|$, a kernel that raises $\alpha_{\mathrm{tr}}$ above $\alpha(0)$ enhances the diffusivity as $d$ approaches $|G|$, even though the uniform-mode damping is unchanged.

These predictions, as stressed, apply to a rigid profile -- thus at zero or sufficiently low temperatures (typically up to a few kelvin \cite{Rieger2023,Weissenhoefer2021}, depending on the magnetic energy scales and damping values). At higher temperatures, the coupling to thermally excited magnons can introduce additional friction terms \cite{Weissenhoefer2021}. In the following, we focus on the diffusive motion of the skyrmion at $T=40$ K and test the predictions of the rigid-texture approximation against the slope of $C_{\mu\nu}(\tau)$ to analyze the effect of damping nonlocality on its diffusion coefficient. Here, the choice of analyzing only the skyrmion case is motivated by the greater richness of scenarios due to a nonzero $G$ value, as discussed before.

\subsection{Single skyrmion toy model}
\label{sec:single-skyrmion-toy-model-stochastic}

To examine the effect of damping nonlocality on the diffusive motion of a skyrmion, we start from the model outlined in Sec. \ref{sec:single-skyrmion-toy-model}, including the same lattice, spin Hamiltonian, and damping kernel, which yields, at $T=0$ K, the configuration of Fig. \ref{fig:skyrmion-configuration} as a possible metastable state -- which we use as a starting point. The simulations are performed using GSIB at $T=40$ K, and the two corrective drift fields are computed using the methods described in Sec. \ref{sec:numerical-estimation-of-corrective-drifts} and Appendix \ref{sec:hutchinson-estimator}. No additional torque term -- for instance, from an applied current -- is considered. The calculation of $r_L$ is performed at each time step using the stochastic Hutchinson estimator with $2^5$ probes, with the same set of probes being used in the predictor and corrector stages of GSIB. To assess the statistical uncertainty of this estimator, we performed an independent calculation for the skyrmion configuration using $2^4$ repetitions of $2^{12}$ probes each, which results in a relative RMS standard error of the field as a whole of $\simeq 3.7\%$ over these repetitions. Based on this calculation, the estimated execution time for a single evaluation of $r_L$ using $2^5$ probes was about $43$ ms on an NVIDIA GH200 GPU.

In turn, the calculation of the field $\Gamma\nabla\psi$ is performed via a Galerkin system, such that the expansion coefficients $c_\ell$, as defined in Eqs. (\ref{eq:psi-expansion}), (\ref{eq:galerkin-system-1}), and (\ref{eq:galerkin-system-2}), are obtained offline -- i.e., prior to the spin dynamics simulations. The spin-cluster expansion used here comprises 663 basis functions constructed from real spherical harmonics, including clusters of up to three spins ($N_{\mathrm{cl}}=3$) and angular degrees up to $l_{\max}=2$. The thermal averages entering the Galerkin system were estimated using $2^{14}$ magnetic configurations, sampled at $T=40$ K by means of parallel tempering Monte Carlo (MC) simulations, using four independent temperature ladders, each containing 96 temperatures between 40 K and 300 K. An additional set of $2^{14}$ magnetic configurations, not used to determine the expansion coefficients, was employed to compute the accuracy of the Galerkin solution. The construction and solution of the Galerkin system took approximately 2 hours, while its validation took approximately 2 hours and 25 minutes, on the same GPU. The relative residual of the weak formulation, evaluated over the validation set, was $\simeq 18\%$ -- reasonable since, during the stochastic simulations, the RMS magnitude of $\Gamma\nabla\psi$ was found to be approximately $5.7\%$ of that of $r_L$.

The simulation was performed using a time step of $h=5\times10^{-17}$~s. Before the measurement phase, the system was thermalized at $T=40$~K by carrying out $5000$ MC sweeps followed by $10$~ps of stochastic spin dynamics. During the measurement phase, the skyrmion center was obtained via the following procedure \footnote{Note that the usual definition of the skyrmion center in terms of the topological charge density $q(\vec{r})$ has important limitations at finite temperatures \cite{Schutte2014}: strong thermal fluctuations in the ferromagnetic background can cause the uncertainty in the skyrmion position to diverge in the thermodynamic limit.}, similar to that of Ref. \cite{Rozsa2016}. We used the metastable skyrmion configuration at $T=0$~K (Fig. \ref{fig:skyrmion-configuration}), prior to thermalization, as a fixed reference. For each
configuration, including the reference, we smoothed the magnetization field and renormalized each spin to unit length. Every $5$~fs, we calculated the spatial cross-correlation between the instantaneous and reference $e_z$ profiles. The shift of the reference profile that maximized this correlation gave the displacement of the skyrmion center from its position
before thermalization. Finally, since we used the same damping kernel as in Sec.~\ref{sec:single-skyrmion-toy-model}, it is useful to recall that, in both models, $\alpha=\alpha(\vec{q}=0)=0.1$ -- i.e., in the nonlocal damping model, only the damping structure at $\vec{q}\neq 0$ is changed.

\begin{figure*}[htb]
\centering
\includegraphics[width=0.9\linewidth]{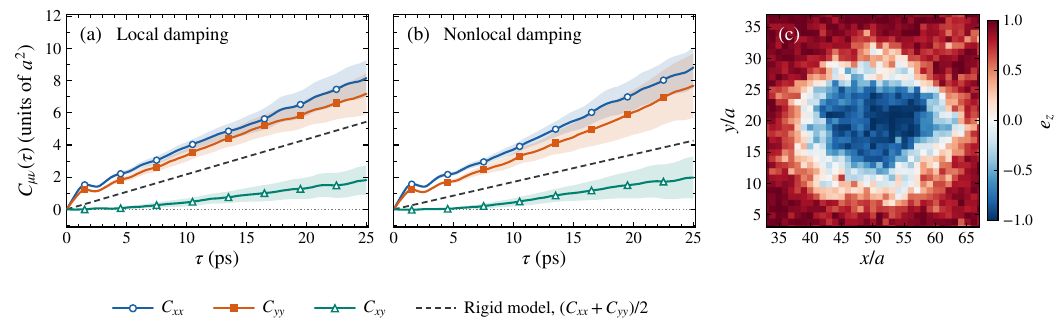}
\caption{\textbf{Diffusive skyrmion motion results.} (a,b) Two-point correlations $C_{\mu\nu}$, in units of $a^2$, as a function of the time lag $\tau$, computed for the skyrmion at $T=40$~K for both the local (a) and nonlocal (b) damping models. The shaded regions represent one standard error on either side of the solid lines, as estimated by resampling. The black dashed lines in both panels show the predictions of the rigid-texture approximation [Eq.~(\ref{eq:correlation-function-def2})] for $(C_{xx}+C_{yy})/2$ in each case. Note that, by construction, $C_{xy}=C_{yx}$, and therefore only one of these off-diagonal components is shown. For clarity, symbols are shown only at a few selected time lags. (c) A snapshot of the skyrmion at $T=40$~K for the nonlocal damping model, taken $50$~ps into the measurement phase and represented here by the out-of-plane spin component $e_z$.}
\label{fig:two-point-correlation-diffusion}
\end{figure*}

Figure \ref{fig:two-point-correlation-diffusion} shows the computed two-point correlations $C_{\mu\nu}$ associated with the skyrmion diffusive motion at $T=40$ K, in units of $a^2$, as a function of the time lag $\tau$ up to $\tau\simeq 25$ ps, for both damping models and the rigid-texture approximation prediction [Eq. (\ref{eq:correlation-function-def2})]. Three aspects are interesting to notice. First, we observe non-monotonic behavior at small $\tau$, which already constitutes a deviation from the linear relation of Eq. (\ref{eq:correlation-function-def2}). Second, even though the model supposes a single skyrmion in a square lattice plane -- thus with $C_4$ symmetry -- in practice we find $C_{xx}\neq C_{yy}$ in both models due to the asymmetry in the $x$ and $y$ sizes of the chosen $100\times 40$ lattice, as discussed before. Third, the most relevant observation is the long-time deviation from the rigid-texture prediction (black dashed lines), which also occurs in both models, but is visibly more pronounced in the nonlocal case.

How, then, does the long-time diffusivity compare with the rigid-texture predictions? To quantify this, one idea is to compute, for both the local (L) and nonlocal (NL) damping models, the normalized trace of the translational diffusion tensor $\mathfrak{D}_R$, i.e., $\bar{\mathfrak{D}}_R=\text{Tr}(\mathfrak{D}_R)/2$. For rigid skyrmions, we obtain the ratio $\mathfrak{r}\equiv\bar{\mathfrak{D}}_R^{\text{NL}}/\bar{\mathfrak{D}}_R^{\text{L}}\simeq 0.79$, corresponding to the aforementioned $21\%$ reduction in skyrmion diffusivity due to the nonlocality of the damping kernel. A calculation of $\alpha_{\text{tr}}$ [Eq.~(\ref{eq:translation-alpha})] for both damping models gives $\alpha_{\text{tr}}^{\text{L}}=0.1$ and $\alpha_{\text{tr}}^{\text{NL}}\simeq0.078$, which explains this reduction in $\bar{\mathfrak{D}}_R^{\text{NL}}$. In turn, for the finite-temperature simulations, we perform linear fits to $C_{xx}$ and $C_{yy}$ [Fig.~\ref{fig:two-point-correlation-diffusion}(a,b)] in the approximately diffusive regime, over the time-lag window $\tau\in[5,25]$~ps. We find $\mathfrak{r}\simeq1.15$, a value higher than the rigid-texture prediction, with a 95\% confidence interval of $\mathfrak{r}\in[0.85,1.46]$.

At least two factors can help explain this deviation from the simple rigid-skyrmion predictions. One is the fact that, since the tensor $\mathsf{D}^{(\alpha)}$ [Eq. (\ref{eq:thiele-dissipative-tensors})] is sensitive to the magnetization configuration -- and so is $\mathfrak{D}_R$ -- the diffusivity becomes dependent on the thermal profiles of the skyrmion, and not only on fixed eigenvalues $d_1$ and $d_2$, as discussed before; in other words, the spatial correlation of the damping now forces the diffusivity and the landscape of Fig. \ref{fig:rigid-diffusion-skyrmion} to have an instantaneous dependence on $\mathcal{M}$. Indeed, considering in the calculation of $\mathfrak{D}_R$ the average thermal profiles of the skyrmion at $T=40$ K, we get $\mathfrak{r}\simeq0.86$. Another is the skyrmion-magnon scattering, also discussed in Ref. \cite{Weissenhoefer2021} in terms of a simple model of an additional dissipative term proportional to $T$. Here, we can extend the approach of Ref.~\cite{Weissenhoefer2021} by considering the following effective Hamiltonian for magnon-skyrmion scattering,
\begin{equation}
\label{eq:skyrmion-magnon-hamiltonian}
\begin{aligned}
H={}&\sum_{\vec{k}}\varepsilon_{\vec{k}}
\hat{a}_{\vec{k}}^\dagger\hat{a}_{\vec{k}}\\
&+\sum_{\vec{k},\vec{k}'}U_{\vec{k}\vec{k}'}
e^{-i(\vec{k}-\vec{k}')\cdot\vec{R}}
\hat{a}_{\vec{k}}^\dagger\hat{a}_{\vec{k}'}.
\end{aligned}
\end{equation}
The first term describes magnons with the dispersion $\varepsilon_{\vec{k}}=2J[2-\cos(k_xa)-\cos(k_ya)]-2K$, which can be obtained from Eq.~(\ref{eq:hamiltonian-example}) by considering small fluctuations around the perpendicular ferromagnetic state. The second term describes the scattering of magnons by the skyrmion in a magnon-number-conserving process in which an incident magnon of wavevector $\vec{k}'$ is scattered into a state of wavevector $\vec{k}$. For $\vec{p}\equiv\vec{k}-\vec{k}'$, the corresponding scattering potential is given by
\begin{equation}
\label{eq:skyrmion-magnon-potential}
U_{\vec{k}\vec{k}'}=\frac{1}{N}\sum_i U_i
e^{-i\vec{p}\cdot\vec{r}_i},
\end{equation}
where $U_i$ is the potential at site $i$ for a skyrmion centered at the origin, and $\vec{R}$ represents the position of the skyrmion center. Within the scalar approximation considered here, $U_i$ is computed from the difference in the local energy in the presence and absence of the skyrmion (uniform ferromagnetic background),
\begin{equation}
\label{eq:skyrmion-magnon-local-potential}
U_i=\sum_{j\in\mathrm{nn}(i)}\left[J(\vec{e}_i\cdot\vec{e}_j-1)+\vec{D}_{ij}\cdot(\vec{e}_i\times\vec{e}_j)\right]+3K[1-(e_i^z)^2].
\end{equation}
After some algebra, we find that skyrmion-magnon scattering approximately modifies the elements of the dissipative tensor $\mathsf{D}^{(\alpha)}$ according to
\begin{equation}
\label{eq:d-alpha-interaction}
\begin{gathered}
\mathsf{D}^{(\alpha)}_{\mu\nu}
\rightarrow
\mathsf{D}^{(\alpha)}_{\mu\nu}
+a^2k_BT\sum_{\vec{k},\vec{k}'}
\frac{p_\mu p_\nu |U_{\vec{k}\vec{k}'}|^2}
{\varepsilon_{\vec{k}}\varepsilon_{\vec{k}'}}\\
\times\frac{\alpha_{\vec{k}}\tilde{\varepsilon}_{\vec{k}}
+\alpha_{\vec{k}'}\tilde{\varepsilon}_{\vec{k}'}}
{(\alpha_{\vec{k}}\tilde{\varepsilon}_{\vec{k}}
+\alpha_{\vec{k}'}\tilde{\varepsilon}_{\vec{k}'})^2
+(\tilde{\varepsilon}_{\vec{k}}-\tilde{\varepsilon}_{\vec{k}'})^2},
\end{gathered}
\end{equation}
where  $\alpha_{\vec{k}}\equiv\alpha(\vec{k})$, and $\tilde{\varepsilon}_{\vec{k}}\equiv\varepsilon_{\vec{k}}/(1+\alpha_{\vec{k}}^2)$. By substituting the model parameters, we find that the ratio $\mathfrak{r}$ increases to $\mathfrak{r}\simeq 0.87$ -- a small correction in this case. The resulting ratio, including both corrections, thus falls within the confidence interval obtained from the simulations.
  
\section{Conclusions and outlook}
\label{sec:conclusions}

In the preceding sections, we have developed a theoretical and computational framework that extends the usual stochastic atomistic spin dynamics to the case of spatially correlated -- or simply \textit{nonlocal} -- Gilbert damping and have validated it against simulations. With this extension, the fluctuation-dissipation relation takes a tensorial form in which the effective thermal noise is spatially correlated across lattice sites and depends on the instantaneous magnetic configuration $\mathcal{M}$ of the system. This extension has two nontrivial consequences for the stochastic dynamics. First, the energy-conserving field $\mathcal{Q}\nabla H$ is divergence-free for the usual scalar damping $\alpha$ but can have a nonzero divergence for nonlocal damping. This divergence can lead to an accumulation or depletion of probability over time, preventing the Gibbs density from satisfying the stationarity condition $\partial\rho/\partial t=0$ at equilibrium under the uncorrected dynamics. Second, under the Stratonovich interpretation, the dependence of the noise on $\mathcal{M}$ can give rise to an additional drift term $r_L$, whose contribution to the probability current is $\rho r_L$. This current originates in the geometry of the thermal torques themselves. The same realization of the noise produces different displacements in neighboring magnetic configurations, which can lead to an imbalance in the probability transported between them. If this current has a nonzero divergence at the Gibbs density, it too can prevent stationarity. To compensate for these two effects, we here proposed the corrective drifts $\Gamma\nabla\psi$ and $-r_L$, respectively, and provided practical recipes for evaluating them at each time step of a simulation.

Given this scenario, we have generalized the SIB method to account for nonlocal damping and the associated drift corrections. We then applied the resulting method, GSIB, to investigate the effects of Gilbert damping nonlocality on skyrmion and skyrmionium dynamics, keeping the same zero-wavevector damping $\alpha(\vec{q}=0)=\alpha$ in both the local and nonlocal models. At zero temperature, our simulations showed a change in the skyrmion Hall angle due to this nonlocality, in agreement with a Thiele-like description that includes the nonlocal damping kernel. For the skyrmionium, we introduced an anisotropic damping kernel that reduces the rotational symmetry of the square-lattice model from $C_4$ to $C_2$. This anisotropy gave rise to a skyrmionium Hall effect under spin-transfer torque alone when the current was applied at an oblique angle to the principal axes of the dissipative tensor. At finite temperature, we then turned to the diffusive motion of the skyrmion. In this case, the rigid-texture approximation predicts that the nonlocality of the damping kernel can either increase or decrease the diffusivity of this soliton, depending on how the $\vec{q}\neq 0$ structure of the kernel affects the damping at the wavevectors $\vec{q}$ that contribute most to the translational modes. Our simulations using GSIB at $T=40$~K, however, give a higher nonlocal-to-local diffusivity ratio than predicted by the rigid-texture approximation. Recalculating the diffusion tensor using the thermally averaged skyrmion profiles -- since the nonlocal damping-weighted dissipative tensor $\mathsf{D}^{(\alpha)}$ is also sensitive to such profiles -- brings the theoretical prediction closer to the simulation results, with a further improvement arising from the inclusion of a skyrmion-magnon scattering correction.

We hope that the considerations presented in this paper shed some new light on the role of nonlocal Gilbert damping in magnetization dynamics and that the framework developed here provides a practical tool for future investigations. In particular, it would be interesting to examine how nonlocal damping affects the lifetimes of topological spin textures and ultrafast demagnetization, as well as other phenomena mentioned in the Introduction.
\section*{Acknowledgements}
J.E.B.B. and A.B.K. acknowledge financial support from the Brazilian agency CAPES, from the INCT of Materials Informatics, and Spintronics and Advanced Magnetic Nanostructures (INCT-SpinNanoMag), CNPq, Brazil. A.B. and M.P. acknowledge support from the Wallenberg Initiative Materials Science for Sustainability (WISE) funded by the Knut and Alice Wallenberg Foundation, eSSENCE. A.B. acknowledges the Carl Tryggers Foundation and the AI4Research center at Uppsala University. I.P.M. acknowledges the Crafoord Foundation (grant No. 20231063). M.P. acknowledges the Olle Engkvist Foundation. The simulations were enabled by resources provided by the National Laboratory for Scientific Computing (LNCC/MCTI, Brazil), CCAD-AI-UFPA (Brazil), and the National Academic Infrastructure for Supercomputing in Sweden (NAISS) at NSC Centre partially funded by the Swedish Research Council through grant agreement no. 2022-06725.

\section*{AI use disclosure}
The authors used ChatGPT 6-6.2 to assist with language refinement, software implementation, and statistical analysis of simulation data, as well as to support the exploration and verification of selected mathematical derivations and theoretical models through iterative exchanges in which the authors proposed, tested, and rejected candidate routes. All derivations, numerical analyses, results, and physical interpretations were critically reviewed and independently validated by the authors, who take full responsibility for the scientific content of this work.

\section*{Appendix}
\appendix

\section{Remark on the equivalence of the LL-type and LLG-type forms}

It is known that, in the scalar-$\alpha$ case, the classical LL and LLG equations are equivalent up to the familiar renormalization of the precession and damping coefficients \cite{Liu2024}. At the same time, the recently proposed quantum analogs, q-LL \cite{Wieser2013} and q-LLG \cite{Liu2024}, are not generally equivalent \cite{Liu2026}, except in special cases. This inequivalence appears to be a genuine quantum feature of such extensions \cite{Liu2026}, distinguishing the classical and quantum regimes at a more fundamental level \cite{Miranda2026}. A natural question is then whether an analogous inequivalence can already emerge in the classical regime when the Gilbert damping is nonlocal.

To address this question, let us start from the equation of motion in the form of Eq.~(\ref{eq:ll-type-equation}). Using the definitions of $\mathcal{D}$ and $\mathcal{R}$, and writing $\mathcal{C}[\mathcal{M}]\equiv\mathcal{C}$ for compactness, we have
\begin{equation}
\label{eq:llg-type}
(\mathbbm{1}-\mathcal{C}\mathcal{A})\frac{d\mathcal{M}}{dt}=\gamma\mathcal{C}\nabla H\Rightarrow
\frac{d\mathcal{M}}{dt}=\gamma\mathcal{C}\nabla H+\mathcal{C}\mathcal{A}\frac{d\mathcal{M}}{dt}.
\end{equation}
This equation is implicit in the tangent velocity $d\mathcal{M}/dt$, and is therefore conceptually of \textit{LLG-type}. If the operator $(\mathbbm{1}-\mathcal{C}\mathcal{A})$ is invertible, we can formally expand $(\mathbbm{1}-\mathcal{C}\mathcal{A})^{-1}$ and write
\begin{equation}
\label{eq:ll-type-expanded}
\frac{d\mathcal{M}}{dt}
=
\gamma
\left(
\mathcal{C}
+
\mathcal{C}\mathcal{A}\mathcal{C}
+
\mathcal{C}\mathcal{A}\mathcal{C}\mathcal{A}\mathcal{C}
+
\ldots
\right)
\nabla H.
\end{equation}

In contrast to Eq.~(\ref{eq:llg-type}), Eq.~(\ref{eq:ll-type-expanded}) is no longer implicit in $d\mathcal{M}/dt$. Instead, the tangent velocity is written directly as a function of the spin configuration and of the energy gradient. In this sense, Eq.~(\ref{eq:ll-type-expanded}) can be regarded as the \textit{LL-type} representation of the nonlocal Gilbert dynamics. The first term, $\gamma\mathcal{C}\nabla H$, is the usual precessional contribution, whereas the second term, $\gamma\mathcal{C}\mathcal{A}\mathcal{C}\nabla H$, is the nonlocal analog of the LL damping term with a double cross product. In general, terms containing an even number of factors of $\mathcal{A}$ are reversible/gyroscopic corrections, while terms containing an odd number of factors of $\mathcal{A}$ are dissipative corrections. Thus, nonlocal Gilbert damping does not simply add a dissipative force; when the implicit equation is solved exactly, it also renormalizes the precessional sector in a nonlocal and mode-dependent manner. For example, the components of the term $\gamma\mathcal{C}\mathcal{A}\mathcal{C}\mathcal{A}\mathcal{C}\nabla H$ read
\begin{equation}
\label{eq:cacac-term}
\gamma
\left(
\mathcal{C}\mathcal{A}\mathcal{C}\mathcal{A}\mathcal{C}\nabla H
\right)_i
=
\gamma
\sum_{jk}
\frac{\alpha_{ij}}{m_j}
\frac{\alpha_{jk}}{m_k}
\vec{m}_i
\times
\left[
\vec{m}_j
\times
\left(
\vec{m}_k
\times
\nabla_{\vec{m}_k}H
\right)
\right],
\end{equation}
which is of second order in the nonlocal damping matrix and contributes to the renormalization of the reversible part of the dynamics. In the trivial local case, $\alpha_{ij}=\alpha\delta_{ij}$ and $m_i=m$, one has $\mathcal{A}=(\alpha/m)\mathbbm{1}$ and the powers of $\mathcal{C}$ can be reduced on the tangent space through $\mathcal{C}^{2n+1}=(-m^2)^n\mathcal{C}$ and $\mathcal{C}^{2n+2}=(-m^2)^n\mathcal{C}^2$. Consequently, the infinite series in Eq.~(\ref{eq:ll-type-expanded}) can be summed exactly:
\begin{equation}
\label{eq:local-scalar-summation}
(\mathbbm{1}-\mathcal{C}\mathcal{A})^{-1}\mathcal{C}=\frac{1}{1+\alpha^2}
\left(\mathcal{C}+\frac{\alpha}{m}\mathcal{C}^2\right),
\end{equation}
which gives the standard LL form with the usual scalar renormalization factor $(1+\alpha^2)^{-1}$.

Therefore, within the theoretical framework considered here, the answer is no: the LL-type equation used in this work is the explicit form obtained by solving the nonlocal Gilbert equation. Hence, whenever $(\mathbbm{1}-\mathcal{C}\mathcal{A})$ is invertible, the implicit Gilbert form and its explicit LL-type representation describe the same dynamics. What is lost with nonlocal damping is not this dynamical equivalence, but only the simple scalar renormalization familiar from the local $\alpha$ case; the transformation becomes mode dependent. A distinct nonlocal LL equation could be formulated by postulating an independent mobility, but such an equation would define an additional constitutive model and would not follow directly from the calculated Gilbert damping tensor $\alpha_{ij}$. This is the sense in which the present classical nonlocal case differs from the quantum extensions: while q-LL and q-LLG are distinct dissipative constructions on the same manifold, they share the same classical limit model, but remain inequivalent at finite spin.

\section{Low-\texorpdfstring{$T$}{T} consistency check for GSIB}
\label{sec:consistency-small-T}

\begin{figure}[htb] 
\centering 
\includegraphics[width=1.00\linewidth]{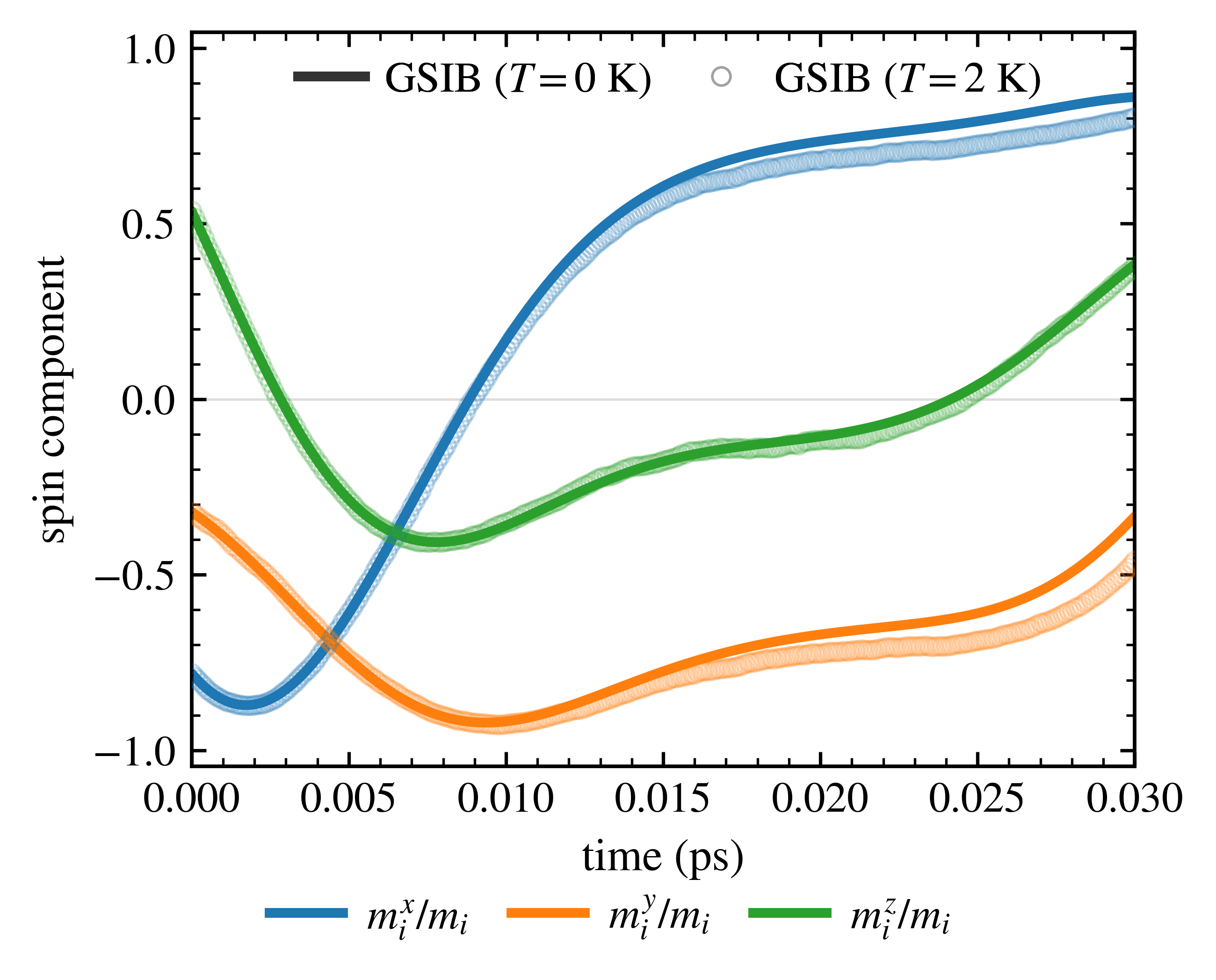}
\caption{\textbf{Comparison of stochastic and deterministic trajectories for a randomly selected spin obtained with the GSIB method, for nonlocal damping.} The trajectories were obtained by solving the deterministic [Eq.~(\ref{eq:ll-type-equation})] and stochastic [Eq.~(\ref{eq:new-eq-of-motion-3})] equations of motion, with the latter integrated at a low temperature, $T=2$ K. The system, initial state, simulation parameters, fictitious nonlocal damping $\alpha_{ij}$, and selected spin index are the same as in Fig.~\ref{fig:gsib-sib}. Here, we also set $\nabla\psi=0$, since the calculation is intended only as a short-time benchmark of the GSIB dynamics.} 
\label{fig:gsib-lowT} 
\end{figure}

Figure~\ref{fig:gsib-lowT} shows an additional consistency check for the GSIB method in the presence of nonlocal damping. We compare the deterministic trajectory, obtained by setting the thermal noise to zero, with a stochastic trajectory generated at a low temperature, $T=2$ K, using the same initial state, nonlocal damping kernel, and simulation parameters as in Fig.~\ref{fig:gsib-sib}. Since the stochastic amplitude scales as $T^{1/2}$, the stochastic solution is expected to approach the deterministic one as $T\rightarrow 0$, which is observed over the full time window, with only small deviations accumulating in time.

\section{Temperature of the stochastic spin ensemble}
\label{sec:temperature-dynamic-spin-ensemble}

The equilibrium temperature of a spin ensemble can be evaluated using standard configurational-temperature identities \cite{Rugh1997,Jepps2000,Palma2016}. For any smooth tangent vector field $\mathcal{V}$ on the spin configuration manifold $\mathcal{N}$,
\begin{equation}
\label{eq:identity-manifold}
\left\langle {\rm div}\mathcal{V}\right\rangle_{\rm eq}
= \beta_T
\left\langle\mathcal{V}\cdot\nabla H
\right\rangle_{\rm eq}.
\end{equation}
Choosing $\mathcal{V}=\nabla H$ gives
\begin{equation}
\label{eq:final-spin-temperature}
T=
\frac{
\left\langle
\left|\nabla H\right|^2
\right\rangle_{\rm eq}
}{
k_B
\left\langle
{\rm div}(\nabla H)
\right\rangle_{\rm eq}
},
\end{equation}
which is independent of the particular dissipative dynamics used to sample the ensemble and thus applies equally to local and nonlocal Gilbert damping.

For a Hamiltonian that is linear in each individual spin when all other spins are fixed, such as one containing Heisenberg exchange, DMI, and Zeeman terms, Eq.~(\ref{eq:final-spin-temperature}) reduces to the Ma-Dudarev expression \cite{Ma2010},
\begin{equation}
\label{eq:final-spin-temperature-scalar-alpha}
T=
\frac{
\left\langle
\sum_i m_i^{-1}
\left|\vec{m}_i(t)\times\vec{B}_i(t)\right|^2
\right\rangle_t
}{
2k_B
\left\langle
\sum_i m_i^{-1}
\vec{m}_i(t)\cdot\vec{B}_i(t)
\right\rangle_t
},
\end{equation}
where $\vec{B}_i=-\nabla _{\vec{m}_i}H$ and $\langle\ldots\rangle_t$ denotes the time average. For equal moment magnitudes, the factors $m_i^{-1}$ cancel. Although Eq.~(\ref{eq:final-spin-temperature-scalar-alpha}) is not restricted by the locality of the damping, its compact form relies on the linearity of $H$ in each spin; for nonlinear single-spin terms, such as uniaxial anisotropy, the corresponding contribution to ${\rm div}(\nabla H)$ must be explicitly included in Eq.~(\ref{eq:final-spin-temperature}).

\begin{figure}[htb]
\centering
\includegraphics[width=1.00\linewidth]{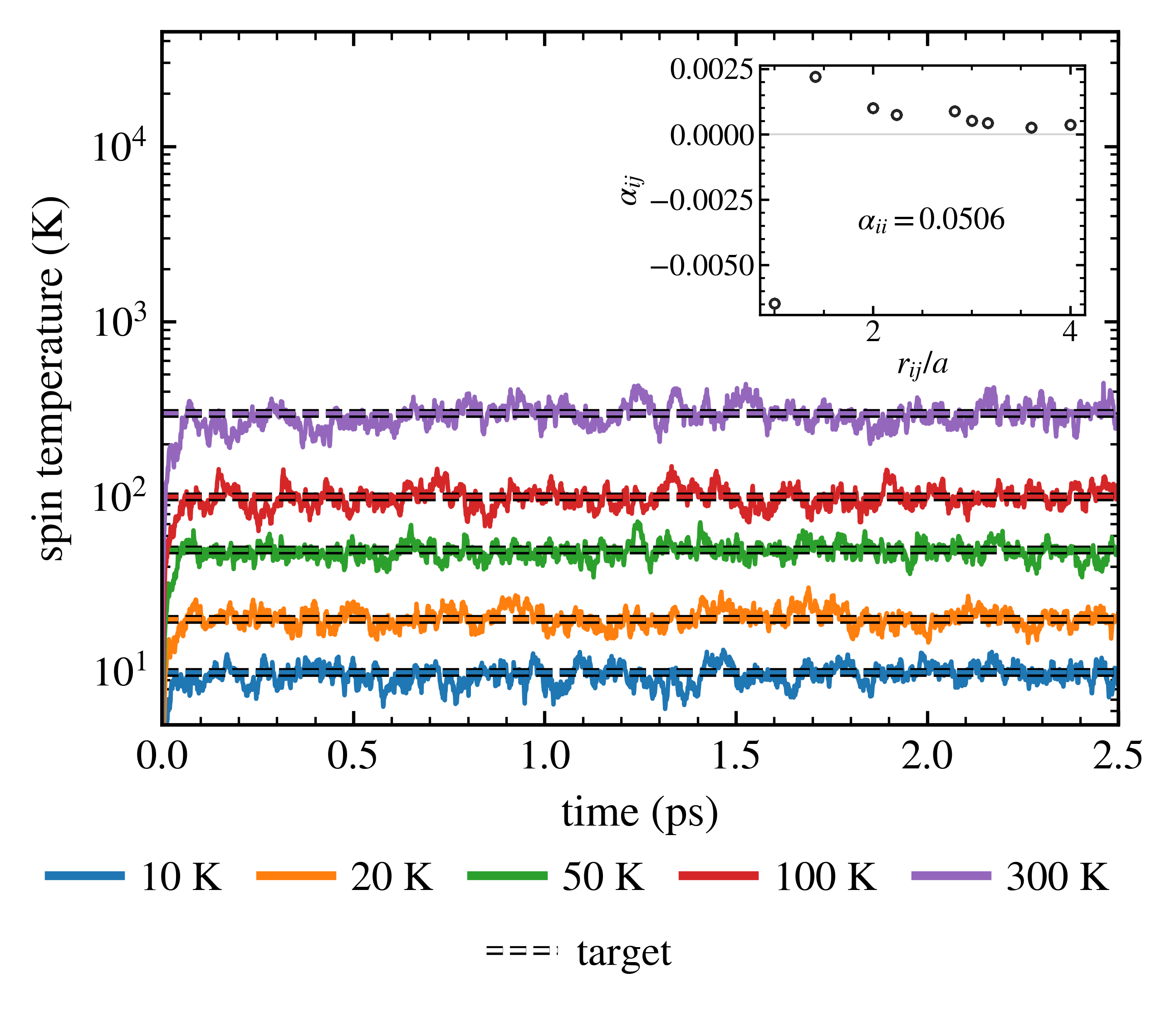}
\caption{\textbf{Temperature evolution of a spin system coupled to a Langevin thermostat with nonlocal Gilbert damping and spatially correlated thermal noise.} The system is initialized in a fully ferromagnetic state, and its temperature is estimated using Eq.~(\ref{eq:final-spin-temperature}). The inset shows the nonlocal damping profile used in the simulation.}
\label{fig:nonlocal-spin-temperature-example}
\end{figure}

As a numerical check of the nonlocal Langevin thermostat using Eq. (\ref{eq:final-spin-temperature}), we consider a $10\times10$ square lattice with periodic boundary conditions and a Hamiltonian containing nearest-neighbor Heisenberg exchange and DMI. Starting from a ferromagnetic configuration, the system is thermalized at several prescribed temperatures using nonlocal Gilbert damping and the corresponding spatially correlated thermal noise. Figure~\ref{fig:nonlocal-spin-temperature-example} shows the resulting temperature evolution, while Table~\ref{tab:spin-temperature-comparison} summarizes the equilibrium estimates. As can be seen, the numerical estimation using the Hutchinson method (see Appendix \ref{sec:hutchinson-estimator}) shows excellent agreement with the prescribed spin temperatures, which is not influenced by the nonlocality of the damping.

\begin{table}[htb]
\centering
\caption{Spin temperature estimated from the spin temperature formula [Eq. (\ref{eq:final-spin-temperature})] for several prescribed spin temperatures. The system and nonlocal damping profile are the same as in Fig.~\ref{fig:nonlocal-spin-temperature-example}.}
\label{tab:spin-temperature-comparison}
\begin{tabular}{@{}cc@{}}
\hline\hline
\textbf{Target temperature [K]} &
\textbf{Estimated temperature [K]} \\
\hline
100  & 100.0  \\
300  & 298.1  \\
1000 & 1011.2 \\
1500 & 1497.0 \\
3000 & 2993.7 \\
\hline\hline
\end{tabular}
\end{table}

\section{Hutchinson estimator of the field \texorpdfstring{$r_L$}{r\_L}}
\label{sec:hutchinson-estimator}

In Sec. \ref{sec:numerical-estimation-of-corrective-drifts}, we obtained an exact expression for the field $r_L$ in terms of the diagonal blocks of $\mathsf{R}$ [Eq. (\ref{eq:definition-of-matrix-R})]. Since the skyrmion and skyrmionium configurations shown in Figs.~\ref{fig:skyrmion-configuration} and~\ref{fig:skyrmionium-configuration} encompass several thousand spins, we resort to the so-called Hutchinson method \cite{Hutchinson1989} to estimate the required combination of block elements without constructing the full inverse. To this aim, we first recall how the method applies to a divergence on the spin manifold and then describe its use in the calculation of $r_L$.

The geometric divergences that enter the configurational-temperature identity [Eq. (\ref{eq:identity-manifold})] and the stationarity condition discussed in Sec. \ref{sec:numerical-estimation-of-corrective-drifts} can be numerically estimated using random tangent probes. Let  $\mathcal{F}$ denote a smooth tangent field on $\mathcal{N}$, and let $\mathcal{E}=(\vec{e}_1,\ldots,\vec{e}_N)\in\prod_{i=1}^NS_1^2$ be a given spin configuration composed of the unit vectors $\vec{e}_i$. At each site $i$ we generate
\begin{equation}
\label{eq:random-target-probes}
\vec{z}_i=\vec{\zeta}_i-(\vec{\zeta}_i\cdot\vec{e}_i)\vec{e}_i,
\end{equation}
where $\vec{\zeta}_i$ are independent vectors following the normal distribution $\mathscr{N}(0,\mathbbm{1}_3)$, and $i=1,\ldots,N$. For each probe, the spin configuration is displaced along the geodesic of the product of spheres, such that, for a small $\varepsilon$,
\begin{equation}
\label{eq:displacement-along-geodesics}
\vec{e}_i^{\pm}=\cos\left(\varepsilon|\vec{z}_i|\right)\vec{e}_i\pm\sin\left(\varepsilon|\vec{z}_i|\right)\frac{\vec{z}_i}{|\vec{z}_i|},
\end{equation}
each of which produces the configuration $\mathcal{E}_{\pm}$. Repeating this procedure $n_{\rm probes}$ times and averaging the result, we find, using the central difference method, that the Hutchinson estimator for ${\rm div}\mathcal{F}$, $\widetilde{{\rm div}\mathcal{F}}$, is
\begin{equation}
\label{eq:the-hutchinson-estimator}
\widetilde{{\rm div}\mathcal{F}}=\frac{1}{n_{\rm probes}}\sum_{p=1}^{n_{\rm probes}}\sum_i\vec{z}_i^{\,(p)}\cdot\left(\frac{\mathcal{F}_i(\mathcal{E}_{+}^{(p)})-\mathcal{F}_i(\mathcal{E}_{-}^{(p)})}{2\varepsilon}\right),
\end{equation}
where $\mathcal{F}_i$ denotes the $i$-th site component of $\mathcal{F}$, and the superscript $(p)$ refers to the $p$-th probe analyzed.

The estimator in Eq. (\ref{eq:the-hutchinson-estimator}) has two numerical control parameters: the finite difference step $\varepsilon$, which controls the accuracy of the geodesic derivative, and the number of probes $n_{\rm probes}$, which controls the stochastic uncertainty. In principle, the dependence on $\varepsilon$ is not trivial: lowering $\varepsilon$ enhances the accuracy of the central difference in Eq. (\ref{eq:the-hutchinson-estimator}), but a too small $\varepsilon$ value may amplify the solver and roundoff errors coming from the numerical evaluation of $\mathcal{F}_i(\mathcal{E}^{(p)}_{\pm})$ itself, especially since $\Gamma$ or $\mathcal{Q}$ depend on the inverse of $[\mathbbm{1}-\mathcal{D}(\mathcal{M})]$. This means that the optimal region is identified by a plateau in $\varepsilon$.

\begin{figure*}[htb]
\centering
\includegraphics[width=0.8\linewidth]{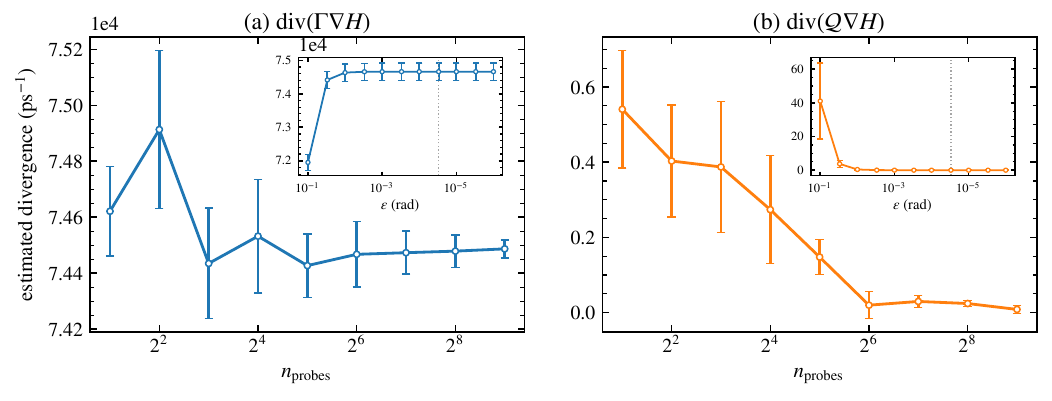}
\caption{\textbf{Hutchinson estimates of the divergences for a fully ferromagnetic spin configuration.} (a) ${\rm div}(\Gamma\nabla H)$ and (b) ${\rm div}(\mathcal{Q}\nabla H)$ as functions of the number of random probe vectors, $n_{\rm probes}$, using a fixed geodesic finite-difference step of $\varepsilon=3\times10^{-5}$ rad. The insets show the corresponding dependence on $\varepsilon$, obtained with a fixed number of random probe vectors, $n_{\rm probes}=32$. The system and fictitious nonlocal damping are the same as in Fig.~\ref{fig:gsib-sib}.}
\label{fig:divergences-ferro}
\end{figure*}

\begin{figure*}[htb]
\centering
\includegraphics[width=0.8\linewidth]{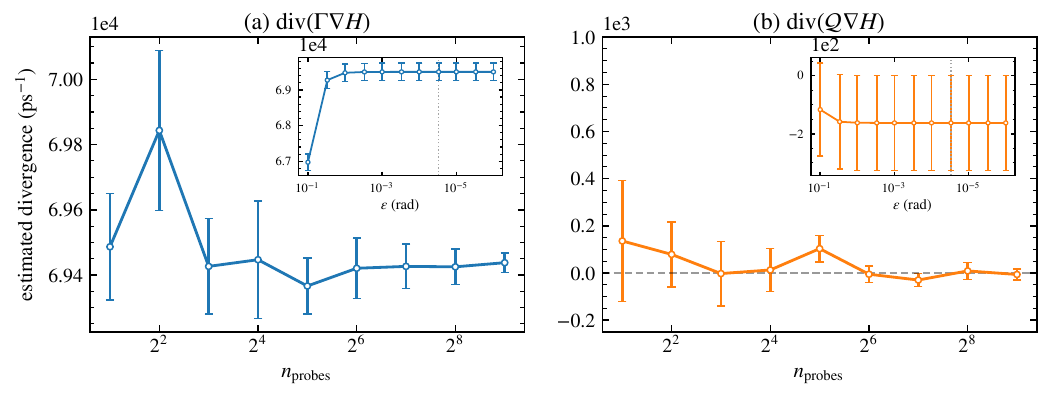}
\caption{\textbf{Hutchinson estimates of the divergences for a randomly perturbed ferromagnetic spin configuration.} Same as in Fig.~\ref{fig:divergences-ferro}, but using an initial ferromagnetic state with random angular perturbations. The system and fictitious nonlocal damping are the same as in Fig.~\ref{fig:gsib-sib}.}
\label{fig:divergences-random}
\end{figure*}

Figures \ref{fig:divergences-ferro} and \ref{fig:divergences-random} exemplify the estimation for both ${\rm div}(\Gamma\nabla H)$ and ${\rm div}(\mathcal{Q}\nabla H)$ as a function of $\varepsilon$ and $n_{\rm probes}$. To test the $\varepsilon$-dependence we consider $n_{\rm probes}=32$, and to test the dependence on $n_{\rm probes}$, we use $\varepsilon=3\times10^{-5}$ rad. Since both divergences are functions of the magnetization configuration $\mathcal{M}=\mathsf{m}\mathcal{E}$, where $\mathsf{m}={\rm diag}(m_1\mathbbm{1}_3,\ldots,m_N\mathbbm{1}_3)$, we choose different configurations to analyze them. Therefore, in Fig. \ref{fig:divergences-ferro}, we show the divergence values for a fully ferromagnetic (monodomain) configuration $\vec{m}_i=m_i\vec{e}_z$ for all $i$. In turn, in Fig. \ref{fig:divergences-random}, we add random noise to the fully ferromagnetic configuration, in order to break its symmetry. From these results, we see that the good and not so computationally expensive parameters are $\varepsilon=3\times10^{-5}$ rad and $n_{\rm probes}=64$, which provide a practical choice.

For the field $r_L$, no finite difference step is needed. Since the damping matrix $\mathcal{A}$ -- and so the noise factor $\mathcal{S}_{\mathcal{A}}$ -- is independent of the magnetic configuration, the divergences in Eq. (\ref{eq:r-l-definition}) have already been analytically evaluated in Sec. \ref{sec:numerical-estimation-of-corrective-drifts}. The remaining task is to obtain $\kappa_i$ at each site $i$ in Eqs. (\ref{eq:definition-of-vector-kappa}) and (\ref{eq:full-def-of-rl}). For a given magnetic configuration, we draw a Cartesian probe $\Upsilon\equiv(\vec{\Upsilon}_1,\ldots,\vec{\Upsilon}_N)\in\mathbb{R}^{3N}$ whose components independently take the values $+1$ or $-1$ with equal probability. Unlike the probes in Eq. (\ref{eq:random-target-probes}), these are not projected onto the tangent planes. For each probe, we solve $(\mathbbm{1}-\mathcal{CA})y={\Upsilon}$, so that $y=\mathsf{R}\Upsilon$. Since $\langle\Upsilon_{i\mu}\Upsilon_{j\nu}\rangle_{\Upsilon}=\delta_{ij}\delta_{\mu\nu}$, where $\langle\cdot\rangle_{\Upsilon}$ denotes an average over the random probes for a given magnetic configuration, we have $\langle\Upsilon_{i\mu}y_{i\nu}\rangle_{\Upsilon}=(\mathsf{R}_{ii})_{\nu\mu}$, and thus
\begin{equation}
\label{eq:stochastic-estimation-kappa-i}
\kappa_i=\langle\vec{\Upsilon}_i\times\vec{y}_i\rangle_{\Upsilon}.
\end{equation}
Averaging over the probes gives $\kappa$, and, from Eq. (\ref{eq:full-def-of-rl}), the field $r_L$.

For the skyrmion and skyrmionium configurations of Figs.~\ref{fig:skyrmion-configuration} and~\ref{fig:skyrmionium-configuration}, at $T=300$ K, for example, we used $2^4$ independent repetitions of $2^{12}$ probes each, giving a total of $2^{16}$ probes per texture. We then estimated the standard error of each field component from the variation between repetitions. With these choices, the ratio of the root-mean-square (RMS) norm of these standard errors to the RMS norm of the estimated field, characterizing the statistical uncertainty of the field as a whole, was $\simeq3.7\%$ for the skyrmion and $\simeq 0.004\%$ for the skyrmionium.

\section{Solvable benchmark for the equilibrium corrections: magnetic trimer}
\label{sec:solvable-benchmark-equilibrium-corrections}

To gain insight into the numerical treatment of the two configuration-dependent corrections entering the finite-temperature dynamics with nonlocal damping -- namely, the drift $u=\Gamma\nabla\psi$ and the noise-induced Stratonovich correction $r_L$ -- it is useful to consider a minimal solvable model for which independent reference results can be obtained. We choose this model such that the leading nonvanishing contributions arise at the lowest orders allowed by the damping expansion, avoiding a relevant suppression induced by symmetry that could obscure their distinction from numerical noise (see the example in Eq.~(\ref{eq:div-in-triangle})). This solvable model then serves two purposes: (\textit{i}) to determine the leading damping orders, relative magnitudes, and interplay of $\Gamma\nabla\psi$ and $r_L$; and (\textit{ii}) to benchmark the Galerkin approximation of $\psi$ and its gradient $\nabla\psi$, as well as the Hutchinson estimator of $r_L$, against analytical references.

To this end, consider a 3-spin system with magnetic moments $\vec{e}_1$, $\vec{e}_2$, and $\vec{e}_3$, featuring exchange and DMI couplings between sites $1\leftrightarrow2$ and $2\leftrightarrow3$. This system is described by the Hamiltonian
\begin{equation}
\label{eq:hamiltonian-example-nabla-psi-appendix}
H\equiv H(\mathcal{E})=-J(\vec{e}_1\cdot\vec{e}_2+\vec{e}_2\cdot\vec{e}_3)-D\left[\vec{n}\cdot(\vec{e}_1\times\vec{e}_2)+\vec{n}\cdot(\vec{e}_2\times\vec{e}_3)\right],
\end{equation}
where $\vec{n}=\vec{e}_y$. This represents the classical, open-boundary version of the nearest-neighbor spin-$1/2$ Heisenberg chain with a uniform DMI vector -- a typical model for chiral one-dimensional quantum magnetism \cite{Gangadharaiah2008,Garate2010,Povarov2022,Wang2022}; a particularly clean realization is found in $\mathrm{K}_2\mathrm{CuSO}_4\mathrm{Br}_2$, where the DMI vectors are directed along the crystallographic $b$ axis \cite{Halg2014,Smirnov2015,Povarov2022}. A restricted 3-site version has also been investigated as a minimal model of thermal entanglement \cite{JafariLangari2011}. We assume this system exhibits a nearest-neighbor nonlocal Gilbert damping kernel, characterized by the damping matrix
\begin{equation}
\label{eq:3-spin-system-damping-matrix}
\mathcal{A}=
\begin{pmatrix}
\alpha_{11} & \alpha_{12} & 0 \\
\alpha_{12} & \alpha_{11} & \alpha_{12} \\
0 & \alpha_{12} & \alpha_{11}
\end{pmatrix}
\otimes\mathbbm{1}_3,
\end{equation}
which is positive definite for $\alpha_{11}>\sqrt{2}|\alpha_{12}|$.

Before solving this model analytically, however, it is instructive to determine the leading nonvanishing orders in the damping parameters at which $\mathrm{div}(\mathcal{Q}\nabla H)$, $u$, and $r_L$ emerge. From Eqs.~(\ref{eq:new-eq-of-motion}), (\ref{eq:new-eq-of-motion-2}), and (\ref{eq:ll-type-expanded}), one can write
\begin{equation}
\label{eq:q-expansion}
\begin{gathered}
\mathcal{Q}=\underbrace{\gamma\mathcal{C}}_{\mathcal{Q}^{(0)}}+\underbrace{\gamma\mathcal{C}\mathcal{A}\mathcal{C}\mathcal{A}\mathcal{C}}_{\mathcal{Q}^{(2)}}+\mathscr{O}(\mathcal{A}^4)\implies\\
\mathrm{div}(\mathcal{Q}\nabla H)=\mathrm{div}(\mathcal{Q}^{(0)}\nabla H)+\mathrm{div}(\mathcal{Q}^{(2)}\nabla H)+\dots
\end{gathered}
\end{equation}

The first term, $\mathrm{div}(\mathcal{Q}^{(0)}\nabla H)=\gamma\,\mathrm{div}(\mathcal{C}\nabla H)=0$, vanishes. The field $\mathcal{C}\nabla H$ describes the conservative precessional dynamics; because precession acts locally as a rotation, it transports the spin configuration without creating sources or sinks in configuration space -- making it strictly divergence-free. Thus, for the term $\mathrm{div}(\mathcal{Q}\nabla H)$, the leading nonvanishing order is $\mathscr{O}(\mathcal{A}^2)$; however, this depends on the specific system and magnetic configuration considered, and can be heavily suppressed, as shown in the example of Eq.~(\ref{eq:div-in-triangle}). By analogy with Eq.~(\ref{eq:q-expansion}), we can expand $\Gamma$ as 
\begin{equation}
\label{eq:gamma-expansion}
\Gamma=\underbrace{-\gamma\mathcal{C}\mathcal{A}\mathcal{C}}_{\Gamma^{(1)}}+\mathscr{O}(\mathcal{A}^3).
\end{equation}

When $\beta_T\to 0$ -- i.e., in the high-temperature limit -- Eq.~(\ref{eq:defining-psi}) in the main text reduces to
\begin{equation}
\label{eq:reduced-defining-psi}
\mathrm{div}(\Gamma\nabla\psi)=-\mathrm{div}(\mathcal{Q}\nabla H).
\end{equation}

Assume $\psi$ is of the order $\mathscr{O}(\mathcal{A}^{p})$, where $p\in\mathbb{Z}$. Since the leading order of $\Gamma$ is $\mathscr{O}(\mathcal{A})$, it follows that $\mathrm{div}(\Gamma\nabla \psi)\sim\mathscr{O}(\mathcal{A}^{p+1})$. To balance the leading orders on both sides of Eq.~(\ref{eq:reduced-defining-psi}), we must have $p=1$. Furthermore, because $\Gamma$ collects only odd orders in the damping parameters, $\psi$ must also be expanded exclusively in odd orders:
\begin{equation}
\psi=\underbrace{\psi^{(1)}}_{\mathscr{O}(\mathcal{A})}+\underbrace{\psi^{(3)}}_{\mathscr{O}(\mathcal{A}^3)}+\dots,
\end{equation}
implying that the leading nonvanishing order of $u$ is $\mathscr{O}(\mathcal{A}^2)$.

We now apply the definitions in the 3-spin model system. In this case, one can show that
\begin{equation}
\label{eq:divergence-highest-term-trimer}
\begin{split}
    \operatorname{div}\left(\mathcal{Q}^{(2)}\nabla H\right) &= \gamma D\alpha_{12}(2\alpha_{11}-\alpha_{12}) \\
    &\quad \times \underbrace{[y_3-y_1+(c_{23}-c_{12})(y_1-y_2+y_3)]}_{\mathsf{F}(\mathcal{E})},
\end{split}
\end{equation}
where $c_{ij}=\vec{e}_i\cdot\vec{e}_j$ and $y_i=\vec{n}\cdot\vec{e}_i=\vec{e}_y\cdot\vec{e}_i$, which demonstrates that the term $\mathscr{O}(\mathcal{A}^2)$ on the right-hand side of Eq.~(\ref{eq:reduced-defining-psi}) does not vanish by symmetry. The factor $\mathsf{F}(\mathcal{E})$ depends on the general magnetic configuration $\mathcal{E}$ of the trimer. To establish a reference result for the numerical validation, we first choose a specific orthogonal setup: $\mathcal{E}^{\star}={(\vec{e}_1,\vec{e}_2,\vec{e}_3)^{\star}}^T={(\vec{e}_z,\vec{e}_x,\vec{e}_y)}^T$, which results in $\mathsf{F}(\mathcal{E}^{\star})=1$. This configuration is representative, as it can be shown that, in the high-temperature limit ($\beta_T\to 0$), the typical magnitude of $\mathsf{F}$ is of the order of unity: $\sqrt{\langle\mathsf{F}^2\rangle_0}=\sqrt{20/27}\simeq0.861$, where $\langle\cdot\rangle_0=(4\pi)^{-3}\int(\cdot)d\Omega_1 d\Omega_2 d\Omega_3$ denotes the average over all possible spin orientations (isotropic), and $d\Omega_i = \sin\theta_i d\theta_i d\varphi_i$ is the solid angle element associated with the moment vector $\vec{e}_i$. 

To leading order, Eq.~(\ref{eq:reduced-defining-psi}) becomes
\begin{equation}
\label{eq:reduced-defining-psi-leading-order}
\operatorname{div}\left(\Gamma^{(1)}\nabla\psi^{(1)}\right) = -\operatorname{div}\left(\mathcal{Q}^{(2)}\nabla H\right).
\end{equation}

Solving Eq.~(\ref{eq:reduced-defining-psi-leading-order}) for both the general case, $\mathcal{E}$, and the chosen configuration, $\mathcal{E}^{\star}$, results in the following expressions for $\psi^{(1)}$, respectively:
\begin{align}
\label{eq:psi-1-general-result}
    \psi^{(1)}(\mathcal{E}) &= D\alpha_{12}(2\alpha_{11}-\alpha_{12}) \Bigg\{ \left[ \frac{2\alpha_{12}-3\alpha_{11}}{2\alpha_{11}(4\alpha_{11}-3\alpha_{12})} \right] (y_1-y_3) \notag \\
    &\quad + \frac{(y_2-y_1)c_{12}+(y_3-y_2)c_{23}}{2(4\alpha_{11}-3\alpha_{12})} \notag \\
    &\quad + \frac{y_1c_{23}-y_3c_{12}}{2(3\alpha_{11}-\alpha_{12})} \Bigg\},\text{ and} \\[1ex]
    \label{eq:psi-1-star-result}\psi^{(1)}(\mathcal{E}^{\star}) &= D\alpha_{12}(2\alpha_{11}-\alpha_{12})\frac{3\alpha_{11}-2\alpha_{12}}{2\alpha_{11}(4\alpha_{11}-3\alpha_{12})}.
\end{align}

In particular, for the case $\mathcal{E}\equiv\mathcal{E}^{\star}$, setting $\alpha_{12}=\alpha_{11}/2$ simplifies Eq. (\ref{eq:psi-1-star-result}) to
\begin{equation}
\psi^{(1)}(\mathcal{E}^{\star}) = \frac{3}{10}D\alpha_{11}.
\end{equation}

Therefore, the final analytical reference results for ${\rm div}(\mathcal{Q}\nabla H)$ and $\psi$ in the configuration $\mathcal{E}^{\star}$ are given by:
\begin{equation}
\label{eq:final-result-psi-trimer}
\begin{gathered}
\operatorname{div}(\mathcal{Q}\nabla H) = \frac{3}{4}\gamma D\alpha_{11}^2 + \mathscr{O}(\alpha_{11}^4), \\
\psi = \frac{3}{10}D\alpha_{11} + \mathscr{O}(\alpha_{11}^3).
\end{gathered}
\end{equation}

We set, for numerical validation against the analytical solutions, $\alpha_{11}=0.1$, $\alpha_{12}\equiv\alpha_{11}/2=0.05$, $\gamma=1$, and $D=0.1J$. Thus, for the configuration $\mathcal{E}^{\star}$, $\psi\simeq3\times10^{-3}$ and ${\rm div}(\mathcal{Q}\nabla H)\simeq7.5\times10^{-4}$, in units of $J$ and $\gamma J$, respectively. We then employ the spherical harmonics basis, as discussed in Sec. \ref{sec:numerical-estimation-of-corrective-drifts}, alongside the clustering method. This involves varying the maximum number of spins per cluster ($N_{\rm cl}$), the maximum angular degree ($l_{\rm max}$), and the number of thermal configurations ($N_{\rm eq}$) used to compute the ensemble averages $\langle\ldots\rangle_{\rm eq}$. The results obtained for $\psi$, in units of $D$, are presented in Table \ref{tab:trimer-cluster-basis}, alongside the corresponding basis dimension $n_{\rm base}$. To compute the Galerkin coefficients, we used $N_{\rm eq}=2^{20}$ configurations to evaluate the thermal averages. 

Table \ref{tab:trimer-cluster-basis} also reports the errors in both $\psi$ and $\nabla\psi$. These errors are evaluated over $2^{15}$ independent test configurations that were not used to determine the Galerkin coefficients. The error in $\psi$, denoted by $\epsilon_{\psi}$, is defined as the typical difference between the Galerkin and analytical values across these test configurations [see Eq. (\ref{eq:psi-1-general-result})]; the error in $\nabla\psi$, denoted by $\epsilon_{\nabla\psi}$, is defined analogously. As the results indicate, although the basis with $l_{\rm max}=2$ and $N_{\rm cl}=2$ accurately reproduces the expected value for the specific configuration $\mathcal{E}^{\star}$, the typical errors $\epsilon_{\psi}$ and $\epsilon_{\nabla\psi}$ remain significant. 

To achieve smaller typical errors $\epsilon_{\psi}$ and $\epsilon_{\nabla\psi}$ for general magnetic configurations, a reasonable strategy is not to simply increase the cluster size $N_{\rm cl}$ -- which would exponentially grow the basis dimension as $n_{\rm base}\sim l_{\rm max}^{2N_{\rm cl}}$ -- but rather to restrict the basis set by exploiting the underlying symmetries of the system, as shown in the last row of Table \ref{tab:trimer-cluster-basis}. This approach provides a scalable strategy. In particular, the restrictions imposed to reduce the basis-set size, which reflect the symmetries of the trimer, are:
\begin{equation}
l_{\rm max}=2,\quad \sum_i l_i\leq 3,\quad\sum_i \mathfrak{m}_i=0,
\end{equation}
where here, as in Eq. (\ref{eq:basis-set-ham}), $\mathfrak{m}_i$ denotes the order of the $i$-th spherical harmonic. These restrictions reduce the basis set from 728 functions to only 28, resulting in a general estimation of both $\psi$ and $\nabla\psi$ with even better accuracy for the same number of equilibrium magnetic configurations used to obtain the Galerkin coefficients, also decreasing the total execution time to about $10\%$ of the case with the complete basis, as shown in Table \ref{tab:trimer-cluster-basis}.

\begin{table}[t]
\caption{Accuracy of different spherical harmonic expansions with clustering to construct the Galerkin system, applied to the 3-spin model system, with $\beta_T=0$. Here, $N_{\rm cl}$ denotes the maximum order, with all clusters up to order $N_{\rm cl}$ included, $n_{\rm base}$ is the basis set dimension excluding the constant term, $t_{\rm ex}$ is the execution time in seconds, and the last two columns display the typical error in $\psi$ and $\nabla\psi$, respectively, evaluated in $2^{15}$ magnetic configurations that are not used to define the Galerkin coefficients. The coefficients were estimated using $N_{\rm eq}=2^{20}$ equilibrium magnetic configurations. The analytical value at the reference configuration is $\psi\simeq3\times10^{-3}$ units of $D$.}
\label{tab:trimer-cluster-basis}
\begin{ruledtabular}
\begin{tabular}{cccccccc}
$N_{\rm cl}$ & $l_{\max}$ & $n_{\rm base}$ &
Symm. &
$\psi(\mathcal{E}^{\star})$ &
$t_{\rm ex}$ &
$\epsilon_{\psi}$ &
$\epsilon_{\nabla\psi}$\\
\hline
1 & 1 & 9   & no  & $2.5029\times10^{-3}$ & $9\pm2$ & $44.0\%$ & $68.4\%$\\
3 & 1 & 63  & no  & $2.5028\times10^{-3}$ & $26\pm5$ &  $36.0\%$ & $58.3\%$\\
2 & 2 & 216 & no  & $3.0035\times10^{-3}$ & $80\pm20$ &  $25.4\%$ & $35.8\%$\\
3 & 2 & 728 & no & $3.0454\times10^{-3}$ & $230\pm20$ & $1.7\%$ & $3.3\%$ \\
3 & 2 & 28  & yes & $3.0047\times10^{-3}$ & $20\pm3$ & $0.3\%$ & $0.4\%$\\
\end{tabular}
\end{ruledtabular}
\end{table}

The second corrective drift, $r_L$, can be evaluated directly and exactly for this small trimer via Eq. (\ref{eq:full-def-of-rl}) -- see Section \ref{sec:numerical-estimation-of-corrective-drifts} in the main text. For larger systems, one would use the stochastic estimation discussed in Appendix~\ref{sec:hutchinson-estimator}.

\begin{figure*}[htb]
\centering
\includegraphics[width=0.8\linewidth]{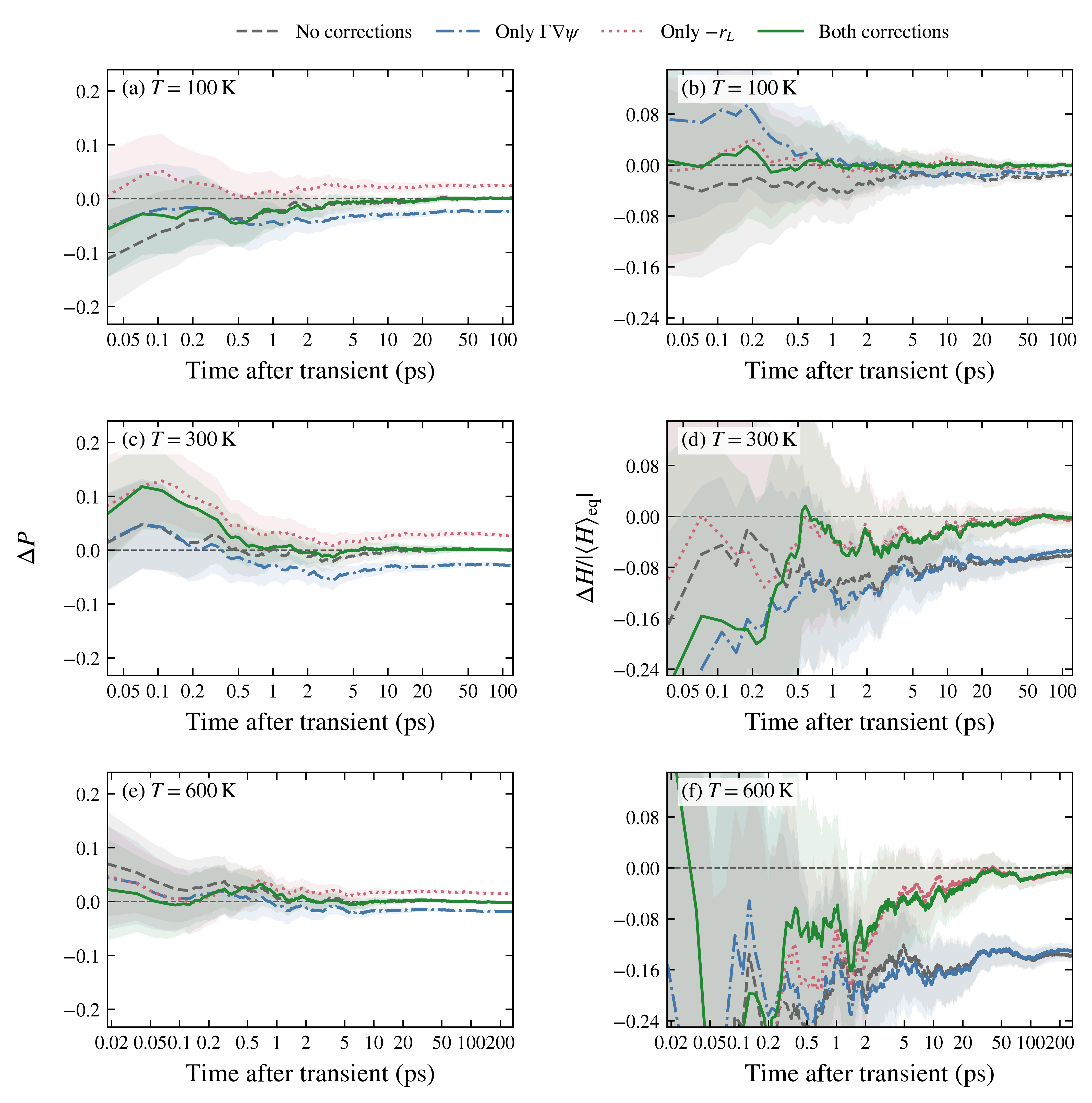}
\caption{\textbf{Equilibrium bias for the trimer case produced by omitting the corrective drift terms in the stochastic dynamics.} The pairs of panels (a,b), (c,d), and (e,f) show the stochastic dynamics of the magnetic trimer at $T=100$, $300$, and $600$ K, respectively. The left column displays the difference in the polarization of the trimer ends, $\Delta  P=\bar{P}_{\text{dyn}}-\langle P\rangle_{\text{eq}}$, where $\langle P \rangle_{\text{eq}}=0$, as discussed in the text [Eq. (\ref{eq:polarization-imbalance})], while the right column shows the relative energy deviation with respect to the reference Gibbs average. Gray dashed, blue dash-dotted, red dotted and green solid curves represent, in this order, the dynamical measurements containing neither correction, only $\Gamma\nabla\psi$, only $r_L$, and both corrections (see Sections \ref{sec:fdt-nonlocal} and \ref{sec:stochastic-realization}). The colored shaded regions are $95\%$ intervals obtained from Student's $t$ distribution over 48 replica averages. 
All calculations (including each replica) were initialized from the same Gibbs-distributed configuration and evolved with the same realization of the thermal noise. 
The parameters used are $J=D=1$ mRy, $\alpha_{11}=0.5$, and $\alpha_{12}=-0.3$, with magnetic moment magnitudes of $|\vec{m}_i|=3\mu_B$. At each temperature, $\psi$ was determined using the spin-cluster expansion with real spherical harmonics, maximally reduced by symmetry, as described in Section \ref{sec:numerical-estimation-of-corrective-drifts}; the expansion contained clusters up to $N_{\rm cl}=3$ and angular degrees up to $l_{\rm max}=3$, with final $n_{\rm base}=290$. The Galerkin coefficients were evaluated using $N_{\rm eq}=2^{20}$ equilibrium configurations, and validated on $2^{16}$ independent test configurations. In turn, the corrective term $r_L$ for this example was evaluated exactly using Eq. (\ref{eq:full-def-of-rl}). For $T=100$ and $300$ K, the GSIB integration used a time step of $\simeq3.6\times10^{-4}$ ps, with a transient phase consisting of $7.25$ ps and a measurement phase consisting of $\simeq123$ ps. At $T=600$ K, the time step used was $\simeq 1.8\times10^{-4}$ ps, with a transient phase consisting of $8.70$ ps and a measurement phase consisting of $\simeq 270$ ps.}
\label{fig:temperatures-trimer}
\end{figure*}

With both corrective drifts specified, we can now investigate how their omission affects magnetic observables. Figure \ref{fig:temperatures-trimer} compares four stochastic dynamics for the trimer: without either correction in Eq. (\ref{eq:new-eq-of-motion-3}), including only $\Gamma\nabla\psi$, including only $r_L$, and with both terms. Here, we consider a model with the same Hamiltonian as in Eq. (\ref{eq:hamiltonian-example-nabla-psi-appendix}), but with parameters $J=D$, $\alpha_{11}=0.5$, and $\alpha_{12}=-0.3$ (such that $\alpha_{11}>\sqrt{2}|\alpha_{12}|$), at three prescribed spin temperatures: $T=100$, $300$, and $600$ K. This represents a physically motivated choice with strong chiral interactions and nonlocal dissipation: $D/J=1$ is motivated by the atomic scale and interfacial magnetic systems, in which DMI is comparable to, or even exceeds, the isotropic exchange interactions \cite{Khajetoorians2016,Meyer2017}; at the same time, substantial local and nonlocal damping parameters have been demonstrated for supported adatoms and dimers, including negative intersite components \cite{Guimaraes2017,Brinker2022,Nagyfalusi2025a}.

A way to understand the implications of the inclusion (or lack) of the corrective terms in the stochastic dynamics is to test their accuracy on magnetic observables. Here, we choose two complementary ones: (\textit{i}) the total spin energy; and (\textit{ii}) the polarization mismatch between the chain endpoints along the DMI axis $\vec{n}$, defined as
\begin{equation}
\label{eq:polarization-imbalance}
P=\frac{\vec{n}\cdot(\vec{e}_3-\vec{e}_1)}{2}=\frac{e_{3y}-e_{1y}}{2},
\end{equation}
which is an \textit{observable} since it is a linear combination of components of the local magnetization. Also, since the spin Hamiltonian [Eq. (\ref{eq:hamiltonian-example-nabla-psi-appendix})] is invariant under simultaneous spin reversal, $H(\mathcal{E})=H(-\mathcal{E})$, while $P$ changes sign, its Gibbs average is zero: $\langle P\rangle_{\text{eq}}=0$. On the other hand, the Gibbs average of the total spin energy, $\langle H\rangle_{\text{eq}}$, can be reduced exactly to a unidimensional integral, which allows a high-precision evaluation of the reference value without resorting to long spin dynamics simulations:
\begin{equation}
\label{eq:spin-energy-expected}
\langle H\rangle_{\text{eq}}=-2\frac{\int_{-1}^1w(y)b(y)\mathscr{L}(\beta_T b(y))dy}{\int_{-1}^1 w(y)dy},
\end{equation}
where, following the notation introduced before, $y=\vec{n}\cdot\vec{e}_2$, $b(y)=\sqrt{J^2+D^2(1-y^2)}$, $w(y)=[\sinh{(\beta_T b(y))}/\beta_T b(y)]^2$, and $\mathscr{L}(x)=\coth{x}-x^{-1}$ is the Langevin function. Therefore, the reference values for both observables can be obtained with high confidence at any temperature $T$.

Figure \ref{fig:temperatures-trimer} shows that omitting both corrections produces an endpoint polarization difference with the Gibbs reference value, $\Delta P$, compatible with zero, but a spin energy below the Gibbs average which increases with temperature (up to $\simeq15\%$ at $600$ K). Including only $\Gamma\nabla\psi$ leaves a comparable energy bias and produces a negative $\Delta P$. In turn, including only $r_L$ brings the spin energy closer to the reference value, but produces a positive $\Delta P$. The consideration of both corrections gives simultaneous agreement with the two reference values for the observables, thus eliminating systematic errors.

\clearpage

%

\end{document}